\documentclass{article}

\usepackage[letterpaper, margin=1in]{geometry}
\usepackage{amsmath,amssymb}
\usepackage{booktabs}
\usepackage[amsmath,thmmarks,framed]{ntheorem}
\usepackage{authblk}
\usepackage{xcolor}
\usepackage{graphicx}
\usepackage{alltt}
\definecolor{darkgreen}{rgb}{0.0,0.5,0.0}
\definecolor{depN}{rgb}{0.0,0.18,0.58}
\definecolor{depNC}{rgb}{0.68,0.06,0.44}
\definecolor{leankeyword}{HTML}{CF222E}
\definecolor{leandefname}{HTML}{8250DF}
\definecolor{leannumeral}{HTML}{0550AE}
\usepackage[colorlinks,linkcolor=red,citecolor=darkgreen,urlcolor=blue]{hyperref}
\hypersetup{
  pdftitle={Deterministic Enumeration of Primes in Linear Bit Time on Multitape Turing Machines},
  pdfauthor={Zixuan Ye, Xuda Ye}
}
\usepackage[numbers,square,comma,sort&compress]{natbib}
\usepackage{xurl}

\numberwithin{equation}{section}
\newtheorem{theorem}{Theorem}
\newtheorem{lemma}{Lemma}
\newtheorem{proposition}{Proposition}

\theorembodyfont{\normalfont}
\newtheorem{definition}{Definition}
\newtheorem{remark}{Remark}
\newenvironment{proof}[1][Proof]{\par\medskip\noindent\textit{#1.}\ }{\hfill$\square$\par\medskip}

\newcommand{\Le}{\leqslant}
\newcommand{\Ge}{\geqslant}
\newcommand{\F}{\mathbb{F}}
\newcommand{\Z}{\mathbb{Z}}
\newcommand{\wt}{\operatorname{wt}}
\newcommand{\Tr}{\operatorname{Tr}}
\newcommand{\ind}{\mathbf{1}}
\newcommand{\bN}[1]{{\color{depN}#1}}
\newcommand{\pNC}[1]{{\color{depNC}#1}}
\newcommand{\kC}[1]{{\color{black}#1}}
\newcommand{\leankw}[1]{\textcolor{leankeyword}{#1}}
\newcommand{\leandef}[1]{\textcolor{leandefname}{#1}}
\newcommand{\leannum}[1]{\textcolor{leannumeral}{#1}}

\title{Deterministic Enumeration of Primes in Linear Bit Time on Multitape Turing Machines}
\author[1]{Zixuan Ye}
\author[2]{Xuda Ye}
\affil[1]{Beijing National Day School, Beijing 100039, China}
\affil[2]{Department of Mathematics, Purdue University, West Lafayette, IN 47907, USA}
\date{}

\begin{document}
\maketitle

\begin{abstract}
Writing all primes $p \Le N$ in binary requires $\Theta(N)$ bits, imposing an $\Omega(N)$ step lower bound on any multitape Turing machine (MTM). We construct a fixed-tape deterministic MTM that matches this lower bound, enumerating all primes $p \Le N$ in ascending binary order with worst-case cost
\begin{equation*}
  \text{time } \Theta(N) \text{ bit operations}, \qquad
  \text{space } o\biggl(\frac{N}{\log N}\biggr) \text{ bits.}
\end{equation*}
The algorithm evaluates Harvey's quadratic-form generating functions via the sub-$n \log n$ integer multiplication algorithm of OpenAI. With gap-encoded output, the same framework achieves strictly sublinear bit time in $O(N \log\log N / \log N)$ bits of working space. All main results have been formally verified in Lean~4 using Mathlib's finite multi-stack Turing machine model.


\end{abstract}

\section{Introduction}
\label{sec:intro}

Given an integer $N \Ge 2$ in binary, the prime enumeration problem asks for the ascending list of all primes $p \Le N$ in binary. Each prime $p$ requires $\lfloor \log_2 p \rfloor + 1$ output bits. Define the first Chebyshev function
\begin{equation*}
  \vartheta(N) := \sum_{p \Le N} \log p.
\end{equation*}
By the prime number theorem \citep{montgomery2007multiplicative}, $\vartheta(N) \sim N$ and $\pi(N) \sim N / \log N$, so the binary output length is
\begin{equation}
\label{eq:output-lb}
  \sum_{p \Le N} \bigl(\lfloor \log_2 p \rfloor + 1\bigr)
  = \frac{\vartheta(N)}{\log 2} + O\bigl(\pi(N)\bigr)
  = (\log_2 e + o(1)) N = \Theta(N) \text{ bits.}
\end{equation}
On a multitape Turing machine (MTM) with a fixed finite alphabet, each step writes at most one symbol to the output tape, transferring $O(1)$ bits. By \eqref{eq:output-lb}, any MTM that prints all primes up to $N$ in binary requires $\Omega(N)$ bit operations. We construct a deterministic MTM whose worst-case bit time matches this $\Omega(N)$ output-size lower bound while using $o(N / \log N)$ bits of working space, fewer than one bit per prime on average. Moreover, once the output is compressed to binary gaps between consecutive primes, the same framework achieves strictly sublinear bit time within $O(N \log\log N / \log N)$ bits of working space.

Classical sieving methods exceed the linear lower bound by logarithmic or sublogarithmic factors. Under a logarithmic-cost RAM model, the wheel sieves of \citet{pritchard1981sublinear,pritchard1983fast} and the quadratic-form sieve of \citet{atkin2004prime} use $O(N \log N / \log\log N)$ bit operations, while segmented variants of the sieve of Eratosthenes reduce working space to $O(\sqrt{N})$ bits \citep{bays1977segmented} and $O(N^{1/3} (\log N)^{2/3})$ bits \citep{helfgott2020improved} at higher time complexity.

On an MTM, sorting-based segmented sieving of Eratosthenes uses $O(N (\log N)^2 \log\log N)$ bit operations \citep{schonhage1994fast}; this deterministic bit-time bound was improved to $O(N (\log N)^2 / \log\log N)$ by \citet{farachcolton2015complexity} and to $O(N \log N)$ by \citet{sergeev2016complexity}. \citet{harvey2026primes} combined binary quadratic-form generating functions, fast polynomial arithmetic, and error-correcting codes on an MTM to obtain $N (\log N)^{1/2} (\log\log N)^{1 + o(1)}$ bit time deterministically, $N (\log\log N)^{2 + o(1)}$ expected bit time via a Las Vegas MTM, and $N (\log\log N)^{1 + o(1)}$ bit time heuristically under a short-interval square-prime conjecture.

\citet{openai2026intmul} constructed a fixed deterministic MTM multiplying any two $M$-bit integers in worst-case bit time $O(M (\log M)^{1 - \kappa})$ with $\kappa = 2^{-182}$. Two obstacles prevent a direct reduction from Harvey's sieve to integer multiplication. First, the multiplication bound applies over $\Z$ rather than over $\F_2$; naive Kronecker embedding of binary polynomials of degree less than $M$ into $\Z$ inserts $\lceil \log_2(M + 1) \rceil$ guard bits per coefficient, expanding the bit length to $\Theta(M \log M)$ and raising the multiplication cost to $O(M (\log M)^{2 - \kappa})$. Second, eliminating all carry overflows in characteristic zero requires $\Omega(\log N / \log\log N)$ guard bits per packed coefficient, because the maximum divisor count up to $N$ grows as $\exp(\Omega(\log N / \log\log N))$. Packing at that width would require $\omega(N)$ bits before multiplying.

Our algorithm resolves both obstacles on a deterministic MTM by allowing rare carry overflows and detecting them deterministically with zero false negatives. We evaluate the compressed convolutions over a quartic extension of a prime field of size $\Theta(N^{1/3})$ using only $\Theta(\log\log N)$ guard bits per packed coefficient. Pairing the main run with a single unweighted companion packing certifies every carry via an exact digit-sum identity. Because elements of the base prime field occupy $\Theta(\log N)$ bits, Kronecker substitution reduces polynomial multiplication over the quartic extension directly to integer multiplication on tapes with only a constant-factor bit-length overhead.

Overflowed verification blocks are bounded via the divisor second moment, crowded prime blocks are certified via a decoupled batch prime counter and bounded via Selberg's sieve \citep{selberg1947elementary}, and all flagged blocks are repaired deterministically using the AKS primality test \citep{agrawal2004primes}. Accumulating cross-segment convolutions in Fourier space before interpolation and replacing the global prime archive with a self-recursive odd-square elimination across a number of segments exceeding every fixed power of $\log\log N$ reduce working space to $o(N / \log N)$ bits while preserving optimal $\Theta(N)$ binary output time.

The remainder of the paper is organized as follows. Section~\ref{sec:results} defines the MTM model formally, states Theorems~\ref{thm:linear} and~\ref{thm:gap}, discusses the dependence on $\kappa$, and compares prior algorithms. Section~\ref{sec:prelim} sets up the iterated-logarithm notation, summarizes the main notations, records the external theorems, constructs the squarefree moduli and syndrome map, and proves the crowding, multiplicity, and divisor second-moment bounds. Section~\ref{sec:conv} constructs the quartic extension field, proves exact digit-sum carry detection, and analyzes compressed convolution and segment-level block-transform evaluation. Section~\ref{sec:counting} proves deterministic batch prime counting at decoupled spacing. Section~\ref{sec:proofs} presents table-free syndrome decoding and amortized gap-encoded elimination, and assembles the proofs of Theorems~\ref{thm:linear} and~\ref{thm:gap}. Section~\ref{sec:lean} describes the Lean~4 formalization of Theorems~\ref{thm:linear} and~\ref{thm:gap} in Mathlib's machine model \texttt{Turing.FinTM2}.

\section{Main results}
\label{sec:results}

\begin{figure}[!htb]
\centering
\includegraphics[width=0.96\linewidth]{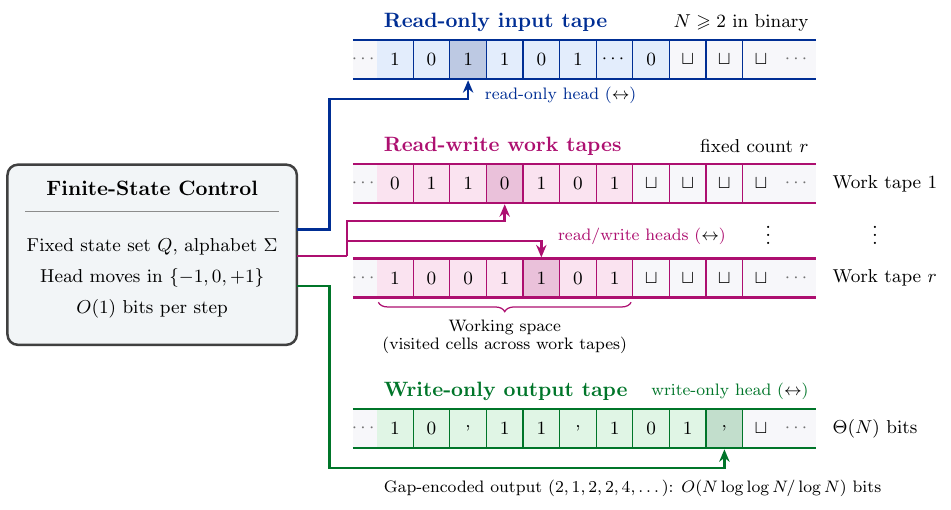}
\caption{Multitape Turing machine model of Definition~\ref{def:mtm}: a finite-state control with fixed state set $Q$ and finite alphabet $\Sigma$ operates a read-only input tape holding $N \Ge 2$ in binary, a fixed number $r$ of read-write work tapes whose visited cells determine the working space, and a write-only output tape emitting either ascending binary primes ($\Theta(N)$ bits) or gap-encoded primes ($O(N \log\log N / \log N)$ bits).}
\label{fig:mtm}
\end{figure}

We specify the computational model formally before stating the main theorems (see Figure~\ref{fig:mtm}).

\begin{definition}
\label{def:mtm}
A deterministic MTM has a fixed finite alphabet and a fixed number of two-way infinite one-dimensional tapes, consisting of a read-only input tape holding $N \Ge 2$ in binary, read-write work tapes, and a write-only output tape. Each tape head moves at most one cell per step. The output is the string on the output tape at halting, read from left to right, and the machine may write the cells of the output tape in any order. Time complexity is the worst-case number of steps until halting with the required output written on the output tape. Working space is the worst-case total number of tape cells visited across all read-write work tapes, excluding the input and output tapes. Because the alphabet is fixed and finite, each step transfers $O(1)$ bits, so we refer to worst-case step count equivalently as bit time or bit operations.
\end{definition}

Our first theorem matches the $\Omega(N)$ output-size lower bound \eqref{eq:output-lb} while using $o(N / \log N)$ bits of working space, fewer than one bit per prime on average.

\begin{theorem}
\label{thm:linear}
There exists a deterministic MTM that, given $N \Ge 2$ in binary, enumerates all primes $p \Le N$ in ascending binary order with worst-case cost
\begin{equation}
\label{eq:opt-space}
  \text{time } \Theta(N) \text{ bit operations}, \qquad
  \text{space } O\biggl(\frac{N}{\log N} \exp\biggl(-\bigl(\log 2 - o(1)\bigr) \frac{\log\log N}{\log\log\log N}\biggr)\biggr) \text{ bits.}
\end{equation}
\end{theorem}

The $\Omega(N)$ barrier \eqref{eq:output-lb} stems solely from writing each prime in binary. If the output format is compressed to binary gaps with leading zeros omitted, the output length drops to $O(N \log\log N / \log N)$ bits, and the same framework runs in strictly sublinear bit time.

\begin{theorem}
\label{thm:gap}
There exists a deterministic MTM that, given $N \Ge 2$ in binary, outputs the ascending gap-encoded prime stream $(2, p_2 - p_1, p_3 - p_2, \dotsc)$ for all primes $p_1 = 2 < p_2 < \dotsb \Le N$ with worst-case cost
\begin{equation}
\label{eq:gap-time}
  \text{time } O\biggl(N \exp\biggl(-\bigl(\log 2 - o(1)\bigr) \frac{\log\log N}{\log\log\log N}\biggr)\biggr) \text{ bit operations}, \qquad
  \text{space } O\biggl(\frac{N \log\log N}{\log N}\biggr) \text{ bits.}
\end{equation}
\end{theorem}

\begin{remark}
\label{rem:kappa}
The proofs of Theorems~\ref{thm:linear} and~\ref{thm:gap} invoke \citet{openai2026intmul} solely through its $O(M (\log M)^{1 - \kappa})$ integer-multiplication time bound for a fixed constant $\kappa \in (0, 1]$. Any saving exponent $\kappa \in (0, 1]$ yields the same asymptotic bounds in Theorems~\ref{thm:linear} and~\ref{thm:gap}, because $(\log N)^\kappa = \exp(\kappa \log\log N)$ dominates both every fixed power of $\log\log N$ and $\exp\bigl((\log 2) \log\log N / \log\log\log N\bigr)$. By contrast, the gap-encoded rate in \eqref{eq:gap-time} and the working-space saving in \eqref{eq:opt-space} are governed by quadratic-residue density modulo the block modulus constructed in Lemma~\ref{lem:moduli} rather than by integer multiplication. Larger values of $\kappa$ reduce only the hidden constants and the threshold above which the asymptotic bounds take effect.

Subsequent improvements beyond $\kappa = 2^{-182}$ \citep{openai2026intmul} include the unconditional Lean~4 formalization in Mathlib's finite Turing machine model with $\kappa = 4223103985 / 2^{46} \approx 2^{-14.02}$ \citep{platypii2026lean}, the conditional parameter optimization with $\kappa = 0.00363005817$ \citep{colkitt2026integer}, and the tape algorithm claiming $\kappa = 1/2 - o(1)$ \citep{openai2026tapes}.
\end{remark}

\begin{remark}
\label{rem:stage2-barrier}
In Theorem~\ref{thm:gap}, every phase outside Stage~2 of Lemma~\ref{lem:single-conv} (and its block-indexed analogue for $H_3$ in Proposition~\ref{prop:compressed-A}) already runs in $O\bigl(N (\log\log N)^{O(1)} / (\log N)^\kappa\bigr)$ bit operations; up to $(\log\log N)^{O(1)}$ factors, the gap-encoded rate in \eqref{eq:gap-time} is limited solely by the Stage~2 factor $B_1 \rho(W_1) / W_1$, where $W_1$, $\rho(W_1)$, and $B_1$ denote the block modulus, quadratic-residue count, and syndrome width defined in Section~\ref{subsec:moduli}. Enlarging the block modulus to $W_1 = (\log N)^\theta$ with $\theta > 1$ does not sharpen this rate: typical blocks of length $W_1$ then contain $\Theta(W_1 / \log N)$ primes, forcing syndrome width $B_1 = \Omega\bigl((W_1 / \log N) \log W_1\bigr)$. Since $\rho(W_1) = W_1^{1 - o(1)}$,
\begin{equation*}
  \frac{B_1 \rho(W_1)}{W_1} = \Omega\biggl(\frac{\rho(W_1) \log W_1}{\log N}\biggr) = \Omega\bigl((\log N)^{\theta - 1 - o(1)}\bigr),
\end{equation*}
which exceeds $1$.

Eliminating the $\rho(W_1)$ loop in Stage~2 also meets a structural obstruction: separating block carries $\alpha + \beta < W_1$ from $\alpha + \beta \Ge W_1$ applies a triangular indicator matrix of rank $\Theta(\rho(W_1))$, whereas forming the uncompressed degree-$W_3$ convolution over the quartic extension field, for the primorial modulus $W_3$ of Section~\ref{subsec:moduli}, has bit volume $\Theta(N R_4) = \Theta(N \log\log N)$ because AKS repair of overflow blocks requires guard width $R_4 = \Omega(\log\log N)$ (Section~\ref{subsec:moduli}). Because the Stage~2 saving is only sublogarithmic, reducing working space to $N^{1 - \varepsilon}$ at $\Theta(N)$ time by taking $K_0 = N^\varepsilon$ segments (cf.~\eqref{eq:K-max}) multiplies cross-segment convolution work by $K_0$ and exceeds linear time.
\end{remark}

\begin{remark}
\label{rem:word-ram}
In the uniform word-RAM model with word length $w = \Theta(\log N)$, listing all $\pi(N) \sim N / \log N$ primes up to $N$ in one word per prime requires $\Omega(N / \log N)$ word operations by the prime number theorem \citep{montgomery2007multiplicative}. Block-table simulation packs $b = \Theta(\log N)$ tape symbols per word and precomputes the $b$-step transition table over three-block windows in $N^{1/2 + o(1)}$ word operations; simulating Theorem~\ref{thm:linear} then takes $O(N / b) = O(N / \log N)$ lookups, and a parsing table unpacks the binary output into words in $O(N / \log N)$ word operations. Equivalently, simulating Theorem~\ref{thm:gap} produces the packed gap stream in $o(N / \log N)$ word operations before decoding in $\Theta(N / \log N)$ word operations.

Independently, \citet{chen2026enumerating} constructed a deterministic word-RAM algorithm enumerating all primes $p \Le N$ in $\Theta(N / \log N)$ word operations.\footnote{An earlier informal version of this method appeared at \url{https://www.luogu.com.cn/article/wx9ugfn1}.} Both approaches combine Harvey's parity identity with exact prime-count certification at block boundaries, but the two routes differ in model requirements and algorithmic structure. The word-RAM construction of \citet{chen2026enumerating} relies on constant-time random access for online forward removal of odd-square multiples $a^2 p$, table-based syndrome decoding, and word-packed formal $\F_2$ convolution circuits of size $O(L (\log L)^{5/8})$ for length-$L$ convolutions; because random access incurs logarithmic overhead on sequential tapes, it does not yield an $O(N)$-bit-time MTM algorithm. By contrast, our MTM route eliminates random access entirely, reducing binary convolutions to integer multiplication over $\Z$ via quartic extension fields and exact digit-sum carry detection, decoding syndromes without lookup tables, and removing odd-square multiples via sequential amortized tape scans and self-recursive segmentation. This yields $\Theta(N)$ bit time with $o(N / \log N)$ bits of working space on an MTM (Theorem~\ref{thm:linear}), strictly sublinear bit time with gap-encoded output (Theorem~\ref{thm:gap}), and optimal $\Theta(N / \log N)$ word-RAM time by simulation.
\end{remark}

Table~\ref{tab:comparison} lists the computational models, determinism, and time bounds of prior prime-enumeration algorithms alongside Theorems~\ref{thm:linear} and~\ref{thm:gap} and Remark~\ref{rem:word-ram}.

\begin{table}[!htb]
\centering
\small
\begin{tabular}{@{}llll@{}}
\toprule
\textbf{Algorithm} & \textbf{Model} & \textbf{Det.} & \textbf{Time bound} \\
\midrule
\multicolumn{4}{@{}l}{$\blacktriangleright$ \textit{Logarithmic-cost RAM (bit operations)}} \\
Wheel sieve \citep{pritchard1981sublinear,pritchard1983fast} & log-cost RAM & Yes & $O(N \log N / \log\log N)$ \\
Quadratic-form sieve \citep{atkin2004prime} & log-cost RAM & Yes & $O(N \log N / \log\log N)$ \\
\midrule
\multicolumn{4}{@{}l}{$\blacktriangleright$ \textit{Word RAM, $w = \Theta(\log N)$ (word operations)}} \\
Wheel sieve \citep{pritchard1981sublinear,pritchard1983fast} & word RAM & Yes & $O(N / \log\log N)$ \\
Quadratic-form sieve \citep{atkin2004prime} & word RAM & Yes & $O(N / \log\log N)$ \\
Deterministic sieve \citep{harvey2026primes} & word RAM & Yes & $(N / (\log N)^{1/2}) (\log\log N)^{1 + o(1)}$ \\
Las Vegas sieve \citep{harvey2026primes} & word RAM & No & $(N / \log N) (\log\log N)^{2 + o(1)}$ (expected) \\
Packed-syndrome sieve \citep{chen2026enumerating} & word RAM & Yes & $\Theta(N / \log N)$ \\
Remark~\ref{rem:word-ram} (from Theorem~\ref{thm:linear}) & word RAM & Yes & $\Theta(N / \log N)$ \\
\midrule
\multicolumn{4}{@{}l}{$\blacktriangleright$ \textit{Multitape Turing machine (bit operations)}} \\
Eratosthenes \citep{schonhage1994fast} & MTM & Yes & $O(N (\log N)^2 \log\log N)$ \\
Block-sorting sieve \citep{farachcolton2015complexity} & MTM & Yes & $O(N (\log N)^2 / \log\log N)$ \\
Multi-pass sieve \citep{sergeev2016complexity} & MTM & Yes & $O(N \log N)$ \\
Deterministic sieve \citep{harvey2026primes} & MTM & Yes & $N (\log N)^{1/2} (\log\log N)^{1 + o(1)}$ \\
Las Vegas sieve \citep{harvey2026primes} & MTM & No & $N (\log\log N)^{2 + o(1)}$ (expected) \\
Heuristic sieve \citep{harvey2026primes} & MTM & Yes & $N (\log\log N)^{1 + o(1)}$ (heuristic) \\
Theorem~\ref{thm:linear} (binary output) & MTM & Yes & $\Theta(N)$ \\
Theorem~\ref{thm:gap} (gap output) & MTM & Yes & $O\biggl(N \exp\biggl(-\bigl(\log 2 - o(1)\bigr) \dfrac{\log\log N}{\log\log\log N}\biggr)\biggr)$ \\
\bottomrule
\end{tabular}
\caption{Prime-enumeration algorithms up to $N$, listing model, determinism, and worst-case time bound (expected for Las Vegas, conditional for heuristic). Logarithmic-cost RAM and MTM entries count bit operations, at $O(\log N)$ bit operations per $O(\log N)$-bit RAM operation; word-RAM entries count $\Theta(\log N)$-bit word operations.}
\label{tab:comparison}
\end{table}

\section{Preliminaries and number-theoretic bounds}
\label{sec:prelim}

All logarithms are natural unless a base is written explicitly, and $\omega(m)$ denotes the number of distinct prime factors of $m$. Constants implied by $O(\cdot)$, $\Omega(\cdot)$, and $\Theta(\cdot)$ are absolute. Bounded values of $\bN{N}$ are handled by a fixed table, and we assume $\bN{N}$ is sufficiently large. From this section onward, we color-code symbols by their dependence on the input bound $\bN{N}$ and the fixed polynomial exponent $\pNC{c} \Ge 2$ introduced in Section~\ref{subsec:external}: \bN{blue} marks $\bN{N}$ and quantities depending only on $\bN{N}$, and \pNC{pink} marks $\pNC{c}$ and all quantities depending on $\pNC{c}$, including those depending on both $\bN{N}$ and $\pNC{c}$; symbols independent of $\bN{N}$ and $\pNC{c}$, as well as generic inputs to standalone lemmas, remain black.

For $\bN{N} \Ge 16$, define the iterated logarithms
\begin{equation}
\label{eq:logs}
  \bN{N_1} := \log \bN{N}, \qquad \bN{N_2} := \log \bN{N_1}, \qquad \bN{N_3} := \log \bN{N_2}.
\end{equation}
To avoid real arithmetic during parameter selection on an MTM, set $\bN{m_0} := \bigl\lceil \log_2 \lceil \log_2 \bN{N} \rceil \bigr\rceil + 1 = O(\bN{N_2})$ and evaluate the first $\bN{m_0}$ terms of the series
\begin{equation*}
  \log 2 = 2 \sum_{i \Ge 0} \frac{1}{(2 i + 1) \, 3^{2 i + 1}}.
\end{equation*}
Its truncation tail satisfies
\begin{equation*}
  2 \sum_{i \Ge \bN{m_0}} 3^{-(2 i + 1)} = \frac{3}{4 \cdot 9^{\bN{m_0}}} < \frac{1}{4 \lceil \log_2 \bN{N} \rceil},
\end{equation*}
which yields rational bounds
\begin{equation*}
  \bN{q^{-}} \Le \log 2 \Le \bN{q^{+}}, \qquad \bN{q^{+}} - \bN{q^{-}} \Le \frac{1}{4 \lceil \log_2 \bN{N} \rceil},
\end{equation*}
computable in $\operatorname{poly}(\bN{N_2})$ bit operations. Setting $\bN{\widehat{N}_1} := \bigl\lceil \bN{q^{+}} \lceil \log_2 \bN{N} \rceil \bigr\rceil$ gives
\begin{equation*}
  \bN{q^{+}} \lceil \log_2 \bN{N} \rceil
  \Le (\log 2) \lceil \log_2 \bN{N} \rceil + \frac{1}{4}
  < (\log 2)(\log_2 \bN{N} + 1) + \frac{1}{4}
  = \bN{N_1} + \log 2 + \frac{1}{4}
  < \bN{N_1} + 1
\end{equation*}
for all $\bN{N} \Ge 16$. For large $\bN{N}$, since $\log(1 + 2 / \bN{N_{\kC{i - 1}}}) = o(1)$ and $\log 2 + 1/4 < 1$, iterating the same formula twice gives integer upper approximants satisfying
\begin{equation}
\label{eq:Nhat}
  \bN{N_{\kC{i}}} \Le \bN{\widehat{N}_{\kC{i}}} \Le \bN{N_{\kC{i}}} + 2, \qquad i \in \{1, 2, 3\}.
\end{equation}
All parameter constructions below use $\bN{\widehat{N}_1}, \bN{\widehat{N}_2}, \bN{\widehat{N}_3}$ in place of $\bN{N_1}, \bN{N_2}, \bN{N_3}$, and we test exponential thresholds such as $U \Ge \exp(20 \bN{N_2} \bN{N_3})$ purely in integers via
\begin{equation*}
  \lfloor \log_2 U \rfloor \Ge \biggl\lceil \frac{20}{\bN{q^{-}}} \bN{\widehat{N}_2} \bN{\widehat{N}_3} \biggr\rceil,
\end{equation*}
whose right-hand side exceeds $20 \bN{N_2} \bN{N_3} / \log 2$ by $O(\bN{N_2}) = o(\bN{N_2} \bN{N_3})$, preserving all asymptotic estimates.

Table~\ref{tab:notation} lists the main notations of the paper.

\begin{table}[!htb]
\centering
\small
\begin{tabular}{@{}lp{140mm}@{}}
\toprule
\textbf{Symbol} & \textbf{Definition} \\
\midrule
\multicolumn{2}{@{}l}{$\blacktriangleright$ \textit{scales and exponents}} \\
$\bN{N_1}, \bN{N_2}, \bN{N_3}$ & iterated logarithms $\log \bN{N}$, $\log \bN{N_1}$, $\log \bN{N_2}$ in \eqref{eq:logs} \\
$\pNC{c}, \kappa$ & fixed AKS/series exponent $\pNC{c} \Ge 2$ in \eqref{eq:aks-cost} and saving $\kappa = 2^{-182}$ in \eqref{eq:openai-mul} \\
\midrule
\multicolumn{2}{@{}l}{$\blacktriangleright$ \textit{moduli and parameters}} \\
$\bN{W_1}$ & squarefree odd block modulus with $\bN{W_1} \in [\bN{N_1} / 2000, \bN{N_1} / 500]$ in \eqref{eq:W1-W2} of Lemma~\ref{lem:moduli} \\
$\pNC{W_2}$ & squarefree odd verification modulus with $\bN{W_1} \mid \pNC{W_2}$ and $\pNC{W_2} \in [\bN{N_1^{\kC{2} \pNC{c} \kC{+ 11}}}, \bN{N_1^{\kC{2} \pNC{c} \kC{+ 12}}}]$ in \eqref{eq:W1-W2} of Lemma~\ref{lem:moduli} \\
$\bN{W_3}$ & least odd primorial with $\bN{W_3} \Ge \exp(20 \bN{N_2} \bN{N_3})$ in \eqref{eq:W-est}, with $\pNC{W_2} \mid \bN{W_3}$ by Lemma~\ref{lem:moduli} \\
$\bN{Q}, \rho(U)$ & quotient $\bN{Q} := \bN{W_3} / \bN{W_1}$ in \eqref{eq:params} and quadratic-residue count $\rho(U)$ in \eqref{eq:rho-def} \\
$\bN{R_1}, \bN{R_2}, \pNC{R_3}, \pNC{R_4}$ & $\Theta(\bN{N_2})$ parameters: segment count, degree of $\bN{F}$, crowding threshold, and guard bits in \eqref{eq:params} and \eqref{eq:param-scales} \\
$\pNC{B_1}, \pNC{B_2}, \pNC{B_3}$ & syndrome width $\pNC{B_1}$ and packing height $\pNC{B_2}$ in \eqref{eq:params}, and Kronecker slice width $\pNC{B_3}$ in \eqref{eq:B3-def} \\
$\pNC{L_1}, \pNC{n}, \pNC{\mathcal{S}_{\kC{s}}}, \pNC{\mathcal{B}_{\kC{j}}}$ & segment length $\pNC{L_1}$ and aligned bound $\pNC{n} = \bN{R_1} \pNC{L_1}$ in \eqref{eq:params}, segment $\pNC{\mathcal{S}_{\kC{s}}}$ and $\pNC{W_2}$-block $\pNC{\mathcal{B}_{\kC{j}}}$ in \eqref{eq:segments} \\
$\bN{K_0}, \pNC{L_0}$ & recursive segment count $\bN{K_0}$ in \eqref{eq:K-max} and segment length $\pNC{L_0}$ in \eqref{eq:L0-def} (Theorem~\ref{thm:linear}) \\
\midrule
\multicolumn{2}{@{}l}{$\blacktriangleright$ \textit{fields, generating functions, and data streams}} \\
$\bN{F}, \pNC{\Phi}, \pNC{\phi}, \pNC{\mathcal{D}}$ & binary field $\bN{F} \cong \F_{2^{\bN{R_2}}}$, syndrome map $\pNC{\Phi} : \F_2^{\bN{W_1}} \to \F_2^{\pNC{B_1}}$ and columns $\pNC{\phi}(u)$ in \eqref{eq:Phi}, and decoder $\pNC{\mathcal{D}}$ in Lemma~\ref{lem:decode} \\
$\pNC{K}, \pNC{p_0}, \pNC{q}$ & quartic field $\pNC{K} \cong \F_{\pNC{p_0^4}}$, base prime $\pNC{p_0}$, and primitive root $\pNC{q} \in \pNC{K^{\kC{\times}}}$ in Lemma~\ref{lem:K-mul} \\
$H_1, H_2, H_3, A$ & Harvey generating functions in \eqref{eq:H123} of Theorem~\ref{thm:harvey} and odd square-prime indicator \\
$\pNC{\mathcal{T}_{\kC{s}}}, \pNC{\mathcal{F}_{\kC{s}}}, \bN{\mathcal{P}}$ & compressed tape and flagged list in Proposition~\ref{prop:compressed-A}, and gap-encoded prime tape $\bN{\mathcal{P}}$ in Section~\ref{subsec:elim} and Proposition~\ref{prop:elim} \\
\bottomrule
\end{tabular}
\caption{Main notations of the paper, colored by dependence on $\bN{N}$ alone (\bN{blue}) and on $\pNC{c}$ (\pNC{pink}).}
\label{tab:notation}
\end{table}

\subsection{Tape subroutines and external theorems}
\label{subsec:external}

We use five standard deterministic MTM subroutines. Bottom-up binary merge sort of $m$ records of $b$ bits takes $O(m b \log(m + 2))$ bit operations and $O(m b)$ bits of working space. Transposing an $r_1 \times r_2$ matrix of $b$-bit entries takes $O\bigl(r_1 r_2 b \log(\min(r_1, r_2) + 2)\bigr)$ bit operations and $O(r_1 r_2 b)$ bits of working space \citep{floyd1972permuting,harvey2025transposition}. Multiplying two $M$-bit integers via the algorithm of \citet{harvey2021integer} takes $O(M \log(M + 2))$ bit operations and $O(M)$ bits of working space. Finally, there is a fixed integer $\pNC{c} \Ge 2$ such that for every $x \in [1, 4 \bN{N}]$, testing primality of $x$ via AKS \citep{agrawal2004primes} and evaluating an $O(\bN{N_1})$-term truncated rational series for $\log(x / 2^{\lfloor \log_2 x \rfloor})$ and $\log 2$, together with the integer floor of their ratio, have worst-case cost
\begin{equation}
\label{eq:aks-cost}
  \text{time } O(\bN{N_1^{\pNC{c}}}) \text{ bit operations}, \qquad
  \text{space } O(\bN{N_1^{\pNC{c}}}) \text{ bits.}
\end{equation}

We rely on two external theorems. The first is the quadratic-form identity of \citet[Theorem~2.6]{harvey2026primes}.

\begin{theorem}
\label{thm:harvey}
In $\F_2[[x]]$, define
\begin{equation}
\label{eq:H123}
  H_1(x) := \sum_{\substack{a \Ge 1\text{ odd} \\ b \Ge 1}} x^{a^2 + 4 b^2}, \qquad
  H_2(x) := \sum_{\substack{a \Ge 1\text{ odd} \\ b \Ge 1}} x^{a^2 + 2 b^2}, \qquad
  H_3(x) := \sum_{\substack{a \Ge 1\text{ odd} \\ b \Ge 1,\, a \Ge 2 b}} x^{a^2 - 2 b^2}.
\end{equation}
Then
\begin{equation}
\label{eq:harvey-id}
  H_1(x) + H_2(x) + H_3(x) = \sum_{m \Ge 1\text{ odd}} \sum_{p \Ge 3\text{ prime}} \sum_{\nu \Ge 1} x^{m^2 p^\nu}.
\end{equation}
\end{theorem}

An integer of the form $m^2 p$ with $m \Ge 1$ odd and $p \Ge 3$ prime is called an odd square-prime. Because $p$ is the unique prime dividing $m^2 p$ to an odd exponent, every odd square-prime has a unique representation as $m^2 p$. Let $A : \Z_{\Ge 0} \to \F_2$ denote the indicator function of odd square-primes. For any integer $X \Ge 16$, there are at most $\sum_{3 \Le p < \sqrt{X}} \sum_{\nu \Ge 2} \sqrt{X / p^\nu} = O(\sqrt{X} \log\log X)$ higher-power triples $(m, p, \nu)$ with $m \Ge 1$ odd, $p \Ge 3$ prime, $\nu \Ge 2$, and $m^2 p^\nu < X$. Adding them back into \eqref{eq:harvey-id} with multiplicities preserved cancels all $\nu \Ge 2$ terms in $\F_2[[x]]$ and recovers $A$ on $[0, X)$.

The second input is the sub-$M \log M$ deterministic integer multiplication theorem of \citet{openai2026intmul}.

\begin{theorem}
\label{thm:openai}
A fixed deterministic MTM multiplies any two $M$-bit integers in worst-case bit time
\begin{equation}
\label{eq:openai-mul}
  M_{\Z}(M) = O\Bigl(M \bigl(\log(M + 2)\bigr)^{1 - \kappa}\Bigr), \qquad \kappa := 2^{-182}.
\end{equation}
\end{theorem}

Because each tape head moves at most one cell per step across a fixed number of work tapes (Definition~\ref{def:mtm}), the working space of the machine in Theorem~\ref{thm:openai} is automatically $O(M_{\Z}(M)) = O(M \log(M + 2))$ bits.

\subsection{Squarefree moduli and encoding parameters}
\label{subsec:moduli}

Let $\bN{W_3}$ be the least odd primorial with $\bN{W_3} \Ge \exp(20 \bN{N_2} \bN{N_3})$. By \eqref{eq:logs} and the prime number theorem \citep{montgomery2007multiplicative},
\begin{equation}
\label{eq:W-est}
  \log \bN{W_3} = (20 + o(1)) \bN{N_2} \bN{N_3}, \qquad \bN{W_3} = \bN{N_1^{\kC{(20 + o(1))} \bN{N_3}}}, \qquad \omega(\bN{W_3}) = (20 + o(1)) \bN{N_2}.
\end{equation}
For any odd squarefree integer $U$, define the quadratic-residue count
\begin{equation}
\label{eq:rho-def}
  \rho(U) := \prod_{p \mid U} \frac{p + 1}{2}, \qquad \frac{\rho(U)}{U} = 2^{-\omega(U)} \prod_{p \mid U} \biggl(1 + \frac{1}{p}\biggr),
\end{equation}
which equals the number of squares in $\Z / U \Z$ and the size of any translate of $d$ times the set of squares whenever $\gcd(d, U) = 1$. Since $20 \log 2 > 12$ and $\prod_{p \mid \bN{W_3}} (1 + 1 / p) = O(\bN{N_2} \bN{N_3}) = \bN{N_1^{\kC{o(1)}}}$ by Mertens' theorem \citep[Theorem~2.7]{montgomery2007multiplicative}, \eqref{eq:W-est} and \eqref{eq:rho-def} yield
\begin{equation}
\label{eq:rho-W}
  \frac{\rho(\bN{W_3})}{\bN{W_3}} = \bN{N_1^{\kC{-20 \log 2 + o(1)}}}, \qquad \frac{\rho(\bN{W_3})}{\bN{W_3}} \Le \bN{N_1^{-12}}
\end{equation}
for large $\bN{N}$.

The next lemma constructs the squarefree block modulus $\bN{W_1} = \Theta(\bN{N_1})$ and the decoupled verification modulus $\pNC{W_2} = \bN{N_1^{\kC{2} \pNC{c} \kC{+ 11 + o(1)}}}$ inside $\bN{W_3}$.

\begin{lemma}
\label{lem:moduli}
Let $\pNC{c} \Ge 2$ be the exponent in \eqref{eq:aks-cost}. For large $\bN{N}$, there exist squarefree odd integers $\bN{W_1}$ and $\pNC{W_2}$ with $\bN{W_1} \mid \pNC{W_2} \mid \bN{W_3}$, computable in $\bN{N_1^{\kC{O(1)}}}$ bit operations and $O(\bN{N_1})$ bits of working space, such that
\begin{equation}
\label{eq:W1-W2}
  \begin{aligned}
    \frac{\bN{N_1}}{2000} &\Le \bN{W_1} \Le \frac{\bN{N_1}}{500}, &
    \frac{\rho(\bN{W_1})}{\bN{W_1}} &= \exp\biggl(-(1 + o(1)) \frac{\bN{N_2} \log 2}{\bN{N_3}}\biggr), \\
    \bN{N_1^{\kC{2} \pNC{c} \kC{+ 11}}} &\Le \pNC{W_2} \Le \bN{N_1^{\kC{2} \pNC{c} \kC{+ 12}}}, &
    2^{\omega(\pNC{W_2})} &= \bN{N_1^{\kC{o(1)}}}.
  \end{aligned}
\end{equation}
\end{lemma}

\begin{proof}[Proof of Lemma~\ref{lem:moduli}]
Let $p_1 = 2 < p_2 = 3 < \dotsb$ denote the primes in ascending order, and choose the minimal index $\bN{k} \Ge 2$ such that
\begin{equation*}
  \bN{U_1} := \prod_{i=2}^{\bN{k}} p_i \Ge \frac{\bN{\widehat{N}_1}}{2000}.
\end{equation*}
By minimality of $\bN{k}$, \eqref{eq:Nhat}, and the prime number theorem \citep{montgomery2007multiplicative},
\begin{equation}
\label{eq:U1-bounds}
  \frac{\bN{\widehat{N}_1}}{2000} \Le \bN{U_1} < \frac{\bN{p_k} \bN{\widehat{N}_1}}{2000}, \qquad \bN{p_k} = (1 + o(1)) \bN{N_2}.
\end{equation}
Set $\bN{r} := 1000 \bN{U_1} / \bN{\widehat{N}_1}$. When $\bN{U_1} > \bN{\widehat{N}_1} / 500$, \eqref{eq:U1-bounds} yields $2 < \bN{r} < \bN{p_k} / 2$. Applying Bertrand's postulate \citep[Theorem~418]{hardy2008introduction} to $\lfloor \bN{r} \rfloor \Ge 2$ then produces an odd prime $\bN{p^\ast}$ satisfying
\begin{equation*}
  \bN{r} < \lfloor \bN{r} \rfloor + 1 \Le \bN{p^\ast} < 2 \lfloor \bN{r} \rfloor \Le 2 \bN{r} < \bN{p_k},
\end{equation*}
so $\bN{p^\ast} \mid \bN{U_1}$. Define
\begin{equation*}
  \bN{W_1} :=
  \begin{cases}
    \bN{U_1}, & \bN{U_1} \Le \bN{\widehat{N}_1} / 501, \\
    \bN{U_1} / 3, & \bN{\widehat{N}_1} / 501 < \bN{U_1} \Le \bN{\widehat{N}_1} / 500, \\
    \bN{U_1} / \bN{p^\ast}, & \bN{U_1} > \bN{\widehat{N}_1} / 500.
  \end{cases}
\end{equation*}
By \eqref{eq:Nhat}, for large $\bN{N}$ we obtain (noting $3 \mid \bN{U_1}$ since $\bN{k} \Ge 2$)
\begin{equation*}
  \frac{\bN{N_1}}{2000} \Le \bN{W_1} \Le \frac{\bN{N_1} + 2}{501} \Le \frac{\bN{N_1}}{500}, \qquad
  \frac{\bN{U_1}}{3} \in \biggl(\frac{\bN{N_1}}{1503},\, \frac{\bN{N_1} + 2}{1500}\biggr], \qquad
  \frac{\bN{U_1}}{\bN{p^\ast}} \in \biggl(\frac{\bN{\widehat{N}_1}}{2000},\, \frac{\bN{\widehat{N}_1}}{1000}\biggr)
\end{equation*}
in the three cases respectively, so $\bN{W_1} \in [\bN{N_1} / 2000, \bN{N_1} / 500]$ in every case. Deleting at most one prime factor from $\bN{U_1}$ multiplies $\rho(\bN{U_1}) / \bN{U_1}$ by less than $2$, while $\omega(\bN{U_1}) = \pi(\bN{p_k}) - 1 = (1 + o(1)) \bN{N_2} / \bN{N_3}$ by \eqref{eq:U1-bounds} and the prime number theorem. Combining \eqref{eq:rho-def} with Mertens' theorem \citep[Theorem~2.7]{montgomery2007multiplicative} gives the stated asymptotic for $\rho(\bN{W_1}) / \bN{W_1}$.

To form $\pNC{W_2}$, multiply $\bN{W_1}$ successively by consecutive odd primes $p > \bN{p_k}$ until first reaching or exceeding $\bN{\widehat{N}_1^{\kC{2} \pNC{c} \kC{+ 11}}}$, and let $\pNC{p_m}$ be the largest prime factor of $\pNC{W_2}$. Because $\pNC{W_2}$ is the odd primorial up to $\pNC{p_m}$ divided by at most one prime at most $\bN{p_k}$, minimality gives $\pNC{W_2} / \pNC{p_m} < \bN{\widehat{N}_1^{\kC{2} \pNC{c} \kC{+ 11}}} \Le \pNC{W_2}$, and hence
\begin{equation*}
  \vartheta(\pNC{p_{m \kC{- 1}}}) - \log(2 \bN{p_k}) < (2 \pNC{c} + 11) \log \bN{\widehat{N}_1} \Le \vartheta(\pNC{p_m}).
\end{equation*}
Since $\log(2 \bN{p_k}) = O(\bN{N_3}) = o(\bN{N_2})$ by \eqref{eq:U1-bounds} and $\log \bN{\widehat{N}_1} = \bN{N_2} + o(1)$ by \eqref{eq:Nhat}, the prime number theorem \citep{montgomery2007multiplicative} yields $\pNC{p_m} = (2 \pNC{c} + 11 + o(1)) \bN{N_2}$, which is smaller than the largest prime factor $(20 + o(1)) \bN{N_2} \bN{N_3}$ of $\bN{W_3}$ by \eqref{eq:W-est}, so $\bN{W_1} \mid \pNC{W_2} \mid \bN{W_3}$ for large $\bN{N}$. Minimality of $\pNC{p_m}$ and the prime number theorem \citep{montgomery2007multiplicative} also give
\begin{equation*}
  \pNC{W_2} < \pNC{p_m} \bN{\widehat{N}_1^{\kC{2} \pNC{c} \kC{+ 11}}} \Le \bN{N_1^{\kC{2} \pNC{c} \kC{+ 12}}}, \qquad
  \omega(\pNC{W_2}) = \pi(\pNC{p_m}) - O(1) = (2 \pNC{c} + 11 + o(1)) \frac{\bN{N_2}}{\bN{N_3}},
\end{equation*}
which implies $2^{\omega(\pNC{W_2})} = \bN{N_1^{\kC{o(1)}}}$ and proves \eqref{eq:W1-W2}. Finally, finding all primes up to $\pNC{p_m} = O(\bN{N_2})$ and locating $\bN{p^\ast}$ by trial division, together with forming the $O(\bN{N_2})$-bit products $\bN{W_1}$ and $\pNC{W_2}$, takes $\operatorname{poly}(\bN{N_2}) = o(\bN{N_1})$ bit operations and $O(\bN{N_2}) = o(\bN{N_1})$ bits of working space.
\end{proof}

Define the quotient $\bN{Q}$, the $\Theta(\bN{N_2})$-scale parameters $\bN{R_1}, \bN{R_2}, \pNC{R_3}, \pNC{R_4}$, the syndrome width $\pNC{B_1}$, the packing height $\pNC{B_2}$, the segment length $\pNC{L_1}$, and the aligned bound $\pNC{n}$ by
\begin{equation}
\label{eq:params}
  \begin{aligned}
    \bN{Q} &:= \frac{\bN{W_3}}{\bN{W_1}}, &
    \bN{R_1} &:= \lceil \bN{N_2} \rceil, &
    \bN{R_2} &:= \lceil \log_2 \bN{W_1} \rceil, \\
    \pNC{R_3} &:= \bigl\lceil (3 \pNC{c} + 15) \bN{N_2} \bigr\rceil, &
    \pNC{R_4} &:= \bigl\lceil (3 \pNC{c} + 22) \bN{N_2} \bigr\rceil, &
    \pNC{B_1} &:= 2 \bN{R_2} \pNC{R_3}, \\
    \pNC{B_2} &:= \biggl\lfloor \frac{\bN{N_1}}{12 \pNC{R_4}} \biggr\rfloor, &
    \pNC{L_1} &:= 2 \pNC{B_2} \bN{W_3} \biggl\lceil \frac{\bN{N} + 1}{2 \bN{R_1} \pNC{B_2} \bN{W_3}} \biggr\rceil, &
    \pNC{n} &:= \bN{R_1} \pNC{L_1}.
  \end{aligned}
\end{equation}
Then $\bN{W_1} \mid \pNC{W_2} \mid \bN{W_3} \mid \pNC{L_1} \mid \pNC{n}$, and the interval $[0, \pNC{n})$ decomposes into $\bN{R_1}$ disjoint segments and $\pNC{n} / \pNC{W_2}$ disjoint verification blocks
\begin{equation}
\label{eq:segments}
  \pNC{\mathcal{S}_{\kC{s}}} := [s \pNC{L_1}, (s + 1) \pNC{L_1}) \quad (0 \Le s < \bN{R_1}), \qquad
  \pNC{\mathcal{B}_{\kC{j}}} := [j \pNC{W_2}, (j + 1) \pNC{W_2}) \quad (0 \Le j < \pNC{n} / \pNC{W_2}).
\end{equation}
Moreover, $\pNC{n} = (1 + o(1)) \bN{N}$, and \eqref{eq:W1-W2} and \eqref{eq:params} give
\begin{equation}
\label{eq:param-scales}
  \bN{R_1}, \bN{R_2}, \pNC{R_3}, \pNC{R_4} = \Theta(\bN{N_2}), \qquad \pNC{B_1} = \Theta(\bN{N_2^2}), \qquad \pNC{B_2} = \Theta\biggl(\frac{\bN{N_1}}{\bN{N_2}}\biggr).
\end{equation}

\begin{figure}[!htb]
\centering
\includegraphics[width=\linewidth]{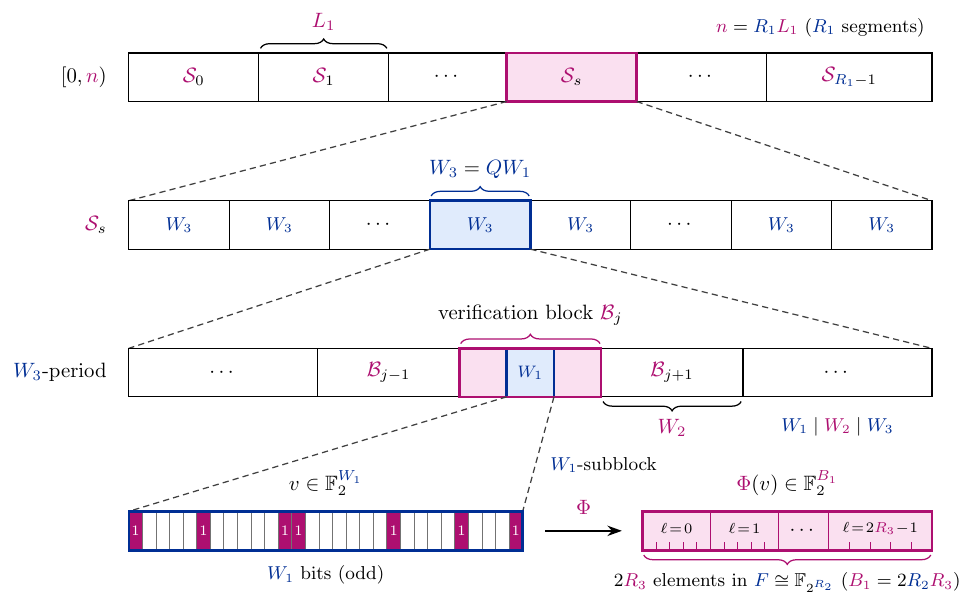}
\caption{Multi-scale decomposition of $[0, \pNC{n})$ into $\bN{R_1}$ segments $\pNC{\mathcal{S}_{\kC{s}}}$ of length $\pNC{L_1}$ \eqref{eq:segments}, $\bN{W_3}$-periods with $\bN{W_3} = \bN{Q} \bN{W_1}$, $\pNC{W_2}$-blocks $\pNC{\mathcal{B}_{\kC{j}}}$, and $\bN{W_1}$-subblocks ($\bN{W_1} \mid \pNC{W_2} \mid \bN{W_3}$), together with the linear syndrome map $\pNC{\Phi} : \F_2^{\bN{W_1}} \to \F_2^{\pNC{B_1}}$ of \eqref{eq:Phi}.}
\label{fig:hierarchy}
\end{figure}

Next we construct the binary syndrome map on $\bN{W_1}$-blocks. Construct an irreducible degree-$\bN{R_2}$ polynomial over $\F_2$ in $\operatorname{poly}(\bN{N_2})$ bit operations via the algorithm of \citet{shoup1990new} to realize the finite field $\bN{F} \cong \F_{2^{\bN{R_2}}}$. Because $\bN{W_1} \Ge 3$ is odd, we have $\bN{W_1} \Le 2^{\bN{R_2}} - 1$. Identify each $u \in \{0, \dotsc, \bN{W_1} - 1\}$ with the nonzero element $\bN{\xi_{\kC{u}}} \in \bN{F^{\kC{\times}}}$ whose polynomial coefficients are the binary digits of $u + 1$, and define the $\F_2$-linear syndrome map $\pNC{\Phi} : \F_2^{\bN{W_1}} \to \bN{F^{\kC{2 \pNC{R_3}}}} \cong \F_2^{\pNC{B_1}}$ by
\begin{equation}
\label{eq:Phi}
  \pNC{\Phi}(v) := \Biggl(\sum_{u=0}^{\bN{W_1}-1} v_u \bN{\xi_{\kC{u}}^{\kC{j}}}\Biggr)_{0 \Le j < 2 \pNC{R_3}}, \qquad v = (v_0, \dotsc, v_{\bN{W_1}-1}) \in \F_2^{\bN{W_1}}.
\end{equation}
Write $\pNC{\phi}(u) := \pNC{\Phi}(e_u) \in \F_2^{\pNC{B_1}}$ for the $u$-th basis vector $e_u \in \F_2^{\bN{W_1}}$, and let $\pNC{\phi_{\kC{t}}}(u) \in \{0, 1\}$ be its $t$-th bit for $0 \Le t < \pNC{B_1}$. Evaluating $\pNC{\phi}(u)$ on the fly by iteratively multiplying by $\bN{\xi_{\kC{u}}}$ via schoolbook arithmetic in $\bN{F}$ takes $O(\pNC{R_3} \bN{R_2^2}) = O(\bN{N_2^3})$ bit operations with no lookup table. Figure~\ref{fig:hierarchy} summarizes the resulting hierarchy of scales and the syndrome map \eqref{eq:Phi}.

\subsection{Prime crowding, representation multiplicities, and divisor second moment}
\label{subsec:nt-bounds}

We establish a self-contained short-interval prime crowding bound via Selberg's sieve \citep{selberg1947elementary}.

\begin{lemma}
\label{lem:crowding}
There exist absolute constants $W_0 \Ge 256$ and $C_0 > 0$ such that for all sufficiently large $X$, every squarefree integer $W$ with $W_0 \Le W \Le (\log X) / 12$ and $W \mid X$, and every integer $k$ with $1 \Le k \Le \sqrt{W} / 2$, the number of blocks $[j W, (j + 1) W) \subset [\sqrt{X}, X)$ containing at least $k$ primes is at most
\begin{equation}
\label{eq:crowding}
  \frac{2 X}{W} \biggl(\frac{60 e W}{\log X}\biggr)^k + W^k X^{2/3} (C_0 \log X)^{2 k}.
\end{equation}
\end{lemma}

\begin{proof}[Proof of Lemma~\ref{lem:crowding}]
Define the block-index range and sieve threshold
\begin{equation*}
  \mathcal{J} := \bigl\{j \in \Z : \sqrt{X} / W \Le j < X / W\bigr\}, \qquad y := X^{1/3}.
\end{equation*}
For each $k$-subset $\mathcal{H} = \{u_1 < \dotsb < u_k\} \subset [0, W)$ with $\gcd(u_i, W) = 1$, define the sifted count
\begin{equation*}
  s(\mathcal{H}; \mathcal{J}, y) := \#\Biggl\{j \in \mathcal{J} : p \nmid \prod_{i=1}^{k} (j W + u_i) \text{ for all } p \Le y\Biggr\}.
\end{equation*}
Every prime $p = j W + u \in [j W, (j + 1) W)$ with $j \in \mathcal{J}$ satisfies $\gcd(u, W) = 1$ and has no prime factor at most $y$. By the $k$-th binomial moment, the number of blocks containing at least $k$ primes is at most $\sum_{\mathcal{H}} s(\mathcal{H}; \mathcal{J}, y)$, summed over all such $k$-subsets $\mathcal{H}$.

For each prime $p$, define the local root count
\begin{equation*}
  \eta_{\mathcal{H}}(p) := \#\Biggl\{j \bmod p : p \mid \prod_{i=1}^{k} (j W + u_i)\Biggr\}.
\end{equation*}
Then $\eta_{\mathcal{H}}(p) = 0$ for $p \mid W$, $\eta_{\mathcal{H}}(p) \Le \min(k, p)$ for $p \nmid W$, and $\eta_{\mathcal{H}}(p) = k < p$ for $p > W$ since $W$ is invertible modulo $p$ and $0 \Le u_1 < \dotsb < u_k < W < p$. If $\eta_{\mathcal{H}}(p) = p$ for some $p \Le W$, then $s(\mathcal{H}; \mathcal{J}, y) = 0$. Otherwise, extend $\eta_{\mathcal{H}}$ multiplicatively to squarefree integers $d$ and define
\begin{equation}
\label{eq:G-def}
  G_{\mathcal{H}}(y) := \sum_{\substack{d \Le y \\ \gcd(d, W) = 1}} \mu^2(d) \prod_{p \mid d} \frac{\eta_{\mathcal{H}}(p)}{p - \eta_{\mathcal{H}}(p)}.
\end{equation}
Applying Selberg's sieve \citep[Theorem~3.2]{montgomery2007multiplicative} over primes $p \Le y$ with $p \nmid W$ yields
\begin{equation}
\label{eq:selberg-main}
  s(\mathcal{H}; \mathcal{J}, y) \Le \frac{|\mathcal{J}|}{G_{\mathcal{H}}(y)} + \Biggl(\sum_{d \Le y} \mu^2(d) \eta_{\mathcal{H}}(d)\Biggr)^2.
\end{equation}
Using $\eta_{\mathcal{H}}(d) \Le k^{\omega(d)}$, $1 \Le y / d$ for $d \Le y$, and $1 + k / p \Le e^{k / p}$ together with Mertens' theorem \citep[Theorem~2.7]{montgomery2007multiplicative}, the remainder sum in \eqref{eq:selberg-main} satisfies
\begin{equation*}
  \sum_{d \Le y} \mu^2(d) \eta_{\mathcal{H}}(d)
  \Le y \sum_{d \Le y} \frac{\mu^2(d) k^{\omega(d)}}{d}
  \Le y \prod_{p \Le y} \biggl(1 + \frac{k}{p}\biggr)
  \Le y (C_0 \log X)^k
\end{equation*}
for an absolute constant $C_0 > 0$. Summing the squared remainder over at most $W^k$ tuples contributes at most $W^k X^{2/3} (C_0 \log X)^{2 k}$.

Define the primorials, shifted sieve level, and main-term sum
\begin{gather*}
  \Pi_1 := \prod_{p \Le W} p, \qquad
  \widetilde{\Pi}_1 := \prod_{\substack{p \Le W \\ p \nmid W}} p, \qquad
  y_1 := \frac{y}{\Pi_1}, \\
  \Sigma_0 := \sum_{\substack{r \Le y_1 \\ \gcd(r, \Pi_1) = 1}} \frac{\mu^2(r) k^{\omega(r)}}{r}.
\end{gather*}
By Chebyshev's estimate \citep[Section~2.2]{montgomery2007multiplicative}, $\Pi_1 \Le e^{2 W} \Le X^{1/6}$, so $y_1 \Ge X^{1/6}$ and $\log y_1 \Ge (\log X) / 6$. Factoring $d = d_1 d_2$ with $d_1 \mid \widetilde{\Pi}_1$, $d_2 \Le y_1$, and $\gcd(d_2, \Pi_1) = 1$ in \eqref{eq:G-def}, and noting that $1 + \eta_{\mathcal{H}}(p) / (p - \eta_{\mathcal{H}}(p)) = (1 - \eta_{\mathcal{H}}(p) / p)^{-1}$ while $k / (p - k) > k / p$ for $p > W$, gives
\begin{equation}
\label{eq:G-lower}
  G_{\mathcal{H}}(y) \Ge \prod_{p \Le W} \biggl(1 - \frac{\eta_{\mathcal{H}}(p)}{p}\biggr)^{-1} \cdot \Sigma_0.
\end{equation}
Let $\tau_k(d)$ count ordered $k$-tuples $(a_1, \dotsc, a_k) \in \Z_{\Ge 1}^k$ with $a_1 \dotsm a_k = d$, so that
\begin{equation*}
  \tau_k(p^\nu) = \binom{k + \nu - 1}{\nu} \Le k^\nu.
\end{equation*}
Write each $d$ coprime to $\Pi_1$ uniquely as $d = r t$ with $r$ squarefree, $t$ squarefull, and $\gcd(r, t) = 1$. Since $k \Le \sqrt{W} / 2 < p / 2$ for every $p > W$, we have
\begin{equation*}
  \sum_{\nu \Ge 2} \frac{\tau_k(p^\nu)}{p^\nu} \Le \sum_{\nu \Ge 2} \biggl(\frac{k}{p}\biggr)^\nu \Le \frac{2 k^2}{p^2}, \qquad
  \sum_{p > W} \frac{1}{p^2} < \sum_{m > W} \frac{1}{m (m - 1)} = \frac{1}{W}.
\end{equation*}
Using $\tau_k(r) = k^{\omega(r)}$ and $2 k^2 / W \Le 1 / 2$ therefore yields
\begin{equation*}
  \sum_{\substack{d \Le y_1 \\ \gcd(d, \Pi_1) = 1}} \frac{\tau_k(d)}{d}
  \Le \Sigma_0 \prod_{p > W} \biggl(1 + \frac{2 k^2}{p^2}\biggr)
  \Le \Sigma_0 \exp\biggl(\frac{2 k^2}{W}\biggr) \Le 2 \Sigma_0.
\end{equation*}
Restricting to $1 \Le a_i \Le y_1^{1/k}$ and factoring each $m \Le y_1^{1/k}$ into $W$-smooth and $\Pi_1$-coprime parts gives
\begin{equation*}
  2 \Sigma_0 \Ge \Biggl(\sum_{\substack{a \Le y_1^{1/k} \\ \gcd(a, \Pi_1) = 1}} \frac{1}{a}\Biggr)^k, \qquad
  \frac{\log y_1}{k} \Le \sum_{m \Le y_1^{1/k}} \frac{1}{m} \Le \prod_{p \Le W} \biggl(1 - \frac{1}{p}\biggr)^{-1} \sum_{\substack{a \Le y_1^{1/k} \\ \gcd(a, \Pi_1) = 1}} \frac{1}{a}.
\end{equation*}
By Mertens' theorem \citep[Theorem~2.7]{montgomery2007multiplicative}, $\prod_{p \Le W} (1 - 1 / p) \Ge 1 / (2 \log W)$ for $W \Ge W_0$, which implies
\begin{equation}
\label{eq:sigma0-lb}
  \Sigma_0 \Ge \frac{1}{2} \biggl(\frac{\log y_1}{2 k \log W}\biggr)^k.
\end{equation}

It remains to bound the sum $\Sigma := \sum_{\mathcal{H}} \prod_{p \Le W} (1 - \eta_{\mathcal{H}}(p) / p)$ arising when summing $|\mathcal{J}| / G_{\mathcal{H}}(y)$ via \eqref{eq:G-lower} over $\mathcal{H}$. For each prime $p \mid \widetilde{\Pi}_1$, substituting $a \equiv -j W \pmod p$ expresses the local factor as
\begin{equation*}
  1 - \frac{\eta_{\mathcal{H}}(p)}{p} = \frac{1}{p} \sum_{a \bmod p} \prod_{i=1}^{k} \ind_{p \nmid (u_i - a)}.
\end{equation*}
For each residue $a \bmod \widetilde{\Pi}_1$, let $a' \in [0, \Pi_1)$ be the unique integer satisfying $a' \equiv 0 \pmod{W}$ and $a' \equiv a \pmod{\widetilde{\Pi}_1}$, and define
\begin{equation*}
  \mathcal{N}(a) := \#\bigl\{m \in [-a', W - a') : \gcd(m, \Pi_1) = 1\bigr\}.
\end{equation*}
For any $u \in [0, W)$, the shifted integer $m := u - a' \in [-a', W - a')$ satisfies $\gcd(m, \Pi_1) = 1$ if and only if $\gcd(u, W) = 1$ and $p \nmid (u - a)$ for every $p \mid \widetilde{\Pi}_1$. Multiplying over $p \mid \widetilde{\Pi}_1$ by the Chinese remainder theorem and summing over all $k$-subsets $\mathcal{H}$ therefore gives $\binom{\mathcal{N}(a)}{k} \Le \mathcal{N}(a)^k / k!$ per residue $a$, whence
\begin{equation}
\label{eq:sigma-ub}
  \Sigma \Le \frac{1}{k! \, \widetilde{\Pi}_1} \sum_{a \bmod \widetilde{\Pi}_1} \mathcal{N}(a)^k.
\end{equation}
Set $z := \lfloor W^{1/3} \rfloor \Le W$. Applying Selberg's sieve \citep[Theorem~3.2]{montgomery2007multiplicative} at level $z$ together with the lower bound
\begin{equation*}
  \sum_{d \Le z} \frac{\mu^2(d)}{\varphi(d)} \Ge \sum_{m \Le z} \frac{1}{m} \Ge \log z
\end{equation*}
gives
\begin{equation}
\label{eq:N-selberg}
  \mathcal{N}(a) \Le \frac{W}{\log z} + z^2 \Le \frac{5 W}{\log W}
\end{equation}
for $W \Ge W_0$. Substituting \eqref{eq:N-selberg} into \eqref{eq:sigma-ub} yields $\Sigma \Le (5 W / \log W)^k / k!$. Combining \eqref{eq:selberg-main} and \eqref{eq:G-lower} with \eqref{eq:sigma0-lb}, $|\mathcal{J}| \Le X / W$, $k! \Ge (k / e)^k$, and $\log y_1 \Ge (\log X) / 6$ gives
\begin{equation*}
  \sum_{\mathcal{H}} \frac{|\mathcal{J}|}{G_{\mathcal{H}}(y)}
  \Le \frac{|\mathcal{J}| \Sigma}{\Sigma_0}
  \Le \frac{2 X}{W} \cdot \frac{1}{k!} \biggl(\frac{5 W}{\log W}\biggr)^k \biggl(\frac{2 k \log W}{\log y_1}\biggr)^k
  \Le \frac{2 X}{W} \biggl(\frac{60 e W}{\log X}\biggr)^k,
\end{equation*}
which together with the remainder bound establishes \eqref{eq:crowding}.
\end{proof}

Call a $\bN{W_1}$-block $[i \bN{W_1}, (i + 1) \bN{W_1}) \subset [\sqrt{\pNC{n}}, \pNC{n})$ crowded if it contains more than $\pNC{R_3}$ primes. The next lemma bounds the cost of deterministic primality-testing repair on crowded $\pNC{W_2}$-blocks.

\begin{lemma}
\label{lem:crowded-aks}
The number of $\pNC{W_2}$-blocks $\pNC{\mathcal{B}_{\kC{j}}} \subset [\sqrt{\pNC{n}}, \pNC{n})$ in \eqref{eq:segments} containing a crowded $\bN{W_1}$-block is
\begin{equation*}
  O\biggl(\frac{\pNC{n}}{\bN{W_1}} \bN{N_1^{\kC{-(3} \pNC{c} \kC{+ 15)}}} + \pNC{n^{\kC{2/3 + o(1)}}}\biggr).
\end{equation*}
Testing every integer in those blocks via AKS takes $O(\bN{N} / \bN{N_1^3})$ bit operations and $\bN{N_1^{\kC{O(1)}}}$ bits of working space.
\end{lemma}

\begin{proof}[Proof of Lemma~\ref{lem:crowded-aks}]
Since $60 e^2 < 500$, \eqref{eq:W1-W2} and \eqref{eq:params} imply that for large $\bN{N}$,
\begin{equation*}
  \bN{W_1} \Le \frac{\bN{N_1}}{500} < \frac{\log \pNC{n}}{60 e^2}, \qquad \pNC{R_3} + 1 = \Theta(\bN{N_2}) \Le \frac{\sqrt{\bN{W_1}}}{2}.
\end{equation*}
By \eqref{eq:crowding} of Lemma~\ref{lem:crowding} with $X = \pNC{n}$, $W = \bN{W_1}$, and $k = \pNC{R_3} + 1$, together with $e^{-\pNC{R_3}} \Le \bN{N_1^{\kC{-(3} \pNC{c} \kC{+ 15)}}}$ from \eqref{eq:params}, the number of crowded $\bN{W_1}$-blocks, and hence crowded $\pNC{W_2}$-blocks, is bounded by
\begin{equation*}
  \frac{2 \pNC{n}}{\bN{W_1}} e^{-(\pNC{R_3} + 1)} + \bN{W_1^{\kC{\pNC{R_3} + 1}}} \pNC{n^{\kC{2/3}}} (C_0 \log \pNC{n})^{2 \pNC{R_3} + 2}
  = O\biggl(\frac{\pNC{n}}{\bN{W_1}} \bN{N_1^{\kC{-(3} \pNC{c} \kC{+ 15)}}} + \pNC{n^{\kC{2/3 + o(1)}}}\biggr).
\end{equation*}
By \eqref{eq:W1-W2} and \eqref{eq:aks-cost}, testing all $\pNC{W_2} \Le \bN{N_1^{\kC{2} \pNC{c} \kC{+ 12}}}$ integers in each block via AKS at cost $O(\bN{N_1^{\pNC{c}}})$ each takes
\begin{equation*}
  O\biggl(\frac{\pNC{n}}{\bN{W_1}} \bN{N_1^{-3}} + \pNC{n^{\kC{2/3 + o(1)}}}\biggr) = O\biggl(\frac{\bN{N}}{\bN{N_1^3}}\biggr)
\end{equation*}
bit operations and $\bN{N_1^{\kC{O(1)}}}$ bits of working space.
\end{proof}

Because we evaluate $H_1, H_2, H_3$ as integer sums inside a prime field before reducing modulo $2$, we bound their representation counts pointwise by the divisor function
\begin{equation*}
  \tau(m) := \sum_{d \mid m} 1.
\end{equation*}

\begin{lemma}
\label{lem:multiplicity}
For every integer $m \Ge 1$ and each $i \in \{1, 2, 3\}$, the number $r_i(m)$ of pairs $(a, b)$ contributing to $x^m$ in $H_i$ in \eqref{eq:H123} satisfies $r_i(m) \Le \tau(m)$.
\end{lemma}

\begin{proof}[Proof of Lemma~\ref{lem:multiplicity}]
In any quadratic ring of integers $\mathcal{O}$ of class number $1$, each prime power $p^\nu \parallel m$ factors into at most $\nu + 1$ ideals of norm $p^\nu$, so $\mathcal{O}$ has at most $\prod_{p^\nu \parallel m} (\nu + 1) = \tau(m)$ ideals of norm $m$. For $H_1$, map $(a, b) \mapsto (a + 2 b \sqrt{-1}) \subset \Z[\sqrt{-1}]$; among the four units $\{\pm 1, \pm \sqrt{-1}\}$, at most one places the generator in the open first quadrant, giving $r_1(m) \Le \tau(m)$. For $H_2$, map $(a, b) \mapsto (a + b \sqrt{-2}) \subset \Z[\sqrt{-2}]$; positivity of $a$ selects at most one of the units $\{\pm 1\}$, giving $r_2(m) \Le \tau(m)$.

For $H_3$, oddness of $a$ and $a \Ge 2 b$ force $a > 2 b > 0$. Map $(a, b) \mapsto (a + b \sqrt{2}) \subset \Z[\sqrt{2}]$, whose fundamental unit $1 + \sqrt{2}$ has norm $-1$, so the norm-$+1$ units are $\pm (1 + \sqrt{2})^{2 k} = \pm (3 + 2 \sqrt{2})^k$ with conjugate $(3 + 2 \sqrt{2})^{-k}$. Two generators of the same ideal with positive norm $m$ therefore satisfy
\begin{equation*}
  a_1 + b_1 \sqrt{2} = \pm (3 + 2 \sqrt{2})^k (a_2 + b_2 \sqrt{2})
\end{equation*}
for some $k \in \Z$, whence
\begin{equation*}
  \frac{a_1 + b_1 \sqrt{2}}{a_1 - b_1 \sqrt{2}} = (3 + 2 \sqrt{2})^{2 k} \cdot \frac{a_2 + b_2 \sqrt{2}}{a_2 - b_2 \sqrt{2}}.
\end{equation*}
Because $0 < b / a < 1 / 2$ and $(1 + \sqrt{2} / 2) / (1 - \sqrt{2} / 2) = 3 + 2 \sqrt{2}$, the ratio $(a + b \sqrt{2}) / (a - b \sqrt{2})$ lies strictly inside $(1, 3 + 2 \sqrt{2})$. The quotient of two numbers in $(1, 3 + 2 \sqrt{2})$ lies strictly between $(3 + 2 \sqrt{2})^{-1}$ and $3 + 2 \sqrt{2}$ and cannot equal $(3 + 2 \sqrt{2})^{2 k}$ for any $k \neq 0$. Thus $k = 0$, positivity of $a$ fixes the sign $+1$, and $r_3(m) \Le \tau(m)$.
\end{proof}

We control the frequency of carry overflows via an elementary second-moment bound for $\tau$.

\begin{lemma}
\label{lem:tau-moment}
For every real $X \Ge 1$,
\begin{equation}
\label{eq:tau-moment}
  \sum_{1 \Le m \Le X} \tau(m)^2 \Le X (\log X + 1)^3.
\end{equation}
\end{lemma}

\begin{proof}[Proof of Lemma~\ref{lem:tau-moment}]
Every pair $(d_1, d_2)$ of positive divisors of $m \Le X$ maps injectively to $(g, a, b) := (\gcd(d_1, d_2),\, d_1 / g,\, d_2 / g)$, which satisfies $g a b = \operatorname{lcm}(d_1, d_2) \mid m$. Summing over $1 \Le g, a, b \Le X$ gives
\begin{equation*}
  \sum_{1 \Le m \Le X} \tau(m)^2
  \Le \sum_{1 \Le g, a, b \Le X} \biggl\lfloor \frac{X}{g a b} \biggr\rfloor
  \Le X \Biggl(\sum_{1 \Le k \Le X} \frac{1}{k}\Biggr)^3
  \Le X (\log X + 1)^3.
\end{equation*}
\end{proof}

\section{Compressed convolution via integer multiplication}
\label{sec:conv}

\subsection{Extension field arithmetic and geometric transforms}
\label{subsec:field-K}

We construct a quartic extension $\pNC{K} \cong \F_{\pNC{p_0^4}}$ of a prime field with $\pNC{p_0} \asymp \pNC{n^{\kC{1/3}}}$ so that $|\pNC{K^{\kC{\times}}}| = \pNC{p_0^4} - 1 > 8 \pNC{n}$ and polynomial multiplication in $\pNC{K}[Y]$ reduces to Theorem~\ref{thm:openai} with constant-factor bit-length overhead.

\begin{lemma}
\label{lem:K-mul}
For all sufficiently large $\bN{N}$, a deterministic MTM can construct a prime $\pNC{p_0} \in [\pNC{n^{\kC{1/3}}}, 2 \pNC{n^{\kC{1/3}}}]$, an irreducible quartic polynomial $\pNC{P_4}(\zeta) \in \F_{\pNC{p_0}}[\zeta]$ defining $\pNC{K} := \F_{\pNC{p_0}}[\zeta] / (\pNC{P_4}(\zeta)) \cong \F_{\pNC{p_0^4}}$, and a primitive root $\pNC{q} \in \pNC{K^{\kC{\times}}}$ in $\pNC{n^{\kC{1/3 + o(1)}}}$ bit operations and $\pNC{n^{\kC{1/3 + o(1)}}}$ bits of working space. Represent each element of $\pNC{K}$ by $4$ residues in $[0, \pNC{p_0})$ of combined width $4 \lceil \log_2 \pNC{p_0} \rceil = \Theta(\bN{N_1})$ bits, and set the Kronecker slice width
\begin{equation}
\label{eq:B3-def}
  \pNC{B_3} := \bigl\lceil \log_2(32 \pNC{n} \pNC{p_0^2}) \bigr\rceil + 1 = \Theta(\bN{N_1}).
\end{equation}
Then two polynomials in $\pNC{K}[Y]$ of degree less than $J$ with $1 \Le J \Le 8 \pNC{n}$ can be multiplied in
\begin{equation}
\label{eq:K-mul}
  M_{\pNC{K}}(J) \Le M_{\Z}(7 J \pNC{B_3}) + O(J \bN{N_1} \bN{N_2})
\end{equation}
bit operations and $O(J \bN{N_1^2})$ bits of working space.
\end{lemma}

\begin{proof}[Proof of Lemma~\ref{lem:K-mul}]
Test consecutive integers starting from $\lceil \pNC{n^{\kC{1/3}}} \rceil$ with the AKS algorithm \citep{agrawal2004primes} to obtain the smallest prime $\pNC{p_0} \Ge \pNC{n^{\kC{1/3}}}$. By Bertrand's postulate \citep[Theorem~418]{hardy2008introduction} and \eqref{eq:aks-cost}, $\pNC{p_0} \Le 2 \pNC{n^{\kC{1/3}}}$, so this search takes $O(\pNC{n^{\kC{1/3}}} \bN{N_1^{\pNC{c}}})$ bit operations and $\bN{N_1^{\kC{O(1)}}}$ bits of working space. Construct an irreducible degree-$4$ polynomial $\pNC{P_4}(\zeta) \in \F_{\pNC{p_0}}[\zeta]$ via the algorithm of \citet{shoup1990new} in $O(\pNC{p_0^{\kC{1/2}}} \bN{N_1^{\kC{O(1)}}}) = O(\pNC{n^{\kC{1/6 + o(1)}}})$ bit operations. Factor $\pNC{p_0^4} - 1 = (\pNC{p_0} - 1)(\pNC{p_0} + 1)(\pNC{p_0^2} + 1)$ completely by trial division up to $\pNC{p_0}$ in $O(\pNC{n^{\kC{1/3}}} \bN{N_1^2})$ bit operations; any remaining cofactor $> 1$ of $\pNC{p_0^2} + 1$ is prime because $\sqrt{\pNC{p_0^2} + 1} < \pNC{p_0} + 1$. Then find a primitive root $\pNC{q} \in \pNC{K^{\kC{\times}}}$ via \citet{shparlinski1996finding} in $(\pNC{p_0^4})^{1/4 + o(1)} = \pNC{n^{\kC{1/3 + o(1)}}}$ bit operations and $\pNC{n^{\kC{1/3 + o(1)}}}$ bits of working space.

Given $f_1(Y), f_2(Y) \in \pNC{K}[Y]$ of degree less than $J$ with $1 \Le J \Le 8 \pNC{n}$, expand
\begin{equation*}
  f_1(Y) = \sum_{k=0}^{J-1} \sum_{a=0}^{3} u_{k,a} \zeta^a Y^k, \qquad 0 \Le u_{k,a} < \pNC{p_0},
\end{equation*}
and similarly for $f_2(Y)$. Substituting $\zeta \mapsto 2^{\pNC{B_3}}$ and $Y \mapsto 2^{7 \pNC{B_3}}$ sequentially forms two integers of at most $7 J \pNC{B_3}$ bits. Each unreduced $(\zeta^a Y^k)$-coefficient with $0 \Le a \Le 6$ is a sum of at most $4 J \Le 32 \pNC{n}$ products of integers less than $\pNC{p_0}$, hence strictly less than $32 \pNC{n} \pNC{p_0^2} < 2^{\pNC{B_3}}$ by \eqref{eq:B3-def}, preventing inter-slice carries. Invoking Theorem~\ref{thm:openai} at length $7 J \pNC{B_3}$ takes $M_{\Z}(7 J \pNC{B_3})$ bit operations and, by \eqref{eq:openai-mul} and the space bound following Theorem~\ref{thm:openai}, automatically uses $O(J \pNC{B_3} \log(J \pNC{B_3})) = O(J \bN{N_1^2})$ bits of working space. Reducing each slice modulo $\pNC{p_0}$ and $\pNC{P_4}(\zeta)$ via Barrett reduction using the algorithm of \citet{harvey2021integer} takes $O(\bN{N_1} \bN{N_2})$ bit operations per slice, proving \eqref{eq:K-mul}.
\end{proof}

Because $|\pNC{K^{\kC{\times}}}| = \pNC{p_0^4} - 1 \Ge \pNC{n^{\kC{4/3}}} - 1$, exceeding $8 \pNC{n}$ for large $\bN{N}$, the primitive root $\pNC{q} \in \pNC{K^{\kC{\times}}}$ has order exceeding every transform length $J \Le 4 \pNC{n}$. The next lemma bounds geometric-progression evaluation and interpolation over $\pNC{K}$.

\begin{lemma}
\label{lem:geom}
For any $1 \Le J \Le 4 \pNC{n}$, evaluating a polynomial in $\pNC{K}[Y]$ of degree less than $J$ at $1, \pNC{q}, \dotsc, \pNC{q^{\kC{J-1}}}$, or interpolating it from those values, takes
\begin{equation}
\label{eq:geom}
  O\bigl(M_{\pNC{K}}(2 J) + J \bN{N_1} \bN{N_2} + \bN{N_1} \bN{N_2^2}\bigr)
\end{equation}
bit operations and $O(J \bN{N_1^2})$ bits of working space on a deterministic MTM.
\end{lemma}

\begin{proof}[Proof of Lemma~\ref{lem:geom}]
Compute $\pNC{q^{\kC{-1}}} \in \pNC{K^{\kC{\times}}}$ in $O(\bN{N_1} \bN{N_2^2})$ bit operations via degree-$4$ extended GCD and half-GCD inversion in $\F_{\pNC{p_0}}$, then generate the chirp powers $\pNC{q^{\kC{-k(k-1)/2}}}$ ($0 \Le k < J$) and $\pNC{q^{\kC{k(k-1)/2}}}$ ($0 \Le k < 2 J - 1$) sequentially via \citet{harvey2021integer}. By the Bluestein identity
\begin{equation*}
  i j = \binom{i + j}{2} - \binom{i}{2} - \binom{j}{2},
\end{equation*}
multipoint evaluation at $1, \pNC{q}, \dotsc, \pNC{q^{\kC{J-1}}}$ reduces to one polynomial multiplication in $\pNC{K}[Y]$ of degree less than $2 J$ plus $O(J)$ operations in $\pNC{K}$, giving \eqref{eq:geom} by Lemma~\ref{lem:K-mul} and \eqref{eq:K-mul}.

For interpolation of values $y_0, \dotsc, y_{J-1} \in \pNC{K}$ by a polynomial $f(Y) \in \pNC{K}[Y]$ of degree less than $J$, following \citet{bostan2005polynomial}, define the $\pNC{q}$-binomial polynomial
\begin{equation*}
  P_{\pNC{q}}(Y) := \prod_{j=0}^{J-1} (Y - \pNC{q^{\kC{j}}}).
\end{equation*}
Because $\operatorname{ord}(\pNC{q}) = \pNC{p_0^4} - 1 > 4 \pNC{n} \Ge J$, all differences $\pNC{q^{\kC{m}}} - 1$ for $1 \Le m \Le J$ are nonzero. Both the coefficients of $P_{\pNC{q}}(Y)$ and the barycentric weights $w_j := 1 / P_{\pNC{q}}'(\pNC{q^{\kC{j}}})$ therefore satisfy sequential one-step recurrences requiring $O(J)$ multiplications and one Montgomery batch inversion \citep{montgomery1987speeding} in $\pNC{K}$. The batch inversion uses one inversion in $\pNC{K}$, which reduces via degree-$4$ extended GCD to $O(1)$ half-GCD inversions in $\F_{\pNC{p_0}}$ in $O(\bN{N_1} \bN{N_2^2})$ bit operations, plus $O(J)$ multiplications in $\pNC{K}$. Expanding $(Y - \pNC{q^{\kC{j}}})^{-1} = -\pNC{q^{\kC{-j}}} \sum_{k \Ge 0} \pNC{q^{\kC{-k j}}} Y^k$ inside the Lagrange formula
\begin{equation*}
  f(Y) \equiv P_{\pNC{q}}(Y) \sum_{j=0}^{J-1} \frac{y_j w_j}{Y - \pNC{q^{\kC{j}}}} \pmod{Y^J}
\end{equation*}
reduces interpolation to one Bluestein chirp evaluation at $\pNC{q^{\kC{-k}}}$ and one truncated product of degree less than $2 J$ with $P_{\pNC{q}}(Y)$ over $\pNC{K}$, completing interpolation in bit time \eqref{eq:geom} and $O(J \bN{N_1^2})$ bits of working space.
\end{proof}

\subsection{Exact digit-sum carry detection}
\label{subsec:carry}

A single companion sum detects every base-$2^b$ carry with zero false negatives.

\begin{lemma}
\label{lem:carry}
Let $b \Ge 1$ and $L \Ge 1$ be integers, and let $C_0, \dotsc, C_{L-1} \in \Z_{\Ge 0}$. Define
\begin{equation*}
  I := \sum_{j=0}^{L-1} C_j 2^{b j}, \qquad E := \sum_{j=0}^{L-1} C_j,
\end{equation*}
and let $I = \sum_{j \Ge 0} d_j 2^{b j}$ with $0 \Le d_j < 2^b$ be the base-$2^b$ expansion of $I$. Then
\begin{equation}
\label{eq:carry}
  \sum_{j \Ge 0} d_j \Le E,
\end{equation}
with equality if and only if $C_j < 2^b$ for all $0 \Le j < L$; then $d_j = C_j$ for $0 \Le j < L$ and $d_j = 0$ for $j \Ge L$.
\end{lemma}

\begin{proof}[Proof of Lemma~\ref{lem:carry}]
Set $C_j := 0$ for $j \Ge L$ and $\gamma_0 := 0$, and define carries $\gamma_{j+1} \in \Z_{\Ge 0}$ recursively by $C_j + \gamma_j = d_j + 2^b \gamma_{j+1}$ for all $j \Ge 0$, with $\gamma_j = 0$ for all sufficiently large $j$. Summing over $j \Ge 0$ gives
\begin{equation*}
  E - \sum_{j \Ge 0} d_j = (2^b - 1) \sum_{j \Ge 1} \gamma_j \Ge 0.
\end{equation*}
Because $2^b - 1 \Ge 1$ and every $\gamma_j \Ge 0$, equality holds if and only if $\gamma_j = 0$ for all $j \Ge 1$, which is equivalent to $C_j = d_j < 2^b$ for all $0 \Le j < L$.
\end{proof}

\subsection{Compressed convolution and segment evaluation}
\label{subsec:compressed-A}

With $\pNC{R_4}, \pNC{B_2}$ from \eqref{eq:params}, let $(f_r)_{0 \Le r < m}$ be binary with $\bN{W_3} \mid m$ and set $P := \lceil m / (\pNC{B_2} \bN{W_3}) \rceil$. Extend $f_r := 0$ for $r \Ge m$ and pack $\pNC{B_2}$ bits of each column $u \in \{0, \dotsc, \bN{W_3} - 1\}$ into $\F_{\pNC{p_0}} \subset \pNC{K}$ with $\pNC{R_4}$-bit spacing:
\begin{equation}
\label{eq:K-pack}
  \widetilde{f}_u(Y) := \sum_{k=0}^{P-1} \Biggl(\sum_{j=0}^{\pNC{B_2} - 1} f_{(k \pNC{B_2} + j) \bN{W_3} + u} \, 2^{\pNC{R_4} j}\Biggr) Y^k \in \F_{\pNC{p_0}}[Y] \subset \pNC{K}[Y].
\end{equation}
We extend the syndrome coordinate bits $\pNC{\phi_{\kC{t}}}$ of \eqref{eq:Phi} by a constant companion channel $t = \pNC{B_1}$ with $\pNC{\phi_{B_1}} \equiv 1$, evaluated in two companion runs: one using the base-$2^{\pNC{R_4}}$ packing \eqref{eq:K-pack} and one using the unweighted companion packing obtained by replacing $2^{\pNC{R_4} j}$ with $1$ in \eqref{eq:K-pack}. Processing one channel run at a time across these $\pNC{B_1} + 2$ sequential runs avoids channel batching and cross-channel transposition. The next lemma analyzes a single shifted binary convolution under this packing.

\begin{lemma}
\label{lem:single-conv}
Let $f_1, f_2 : \Z \to \{0, 1\}$ be binary sequences supported on $[0, m)$ with $\bN{W_3} \mid m$ and $\pNC{n} / \bN{N_1^6} \Le m \Le 4 \pNC{n}$, and define their discrete convolution
\begin{equation}
\label{eq:conv-def}
  (f_1 \ast f_2)(r) := \sum_{a + b = r} f_1(a) f_2(b).
\end{equation}
Suppose $f_1, f_2$ are given as lists of their $O(\sqrt{\pNC{n}})$ support elements in $[0, m)$, and that their supports lie in translates of $d_1$- and $d_2$-multiples of squares modulo $\bN{W_3}$ with $\gcd(d_1 d_2, \bN{W_3}) = 1$. Let $x_0 \Ge 0$ satisfy $\bN{W_3} \mid x_0$ such that every $r \Ge 0$ with $(f_1 \ast f_2)(r) > 0$ obeys
\begin{equation}
\label{eq:conv-tau}
  1 \Le r + x_0 < 2 \pNC{n}, \qquad (f_1 \ast f_2)(r) \Le \tau(r + x_0).
\end{equation}
Let $\mathcal{I} \subset [0, \pNC{n})$ be a $\bN{W_3}$-aligned interval of length $|\mathcal{I}| \Le m$ equipped with a compressed $\bN{W_1}$-block tape $\pNC{\mathcal{T}_{\kC{\mathcal{I}}}}$ of length $(|\mathcal{I}| / \bN{W_1}) \pNC{B_1}$ bits. On a deterministic MTM, one can XOR the compressed syndromes of $r \mapsto (f_1 \ast f_2)(r - x_0) \bmod 2$ on $\mathcal{I}$ into $\pNC{\mathcal{T}_{\kC{\mathcal{I}}}}$ and emit raw overflow $\pNC{W_2}$-block indices inside $\mathcal{I}$ in worst-case bit time
\begin{equation}
\label{eq:single-conv-time}
  O\biggl(m \exp\biggl(-\bigl(\log 2 - o(1)\bigr) \frac{\bN{N_2}}{\bN{N_3}}\biggr)\biggr)
\end{equation}
and $O(m \bN{N_2} / \bN{W_1})$ bits of scratch space in addition to $\pNC{\mathcal{T}_{\kC{\mathcal{I}}}}$, such that:
\begin{enumerate}
  \item[\textup{(a)}] for every unflagged $\pNC{W_2}$-block $\pNC{\mathcal{B}_{\kC{j}}} \subset \mathcal{I}$ and every $\bN{W_1}$-subblock $i$ inside $\pNC{\mathcal{B}_{\kC{j}}}$, the corresponding $\pNC{B_1}$-bit field of $\pNC{\mathcal{T}_{\kC{\mathcal{I}}}}$ receives the exact contribution
  \begin{equation*}
    \pNC{\Phi}\Bigl(\bigl((f_1 \ast f_2)(i \bN{W_1} + u - x_0) \bmod 2\bigr)_{u=0}^{\bN{W_1} - 1}\Bigr);
  \end{equation*}
  \item[\textup{(b)}] every emitted flag is witnessed by an integer $m_0 \in [x_0, x_0 + 2 m) \cap [1, 2 \pNC{n})$ with $\tau(m_0) \Ge 2^{\pNC{R_4}} / \bN{W_1}$, and each such $m_0$ triggers $O(\pNC{B_2})$ raw flags.
\end{enumerate}
\end{lemma}

\begin{proof}[Proof of Lemma~\ref{lem:single-conv}]
Set $P := \lceil m / (\pNC{B_2} \bN{W_3}) \rceil$ and $J := 2 P - 1$. By \eqref{eq:W-est}, \eqref{eq:param-scales}, and \eqref{eq:B3-def}, $J \Le 4 \pNC{n}$ and
\begin{equation}
\label{eq:J-size}
  J = \Theta\biggl(\frac{m \pNC{R_4}}{\bN{N_1} \bN{W_3}}\biggr), \qquad J \bN{N_1} = \Theta\biggl(\frac{m \bN{N_2}}{\bN{W_3}}\biggr), \qquad \sqrt{\bN{N}} \Le 7 J \pNC{B_3} = O(\pNC{n} \bN{N_1}),
\end{equation}
so $\log(7 J \pNC{B_3}) = \Theta(\bN{N_1})$ for large $\bN{N}$. Because $\bN{W_3} = \bN{N_1^{\kC{(20 + o(1))} \bN{N_3}}}$ exceeds every fixed power of $\bN{N_1}$ and $m \Ge \pNC{n} / \bN{N_1^6}$, any single call to Lemma~\ref{lem:geom} uses $O(J \bN{N_1^2}) = o(m / \bN{N_1^{10}})$ bits of scratch space. We evaluate the compressed convolution in four stages: Stage~1 packs and evaluates the active residue columns at geometric nodes, Stage~2 accumulates channel products in Fourier space, Stage~3 transposes and interpolates back to $Y$-coefficients, and Stage~4 certifies carries and folds parity bits into $\pNC{\mathcal{T}_{\kC{\mathcal{I}}}}$.

In Stage~1, sort the $O(\sqrt{\pNC{n}})$ support elements of $f_1, f_2$ into residue-column order modulo $\bN{W_3}$ in $O(\sqrt{\pNC{n}} \bN{N_1^2})$ bit operations, and pack the polynomials $\widetilde{f}_{1,u}, \widetilde{f}_{2,v} \in \pNC{K}[Y]$ via \eqref{eq:K-pack} together with their unweighted companion packings. By \eqref{eq:rho-def} and the residue-support hypothesis, each sequence has at most $\rho(\bN{W_3})$ nonempty columns modulo $\bN{W_3}$ and at most $\rho(\bN{W_1})$ modulo $\bN{W_1}$. Evaluate these active columns at $1, \pNC{q}, \dotsc, \pNC{q^{\kC{J-1}}}$ via Lemma~\ref{lem:geom} using the multiplication algorithm of \citet{harvey2021integer}, and transpose to node-major order $(k, u)$. By \eqref{eq:rho-W} and \eqref{eq:J-size}, Stage~1 takes
\begin{equation*}
  O\biggl(\rho(\bN{W_3}) J \bN{N_1^2} + \sqrt{\pNC{n}} \bN{N_1^2}\biggr)
  = O\biggl(m \bN{N_1} \bN{N_2} \frac{\rho(\bN{W_3})}{\bN{W_3}} + \sqrt{\pNC{n}} \bN{N_1^2}\biggr)
  = O\biggl(\frac{m}{\bN{N_1^{10}}}\biggr)
\end{equation*}
bit operations and $o(m / \bN{N_1^{10}})$ bits of scratch space.

Next process the $\pNC{B_1} + 2$ channel runs sequentially, reusing the Stage~1 tape: first the two companion runs for $t = \pNC{B_1}$ (using the base-$2^{\pNC{R_4}}$ packing and the unweighted companion packing, respectively), followed by the $\pNC{B_1}$ syndrome channels $0 \Le t < \pNC{B_1}$ using the base-$2^{\pNC{R_4}}$ packing. In Stage~2 for each run of channel $t$, at each node $k \in \{0, \dotsc, J - 1\}$, write $u = i \bN{W_1} + \alpha$ and $v = j \bN{W_1} + \beta$ with $0 \Le i, j < \bN{Q}$ (where $\bN{Q} = \bN{W_3} / \bN{W_1}$ in \eqref{eq:params}) and $\alpha, \beta$ taking at most $\rho(\bN{W_1})$ active values from \eqref{eq:rho-def}, so that
\begin{equation*}
  u + v = (i + j + \eta) \bN{W_1} + \bigl((\alpha + \beta) \bmod \bN{W_1}\bigr), \qquad \eta := \biggl\lfloor \frac{\alpha + \beta}{\bN{W_1}} \biggr\rfloor \in \{0, 1\}.
\end{equation*}
Viewing $\pNC{\phi_{\kC{t}}} \in \{0, 1\}$ inside $\F_{\pNC{p_0}}$ and evaluating $\pNC{\phi_{\kC{t}}}((\alpha + \beta) \bmod \bN{W_1})$ on the fly in $O(\bN{N_2^3}) = o(\bN{N_1})$ bit operations per active entry, scan the $O(\rho(\bN{W_3}))$ active entries of the node-$k$ slice to form
\begin{align*}
  \widetilde{U}_\alpha(X) &:= \sum_{i=0}^{\bN{Q}-1} \widetilde{f}_{1, i \bN{W_1} + \alpha}(\pNC{q^{\kC{k}}}) X^i, \\
  \widetilde{V}_{\alpha,t,\eta}(X) &:= \sum_{j=0}^{\bN{Q}-1} \Biggl(\sum_{\substack{0 \Le \beta < \bN{W_1} \\ \lfloor (\alpha + \beta) / \bN{W_1} \rfloor = \eta}} \widetilde{f}_{2, j \bN{W_1} + \beta}(\pNC{q^{\kC{k}}}) \pNC{\phi_{\kC{t}}}\bigl((\alpha + \beta) \bmod \bN{W_1}\bigr)\Biggr) X^j
\end{align*}
in $\pNC{K}[X]$ for $\eta \in \{0, 1\}$, and accumulate
\begin{equation}
\label{eq:Z-stage2}
  Z_{t,k}(X) := \sum_{\alpha} \sum_{\eta=0}^{1} X^\eta \widetilde{U}_\alpha(X) \widetilde{V}_{\alpha,t,\eta}(X).
\end{equation}
Since $\log(7 \bN{Q} \pNC{B_3}) = O(\bN{N_2} \bN{N_3})$ by \eqref{eq:W-est} and \eqref{eq:B3-def}, each product in \eqref{eq:Z-stage2} takes $O(\bN{Q} \bN{N_1} \bN{N_2} \bN{N_3})$ bit operations via Lemma~\ref{lem:K-mul} and \eqref{eq:K-mul} with the multiplication algorithm of \citet{harvey2021integer}, while assembling $\widetilde{U}_\alpha$ and $\widetilde{V}_{\alpha,t,\eta}$ takes $O\bigl((\bN{Q} + \rho(\bN{W_3})) \bN{N_1}\bigr)$ bit operations per $\alpha$. Across all $\pNC{B_1} + 2$ channel runs, Stage~2 takes
\begin{align*}
  O\Bigl(J \pNC{B_1} \rho(\bN{W_1}) \bigl(\bN{Q} \bN{N_1} \bN{N_2} \bN{N_3} + \rho(\bN{W_3}) \bN{N_1}\bigr)\Bigr)
  &= O\biggl(m \cdot \frac{\pNC{B_1} \rho(\bN{W_1})}{\bN{W_1}} \bN{N_2^2} \bN{N_3} + m \cdot \frac{\rho(\bN{W_3})}{\bN{W_3}} \pNC{B_1} \rho(\bN{W_1}) \bN{N_2}\biggr) \\
  &= O\biggl(m \exp\biggl(-\bigl(\log 2 - o(1)\bigr) \frac{\bN{N_2}}{\bN{N_3}}\biggr)\biggr)
\end{align*}
bit operations by \eqref{eq:rho-W}, \eqref{eq:W1-W2}, \eqref{eq:param-scales}, and \eqref{eq:J-size}, using $O(J \bN{Q} \bN{N_1}) = O(m \bN{N_2} / \bN{W_1})$ bits of scratch space per run by \eqref{eq:params} and \eqref{eq:J-size}.

In Stage~3 for each run of channel $t$, since $\log(2 \bN{Q}) = O(\bN{N_2} \bN{N_3})$ by \eqref{eq:W-est}, transposing the $J \times (2 \bN{Q})$ array over $\pNC{K}$ takes
\begin{equation*}
  O\bigl(J \bN{Q} \bN{N_1} \log(\min(J, 2 \bN{Q}) + 2)\bigr) = O\biggl(\frac{m \bN{N_2^2} \bN{N_3}}{\bN{N_1}}\biggr)
\end{equation*}
bit operations. Interpolate all $2 \bN{Q}$ columns via Lemmas~\ref{lem:K-mul} and~\ref{lem:geom} using Theorem~\ref{thm:openai}. By \eqref{eq:openai-mul}, \eqref{eq:W1-W2}, \eqref{eq:params}, \eqref{eq:param-scales}, \eqref{eq:K-mul}, \eqref{eq:geom}, and \eqref{eq:J-size}, across all $\pNC{B_1} + 2$ channel runs Stage~3 takes
\begin{equation*}
  O\biggl(\bN{Q} \pNC{B_1} \cdot \frac{J \bN{N_1^2}}{\bN{N_1^{\kC{\kappa}}}} + \frac{m \bN{N_2^4} \bN{N_3}}{\bN{N_1}}\biggr)
  = O\biggl(m \cdot \frac{\bN{N_2^3}}{\bN{N_1^{\kC{\kappa}}}} + \frac{m \bN{N_2^4} \bN{N_3}}{\bN{N_1}}\biggr)
\end{equation*}
bit operations and $O(m \bN{N_2} / \bN{W_1})$ bits of scratch space per run.

Stage~4 recovers exact integers from the interpolated coefficients, certifies carry-free unpacking on channel $t = \pNC{B_1}$, and folds the parity bits of channels $0 \Le t < \pNC{B_1}$ into $\pNC{\mathcal{T}_{\kC{\mathcal{I}}}}$. Fix a row $r \in \{0, \dotsc, 2 \bN{Q} - 1\}$, degree index $k \in \{0, \dotsc, J - 1\}$, and channel $t \in \{0, \dotsc, \pNC{B_1}\}$. For each shift offset $j \in \{0, \dotsc, 2 \pNC{B_2} - 2\}$, let $C_{r,t}(k, j) \in \Z_{\Ge 0}$ denote the channel-$t$ integer sum over pairs $(a, b)$ whose $Y$-degrees sum to $k$, whose inner $\pNC{B_2}$-indices sum to $j$, and whose $\bN{W_1}$-quotients plus carry $\eta$ sum to $r$. Every such pair satisfies $a + b = (k \pNC{B_2} + j) \bN{W_3} + r \bN{W_1} + u'$ for a unique $u' \in [0, \bN{W_1})$, so summing $C_{r,t}(k, j)$ over all $(k, j, r)$ yielding the same $\bN{W_1}$-block index $(k \pNC{B_2} + j + \lfloor r / \bN{Q} \rfloor) \bN{Q} + (r \bmod \bN{Q})$ partitions all pairs contributing to that block. By \eqref{eq:conv-tau}, the interpolated $Y^k$-coefficient of the polynomial with values $[X^r] Z_{t,0}(X), \dotsc, [X^r] Z_{t,J-1}(X)$ from \eqref{eq:Z-stage2} represents modulo $\pNC{p_0}$ the nonnegative integer
\begin{equation}
\label{eq:I-rep}
  \begin{aligned}
    I_{r,t}(k) &:= \sum_{j=0}^{2 \pNC{B_2} - 2} C_{r,t}(k, j) \, 2^{\pNC{R_4} j}, \\
    0 &\Le C_{r,t}(k, j) \Le C_{r,\pNC{B_1}}(k, j) \Le \sum_{u=0}^{\bN{W_1} - 1} \tau\bigl(x_0 + (k \pNC{B_2} + j) \bN{W_3} + r \bN{W_1} + u\bigr),
  \end{aligned}
\end{equation}
with any term having index outside $[x_0, x_0 + 2 m) \cap [1, 2 \pNC{n})$ equal to $0$, so that for $0 \Le t < \pNC{B_1}$, summing $C_{r,t}(k, j) \bmod 2$ over all $(k, j, r)$ indexing a given $\bN{W_1}$-block recovers its channel-$t$ syndrome bit for the convolution \eqref{eq:conv-def} modulo $2$. By \eqref{eq:params}, $(2 \pNC{B_2} - 2) \pNC{R_4} < \bN{N_1} / 6$, so $2^{(2 \pNC{B_2} - 2) \pNC{R_4}} < e^{0.12 \bN{N_1}}$. By the divisor bound $\max_{1 \Le m_0 < 2 \pNC{n}} \tau(m_0) = \exp(O(\bN{N_1} / \bN{N_2}))$ \citep[Theorem~2.11]{montgomery2007multiplicative}, we have $C_{r,\pNC{B_1}}(k, j) \Le \bN{W_1} \max_{1 \Le m_0 < 2 \pNC{n}} \tau(m_0) = \exp(O(\bN{N_1} / \bN{N_2}))$, so
\begin{equation*}
  I_{r,\pNC{B_1}}(k) \Le (2 \pNC{B_2} - 1) \, e^{0.12 \bN{N_1}} \bN{W_1} \max_{1 \Le m_0 < 2 \pNC{n}} \tau(m_0) < e^{\bN{N_1} / 3} \Le \pNC{p_0}
\end{equation*}
for large $\bN{N}$. Every interpolated value in $[0, \pNC{p_0})$ therefore equals the exact integer $I_{r,t}(k)$ in \eqref{eq:I-rep} without wrap-around modulo $\pNC{p_0}$. The unweighted companion packing similarly recovers the exact sums
\begin{equation*}
  E_r(k) := \sum_{j=0}^{2 \pNC{B_2} - 2} C_{r,\pNC{B_1}}(k, j) < \pNC{p_0}.
\end{equation*}

For channel $t = \pNC{B_1}$, split each $I_{r,\pNC{B_1}}(k)$ into $\pNC{R_4}$-bit digits $d_0, d_1, \dotsc$ and compare $\sum_{j \Ge 0} d_j$ with $E_r(k)$. By \eqref{eq:I-rep} and \eqref{eq:carry} of Lemma~\ref{lem:carry} with $b = \pNC{R_4}$, equality $\sum_{j \Ge 0} d_j = E_r(k)$ implies
\begin{equation*}
  C_{r,t}(k, j) \Le C_{r,\pNC{B_1}}(k, j) < 2^{\pNC{R_4}}
\end{equation*}
for all $0 \Le t < \pNC{B_1}$ and $0 \Le j \Le 2 \pNC{B_2} - 2$, so bit $j \pNC{R_4}$ of $I_{r,t}(k)$ equals $C_{r,t}(k, j) \bmod 2$ identically. Conversely, whenever $\sum_{j \Ge 0} d_j < E_r(k)$, emit the indices of the at most $2 \pNC{B_2} - 1$ $\pNC{W_2}$-blocks inside $\mathcal{I}$ containing $\bN{W_1}$-subblock $(r \bmod \bN{Q})$ in $\bN{W_3}$-block $x_0 / \bN{W_3} + k \pNC{B_2} + j + \lfloor r / \bN{Q} \rfloor$ for $0 \Le j \Le 2 \pNC{B_2} - 2$. Any such failure forces $C_{r,\pNC{B_1}}(k, j) \Ge 2^{\pNC{R_4}}$ for some $j$, and hence $\tau(m_0) \Ge 2^{\pNC{R_4}} / \bN{W_1}$ for some $m_0 \in [x_0, x_0 + 2 m) \cap [1, 2 \pNC{n})$ by \eqref{eq:I-rep}. Because $m_0 - x_0$ uniquely fixes $r \bmod \bN{Q}$ and $k \pNC{B_2} + j + \lfloor r / \bN{Q} \rfloor$, at most $2$ choices of $r \in [0, 2 \bN{Q})$ and, since $0 \Le j \Le 2 \pNC{B_2} - 2$, at most $2$ choices of $k$ can contain $m_0$. Each witness $m_0$ therefore enters at most $4$ pairs $(r, k)$ and triggers $O(\pNC{B_2})$ raw flags.

For each channel $t \in \{0, \dotsc, \pNC{B_1} - 1\}$, write $r' := r \bmod \bN{Q}$. As $k$ ascends along each row $r$, extract bit $j \pNC{R_4}$ of $I_{r,t}(k)$ and fold the $(\pNC{B_2} - 1)$-bit overlap between $k - 1$ and $k$ with a $(\pNC{B_2} - 1)$-bit rolling buffer in one linear sweep, flushing the final $(\pNC{B_2} - 1)$-bit buffer after $k = J - 1$. Write the output bits at shifted $\bN{W_3}$-block index $\ell := (x_0 - \min \mathcal{I}) / \bN{W_3} + k \pNC{B_2} + j + \lfloor r / \bN{Q} \rfloor$, clipped to $0 \Le \ell < |\mathcal{I}| / \bN{W_3}$, onto two zero-initialized $\bN{Q} \times (|\mathcal{I}| / \bN{W_3})$ bit arrays in $(r', \ell)$ order: the first scratch tape holds rows $0 \Le r < \bN{Q}$ and the second holds rows $\bN{Q} \Le r < 2 \bN{Q}$. XORing these two arrays bit-by-bit in one synchronized linear scan combines the $r \Ge \bN{Q}$ carries into a single $\bN{Q} \times (|\mathcal{I}| / \bN{W_3})$ bit matrix.

Transpose this $1$-bit matrix to $(\ell, r')$ order via the MTM transposition subroutine in
\begin{equation*}
  O\biggl(\frac{|\mathcal{I}|}{\bN{W_1}} \log(\bN{Q} + 2)\biggr) = O\biggl(\frac{m \bN{N_2} \bN{N_3}}{\bN{N_1}}\biggr)
\end{equation*}
bit operations and $O(m / \bN{W_1})$ bits of scratch space, and XOR the resulting $(|\mathcal{I}| / \bN{W_1})$-bit stream into bit position $t$ of $\pNC{\mathcal{T}_{\kC{\mathcal{I}}}}$ in one linear scan of $\pNC{\mathcal{T}_{\kC{\mathcal{I}}}}$. By Lemma~\ref{lem:tau-moment}, \eqref{eq:conv-tau}, part~(b), and $m \Ge \pNC{n} / \bN{N_1^6}$, emitting the raw overflow flags writes $o(m / \bN{N_1^{12}})$ indices and takes $o(m / \bN{N_1^{10}})$ bit operations and $o(m / \bN{N_1^{10}})$ bits of scratch space. Across all $\pNC{B_1} + 2$ channel runs, the $\pNC{B_1}$ scans of $\pNC{\mathcal{T}_{\kC{\mathcal{I}}}}$ and the transpositions therefore give
\begin{equation*}
  O\biggl(\frac{|\mathcal{I}|}{\bN{W_1}} \pNC{B_1^2} + \frac{m \bN{N_2^3} \bN{N_3}}{\bN{N_1}}\biggr) = O\biggl(\frac{m \bN{N_2^4}}{\bN{N_1}}\biggr)
\end{equation*}
bit operations by \eqref{eq:W1-W2} and \eqref{eq:param-scales}, using $O(m \bN{N_2} / \bN{W_1})$ bits of scratch space. Combining all four stages yields \eqref{eq:single-conv-time}, since $\bN{N_1^{\kC{-\kappa}}} = o\bigl(\exp(-(\log 2) \bN{N_2} / \bN{N_3})\bigr)$.
\end{proof}

We now evaluate the compressed indicator of odd square-primes $A$ on each segment $\pNC{\mathcal{S}_{\kC{s}}}$ in \eqref{eq:segments} in $O(\bN{N} \bN{N_2} / \bN{N_1})$ bits of working space.

\begin{proposition}
\label{prop:compressed-A}
Given the pre-sorted list of higher-power triples $(m, p, \nu)$ with $m \Ge 1$ odd, $p \Ge 3$ prime, $\nu \Ge 2$, and $m^2 p^\nu \in \pNC{\mathcal{S}_{\kC{s}}}$, and with $\bN{R_1}, \pNC{L_1}, \pNC{B_1}$ from \eqref{eq:params}, a deterministic MTM can compute for any segment $\pNC{\mathcal{S}_{\kC{s}}}$ with $0 \Le s < \bN{R_1}$ a compressed $\bN{W_1}$-block tape $\pNC{\mathcal{T}_{\kC{s}}}$ of length $(\pNC{L_1} / \bN{W_1}) \pNC{B_1} = O(\bN{N} \bN{N_2} / \bN{N_1})$ bits together with a sorted list $\pNC{\mathcal{F}_{\kC{s}}}$ of flagged $\pNC{W_2}$-block indices inside $\pNC{\mathcal{S}_{\kC{s}}}$ such that:
\begin{enumerate}
  \item[\textup{(a)}] for every $j \notin \pNC{\mathcal{F}_{\kC{s}}}$ with $\pNC{\mathcal{B}_{\kC{j}}} \subset \pNC{\mathcal{S}_{\kC{s}}}$ in \eqref{eq:segments} and every $\bN{W_1}$-subblock $i$ inside $\pNC{\mathcal{B}_{\kC{j}}}$, the corresponding $\pNC{B_1}$-bit field of $\pNC{\mathcal{T}_{\kC{s}}}$ equals $\pNC{\Phi}\bigl((A(i \bN{W_1} + u))_{u=0}^{\bN{W_1} - 1}\bigr)$ in \eqref{eq:Phi};
  \item[\textup{(b)}] across all $0 \Le s < \bN{R_1}$, the combined overflow count satisfies
  \begin{equation}
  \label{eq:overflow-count}
    \sum_{s=0}^{\bN{R_1} - 1} |\pNC{\mathcal{F}_{\kC{s}}}| = O\bigl(\pNC{n} \bN{N_1^6} \cdot \bN{N_1^{\kC{-(2 \log 2)(3} \pNC{c} \kC{+ 22)}}}\bigr),
  \end{equation}
  so deterministic AKS testing of all integers in all flagged $\pNC{W_2}$-blocks takes $o(\bN{N} / \bN{N_1^2})$ bit operations and $\bN{N_1^{\kC{O(1)}}}$ bits of working space;
  \item[\textup{(c)}] computing $\pNC{\mathcal{T}_{\kC{s}}}$ and $\pNC{\mathcal{F}_{\kC{s}}}$ takes worst-case bit time
  \begin{equation}
  \label{eq:compressed-A-time}
    O\biggl(\bN{N} \exp\biggl(-\bigl(\log 2 - o(1)\bigr) \frac{\bN{N_2}}{\bN{N_3}}\biggr)\biggr)
  \end{equation}
  and worst-case working space $O(\bN{N} \bN{N_2} / \bN{N_1})$ bits; summing over all $0 \Le s < \bN{R_1}$ preserves the bit-time bound \eqref{eq:compressed-A-time}.
\end{enumerate}
\end{proposition}

\begin{figure}[!htb]
\centering
\includegraphics[width=\linewidth]{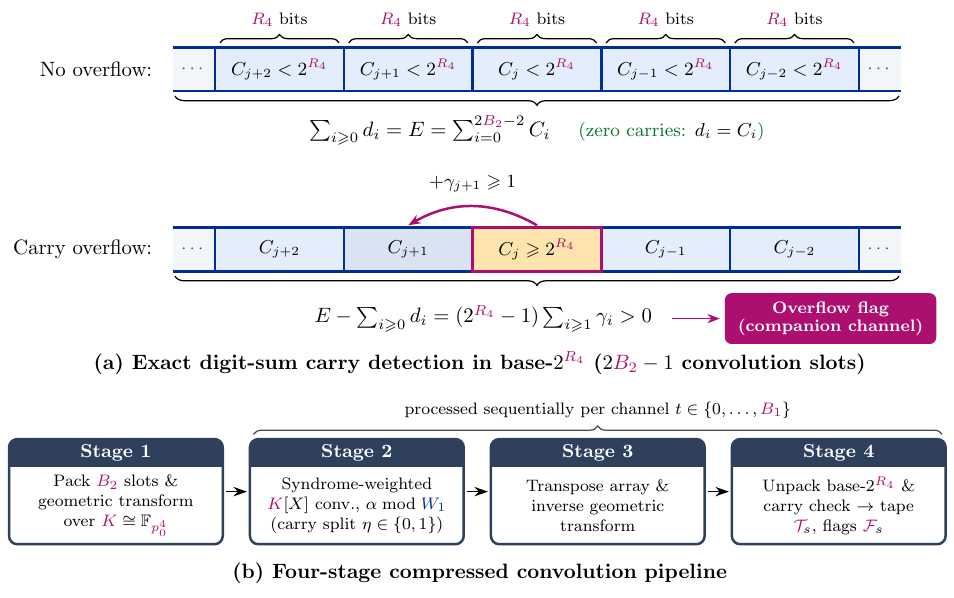}
\caption{Exact digit-sum carry detection and compressed convolution. (a)~Base-$2^{\pNC{R_4}}$ packing across the $2 \pNC{B_2} - 1$ convolution slots of Lemma~\ref{lem:carry} and \eqref{eq:carry}, contrasting the carry-free case ($\sum_{i \Ge 0} d_i = E$) with a slot overflow ($C_j \Ge 2^{\pNC{R_4}}$) propagating a carry $\gamma_{j+1} \Ge 1$ that is detected on the companion channel. (b)~Four-stage pipeline of Lemma~\ref{lem:single-conv}, with Stages~2--4 executed sequentially per channel $t \in \{0, \dotsc, \pNC{B_1}\}$, producing the compressed syndrome tape $\pNC{\mathcal{T}_{\kC{s}}}$ and overflow flag list $\pNC{\mathcal{F}_{\kC{s}}}$ of Proposition~\ref{prop:compressed-A}.}
\label{fig:conv-carry}
\end{figure}

\begin{figure}[!htb]
\centering
\includegraphics[width=\linewidth]{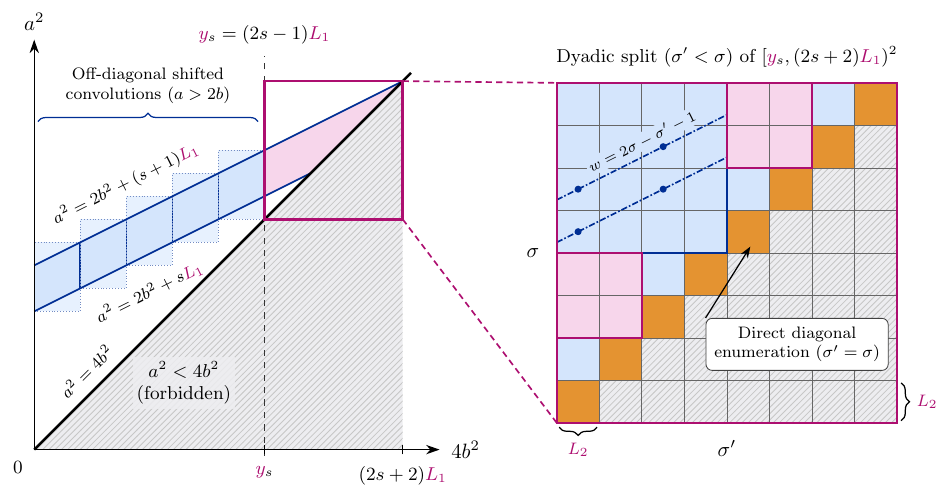}
\caption{Geometric decomposition of the $(4 b^2, a^2)$-plane for $H_3(x) = \sum_{a \Ge 2 b} x^{a^2 - 2 b^2}$ restricted to segment $\pNC{\mathcal{S}_{\kC{s}}}$ ($s = 3$ shown). Left: vertical cut at $4 b^2 = \pNC{y_{\kC{s}}} = (2 s - 1) \pNC{L_1}$ separating off-diagonal shifted convolutions ($4 b^2 < \pNC{y_{\kC{s}}}$, above the diagonal $a^2 = 4 b^2$) from the near-diagonal square $[\pNC{y_{\kC{s}}}, (2 s + 2) \pNC{L_1})^2$. Right: dyadic partition of the $\bN{h} \times \bN{h}$ grid of $\pNC{L_2} \times \pNC{L_2}$ subblocks ($\bN{h} = 8$ shown) into off-diagonal dyadic squares ($\sigma' < \sigma$) grouped along constant-$w$ lines $w = 2 \sigma - \sigma' - 1$ in \eqref{eq:h3-shift} and diagonal blocks ($\sigma' = \sigma$), with output sums clipped to $\pNC{\mathcal{S}_{\kC{s}}}$ in Stage~4.}
\label{fig:h3-geometry}
\end{figure}

\begin{proof}[Proof of Proposition~\ref{prop:compressed-A}]
Initialize $\pNC{\mathcal{T}_{\kC{s}}}$ to zero, occupying $(\pNC{L_1} / \bN{W_1}) \pNC{B_1} = O(\bN{N} \bN{N_2} / \bN{N_1})$ bits, and set $\pNC{\mathcal{S}_{\kC{-1}}} := \emptyset$; Figure~\ref{fig:conv-carry} illustrates the carry-detection check and four-stage convolution pipeline invoked below. Since $\bN{W_3}$ is odd, $\gcd(2, \bN{W_3}) = \gcd(4, \bN{W_3}) = 1$, and $2 \bN{W_3} \mid \pNC{L_1}$ by \eqref{eq:params}. For $H_1$, loop over $0 \Le i \Le s$ with $a^2 \in \pNC{\mathcal{S}_{\kC{i}}}$ and $4 b^2 \in \pNC{\mathcal{S}_{\kC{s - i - 1}}} \cup \pNC{\mathcal{S}_{\kC{s - i}}}$. Shifting $a^2$ by $i \pNC{L_1}$ and $4 b^2$ by $\max(0, s - i - 1) \pNC{L_1}$ yields a shifted convolution of length $m = 2 \pNC{L_1}$ with shift $x_0 = \max(i, s - 1) \pNC{L_1}$ and all contributing sums in $[1, 2 \pNC{n})$. Handle $H_2$ identically with $2 b^2$ in place of $4 b^2$. By Lemma~\ref{lem:multiplicity}, each pair satisfies the hypotheses of Lemma~\ref{lem:single-conv} with $\mathcal{I} = \pNC{\mathcal{S}_{\kC{s}}}$, using $O(\pNC{L_1} \bN{N_2} / \bN{W_1}) = O(\bN{N} / \bN{N_1})$ bits of scratch space.

For $H_3$, any contributing pair $(a, b)$ with $a \Ge 2 b$ and $a^2 - 2 b^2 \in \pNC{\mathcal{S}_{\kC{s}}}$ satisfies $2 b^2 < (s + 1) \pNC{L_1}$. Thus $4 b^2 \in [j \pNC{L_1}, (j + 1) \pNC{L_1})$ for some $0 \Le j \Le 2 s + 1$, and
\begin{equation*}
  a^2 \in \biggl[\frac{2 s + j}{2} \pNC{L_1},\; \frac{2 s + j + 3}{2} \pNC{L_1}\biggr).
\end{equation*}
For $s \Ge 1$ and $j \Le 2 s - 2$, we have $(2 s + j) \pNC{L_1} / 2 \Ge (j + 1) \pNC{L_1} > 4 b^2$, so $a > 2 b$ holds automatically. Setting
\begin{equation*}
  \tilde{a} := a^2 - \frac{2 s + j}{2} \pNC{L_1} \in \biggl[0,\; \frac{3}{2} \pNC{L_1}\biggr), \qquad
  \tilde{b} := \frac{j + 1}{2} \pNC{L_1} - 2 b^2 \in \biggl(0,\; \frac{1}{2} \pNC{L_1}\biggr]
\end{equation*}
gives $a^2 - 2 b^2 = (s - 1/2) \pNC{L_1} + \tilde{a} + \tilde{b}$, a shifted convolution of length $m = 2 \pNC{L_1}$ with shift $x_0 = (s - 1 / 2) \pNC{L_1} > 0$. Because $\pNC{B_2} \bN{W_3} \mid x_0$ by \eqref{eq:params}, this case is handled by Lemma~\ref{lem:single-conv}.

For the indices $j \in \{2 s - 1, 2 s, 2 s + 1\} \cap \Z_{\Ge 0}$, set $\pNC{y_{\kC{s}}} := \max(0, 2 s - 1) \pNC{L_1}$ (see Figure~\ref{fig:h3-geometry}). Then both $a^2$ and $4 b^2$ lie in $[\pNC{y_{\kC{s}}}, (2 s + 2) \pNC{L_1})$, an interval of length $2 \pNC{L_1}$ or $3 \pNC{L_1}$. Set $\bN{h} := 2^{\lceil 5 \log_2 \bN{\widehat{N}_1} \rceil}$ and let $\pNC{L_2}$ be the smallest multiple of $2 \pNC{B_2} \bN{W_3}$ with $\bN{h} \pNC{L_2} \Ge (2 s + 2) \pNC{L_1} - \pNC{y_{\kC{s}}}$. By \eqref{eq:Nhat}, \eqref{eq:W-est}, \eqref{eq:param-scales}, and \eqref{eq:B3-def}, $\bN{h} \in [\bN{N_1^5}, 3 \bN{N_1^5})$ and
\begin{equation}
\label{eq:J1-size}
  \pNC{L_2} \asymp \frac{\pNC{L_1}}{\bN{N_1^5}}, \qquad \pNC{J_1} := \frac{2 \pNC{L_2}}{\pNC{B_2} \bN{W_3}} - 1 = \Theta\biggl(\frac{\pNC{L_2} \pNC{R_4}}{\bN{N_1} \bN{W_3}}\biggr), \qquad \sqrt{\bN{N}} \Le 7 \pNC{J_1} \pNC{B_3} = O(\pNC{n} \bN{N_1}).
\end{equation}
For each $0 \Le \sigma < \bN{h}$, define the block polynomials
\begin{align*}
  U_\sigma(x) &:= \sum_{\substack{a \Ge 1\text{ odd} \\ \pNC{y_{\kC{s}}} + \sigma \pNC{L_2} \Le a^2 < \pNC{y_{\kC{s}}} + (\sigma + 1) \pNC{L_2}}} x^{a^2 - (\pNC{y_{\kC{s}}} + \sigma \pNC{L_2})}, \\
  V_\sigma(x) &:= \sum_{\substack{b \Ge 1 \\ \pNC{y_{\kC{s}}} + \sigma \pNC{L_2} \Le 4 b^2 < \pNC{y_{\kC{s}}} + (\sigma + 1) \pNC{L_2}}} x^{(\pNC{y_{\kC{s}}} + (\sigma + 1) \pNC{L_2}) / 2 - 2 b^2}.
\end{align*}
Off-diagonal pairs $0 \Le \sigma' < \sigma < \bN{h}$ satisfy $a > 2 b$. Setting $w := 2 \sigma - \sigma' - 1 \in \{1, \dotsc, 2 \bN{h} - 3\}$ gives
\begin{equation}
\label{eq:h3-shift}
  a^2 - 2 b^2 = \frac{\pNC{y_{\kC{s}}} + w \pNC{L_2}}{2} + \bigl(a^2 - \pNC{y_{\kC{s}}} - \sigma \pNC{L_2}\bigr) + \biggl(\frac{\pNC{y_{\kC{s}}} + (\sigma' + 1) \pNC{L_2}}{2} - 2 b^2\biggr),
\end{equation}
with $\bN{W_3} \mid (\pNC{y_{\kC{s}}} + w \pNC{L_2}) / 2$. Putting
\begin{equation*}
  H_{3,w}(x) := \sum_{\substack{0 \Le \sigma' < \sigma < \bN{h} \\ 2 \sigma - \sigma' - 1 = w}} U_\sigma(x) V_{\sigma'}(x),
\end{equation*}
by \eqref{eq:h3-shift} every contributing pair $(a, b)$ is a distinct representation of $(\pNC{y_{\kC{s}}} + w \pNC{L_2}) / 2 + v < 2 \pNC{n}$ in $H_3$, so Lemma~\ref{lem:multiplicity} gives $[x^v] H_{3,w}(x) \Le \tau\bigl((\pNC{y_{\kC{s}}} + w \pNC{L_2}) / 2 + v\bigr)$.

Following the four-stage pipeline of Lemma~\ref{lem:single-conv}, execute Stage~1 once per block $\sigma$ in $O(\bN{N} / \bN{N_1^{10}})$ bit operations and $o(\bN{N} / \bN{N_1^{10}})$ bits of scratch space. Process the $\pNC{B_1} + 2$ channel runs sequentially, starting with the packed and unweighted companion runs for $t = \pNC{B_1}$ followed by $0 \Le t < \pNC{B_1}$. At each node $k \in \{0, \dotsc, \pNC{J_1} - 1\}$, form $\widetilde{U}_{\sigma,\alpha}(X)$ and $\widetilde{V}_{\sigma',\alpha,t,\eta}(X)$ from $U_\sigma$ and $V_{\sigma'}$ exactly as $\widetilde{U}_\alpha(X)$ and $\widetilde{V}_{\alpha,t,\eta}(X)$ in Stage~2 of Lemma~\ref{lem:single-conv}, and evaluate the block-indexed analogue of \eqref{eq:Z-stage2},
\begin{equation*}
  Z_{w,t,k}(X) := \sum_{\alpha} \sum_{\eta = 0}^{1} X^\eta \sum_{\substack{0 \Le \sigma' < \sigma < \bN{h} \\ 2 \sigma - \sigma' - 1 = w}} \widetilde{U}_{\sigma,\alpha}(X) \widetilde{V}_{\sigma',\alpha,t,\eta}(X) \in \pNC{K}[X],
\end{equation*}
by dyadically splitting $0 \Le \sigma' < \sigma < \bN{h}$ across $\log_2 \bN{h} = O(\bN{N_2})$ levels. At level $\ell \in \{0, \dotsc, \log_2 \bN{h} - 1\}$ with $d_\ell := \bN{h} / 2^{\ell + 1}$, each dyadic block has midpoint $\sigma_0 \in \{d_\ell, 3 d_\ell, \dotsc, \bN{h} - d_\ell\}$. Writing $\sigma = \sigma_0 + \tilde{\sigma}$ and $\sigma' = \sigma_0 - 1 - \tilde{\sigma}'$ with $0 \Le \tilde{\sigma}, \tilde{\sigma}' < d_\ell$ gives
\begin{equation*}
  2 \sigma - \sigma' - 1 = \sigma_0 + 2 \tilde{\sigma} + \tilde{\sigma}',
\end{equation*}
and packing
\begin{equation}
\label{eq:h3-pack}
  \mathcal{U}(X) := \sum_{\tilde{\sigma} = 0}^{d_\ell - 1} \widetilde{U}_{\sigma_0 + \tilde{\sigma}, \alpha}(X) X^{4 \bN{Q} \tilde{\sigma}}, \qquad
  \mathcal{V}(X) := \sum_{\tilde{\sigma}' = 0}^{d_\ell - 1} \widetilde{V}_{\sigma_0 - 1 - \tilde{\sigma}', \alpha, t, \eta}(X) X^{2 \bN{Q} \tilde{\sigma}'}
\end{equation}
keeps all $2 \bN{Q}$-slices disjoint because $\deg_X(X^\eta \widetilde{U}_{\sigma,\alpha} \widetilde{V}_{\sigma',\alpha,t,\eta}) \Le 2 \bN{Q} - 1$, placing every pair $(\tilde{\sigma}, \tilde{\sigma}')$ into the slice indexed by $2 \tilde{\sigma} + \tilde{\sigma}' = w - \sigma_0$ and automatically summing pairs with the same $w$.

At each level $\ell$, process the midpoints $\sigma_0 \equiv d_\ell \pmod{4 d_\ell}$ and $\sigma_0 \equiv 3 d_\ell \pmod{4 d_\ell}$ in two ascending passes; in each pass, the output $w$-intervals $[\sigma_0, \sigma_0 + 3 d_\ell - 3]$ are strictly disjoint and monotone. Each factor in \eqref{eq:h3-pack} has degree less than $4 \bN{Q} d_\ell$, so their product $\mathcal{U}(X) \mathcal{V}(X)$ has degree less than $6 \bN{Q} d_\ell$ and takes $O(d_\ell \bN{Q} \bN{N_1} \bN{N_2} \bN{N_3})$ bit operations by \eqref{eq:K-mul} with the multiplication algorithm of \citet{harvey2021integer}, since $\log(28 \bN{Q} d_\ell \pNC{B_3}) = O(\bN{N_2} \bN{N_3})$. Summing $\sum_{\sigma_0} d_\ell = \bN{h} / 2$ across $\log_2 \bN{h} = O(\bN{N_2})$ levels, all $\pNC{B_1} + 2$ channel runs, and $\pNC{J_1}$ nodes accumulates $Z_{\cdot, t, k}$ in two linear tape passes per level. Using $\bN{h} \pNC{J_1} \bN{N_1} = \Theta(\pNC{L_1} \bN{N_2} / \bN{W_3})$ from \eqref{eq:J1-size} and \eqref{eq:param-scales}, together with \eqref{eq:W1-W2} and \eqref{eq:params}, Stage~2 takes $O\bigl(\pNC{L_1} \exp(-(\log 2 - o(1)) \bN{N_2} / \bN{N_3})\bigr)$ bit operations and $O(\bN{h} \pNC{J_1} \bN{Q} \bN{N_1}) = O(\pNC{L_1} \bN{N_2} / \bN{W_1})$ bits of scratch space per run.

In Stage~3, transposing $(k, w, r) \mapsto (w, r, k)$ and running inverse geometric interpolation once per output block $w$ in ascending order via Theorem~\ref{thm:openai}, \eqref{eq:openai-mul}, \eqref{eq:geom}, and \eqref{eq:J1-size} take
\begin{equation*}
  O\biggl(\frac{\pNC{L_1} \bN{N_2^3}}{\bN{N_1^{\kC{\kappa}}}} + \frac{\pNC{L_1} \bN{N_2^4} \bN{N_3}}{\bN{N_1}}\biggr)
\end{equation*}
bit operations across all runs and $O(\pNC{L_1} \bN{N_2} / \bN{W_1})$ bits of scratch space.

In Stage~4, run carry detection via Lemma~\ref{lem:carry} and \eqref{eq:carry} on $t = \pNC{B_1}$ to emit raw overflow flags inside $\pNC{\mathcal{S}_{\kC{s}}}$. For each $t \in \{0, \dotsc, \pNC{B_1} - 1\}$ and each ascending block $w$, fold the $r \Ge \bN{Q}$ carries across two scratch tapes and transpose the resulting $\bN{Q} \times (2 \pNC{L_2} / \bN{W_3})$ parity bit matrix in $O((\pNC{L_2} / \bN{W_1}) \bN{N_2} \bN{N_3})$ bit operations. Maintain a rolling overlap buffer tape $(c_0, c_1, c_2)$ of three zero-initialized chunks of $\pNC{L_2} / (2 \bN{W_1})$ bits each. For each incoming four-chunk transposed block $(d_0, d_1, d_2, d_3)$, emit $c_0 \oplus d_0$ clipped to $\pNC{\mathcal{S}_{\kC{s}}}$ and update the buffer to $(c_1 \oplus d_1,\, c_2 \oplus d_2,\, d_3)$, then XOR the emitted stream into bit $t$ of $\pNC{\mathcal{T}_{\kC{s}}}$ in one linear pass.

At the boundaries, for $s = 0$ no off-diagonal pair satisfies $a^2 - 2 b^2 < \pNC{L_2} / 2$ by \eqref{eq:h3-shift}, so the initial $\pNC{L_2} / (2 \bN{W_1})$ blocks of $\pNC{\mathcal{T}_{\kC{0}}}$ are skipped. After $w = 2 \bN{h} - 3$, the three buffered chunks start at $\pNC{y_{\kC{s}}} / 2 + (\bN{h} - 1) \pNC{L_2} > (s + 1) \pNC{L_1}$ and lie strictly outside $\pNC{\mathcal{S}_{\kC{s}}}$. Across all $\pNC{B_1} + 2$ channel runs, Stage~4 takes $O(\pNC{L_1} \bN{N_2^4} / \bN{N_1})$ bit operations.

For diagonal pairs with $\sigma' = \sigma$, $a \Ge 2 b$, and $a^2 - 2 b^2 \in \pNC{\mathcal{S}_{\kC{s}}}$, each block $\sigma$ constrains both $a$ and $2 b$ to an interval of length $O\bigl(\pNC{L_2} / \sqrt{\pNC{y_{\kC{s}}} + (\sigma + 1) \pNC{L_2}}\bigr)$, yielding
\begin{equation*}
  O\Biggl(\pNC{L_2} + \sum_{\sigma=1}^{\bN{h}-1} \frac{\pNC{L_2}}{\sigma}\Biggr)
  = O(\pNC{L_2} \log \bN{h})
  = O(\pNC{L_2} \bN{N_2})
  = O\biggl(\frac{\bN{N}}{\bN{N_1^5}}\biggr)
\end{equation*}
diagonal pairs by \eqref{eq:J1-size}. Generating and merge-sorting them with multiplicities preserved takes $O(\bN{N} / \bN{N_1^3})$ bit operations and $O(\bN{N} / \bN{N_1^4})$ bits of scratch space, and streaming them together with the pre-sorted higher-power triples in $\pNC{\mathcal{S}_{\kC{s}}}$ into $\pNC{\mathcal{T}_{\kC{s}}}$ in one linear pass takes $O(\bN{N} \bN{N_2} / \bN{N_1})$ bit operations. Combining all shifted convolutions, the off-diagonal and diagonal contributions to $H_3$, and the higher-power triples with Theorem~\ref{thm:harvey}, \eqref{eq:harvey-id}, and Lemma~\ref{lem:single-conv}(a) establishes part~(a).

Across all $O(\bN{R_1})$ convolutions invoked for segment $\pNC{\mathcal{S}_{\kC{s}}}$, the combined convolution length is $O(\bN{R_1} \pNC{L_1}) = O(\bN{N})$, yielding bit time \eqref{eq:compressed-A-time} by Lemma~\ref{lem:single-conv} and \eqref{eq:single-conv-time}, and peak working space $O(\bN{N} \bN{N_2} / \bN{N_1})$ bits. Summing over all $\bN{R_1} = O(\bN{N_2})$ segments multiplies the time by $O(\bN{N_2})$, which is absorbed into the $o(1)$ term in \eqref{eq:compressed-A-time}, establishing part~(c).

For part~(b), by Lemma~\ref{lem:tau-moment}, \eqref{eq:tau-moment}, Markov's inequality, and $2^{-2 \pNC{R_4}} \Le \bN{N_1^{\kC{-(2 \log 2)(3} \pNC{c} \kC{+ 22)}}}$ in \eqref{eq:params}, at most
\begin{equation}
\label{eq:tau-markov}
  \frac{2 \pNC{n} \bigl(\log(2 \pNC{n}) + 1\bigr)^3}{(2^{\pNC{R_4}} / \bN{W_1})^2} = O\bigl(\pNC{n} \bN{N_1^5} \cdot \bN{N_1^{\kC{-(2 \log 2)(3} \pNC{c} \kC{+ 22)}}}\bigr)
\end{equation}
integers $m_0 \in [1, 2 \pNC{n})$ satisfy $\tau(m_0) \Ge 2^{\pNC{R_4}} / \bN{W_1}$. Because each segment $\pNC{\mathcal{S}_{\kC{s}}}$ only involves witness ranges within $O(\pNC{L_1})$ of $s \pNC{L_1}$, any given $m_0$ enters $O(1)$ segments and hence $O(\bN{R_1})$ shifted convolutions or off-diagonal sums $H_{3,w}$ in total, with at most $4$ values of $w$ per segment because the sum $v$ of the two offset terms in \eqref{eq:h3-shift} satisfies $0 \Le v < 2 \pNC{L_2}$. Each such invocation triggers $O(\pNC{B_2})$ raw $\pNC{W_2}$-block flags by Lemma~\ref{lem:single-conv}(b). Combining \eqref{eq:tau-markov} with $\bN{R_1} \pNC{B_2} = O(\bN{N_1})$, sorting and deduplicating the raw flags per segment into $\pNC{\mathcal{F}_{\kC{s}}}$ takes $o(\bN{N} / \bN{N_1^2})$ bit operations and $o(\bN{N} / \bN{N_1^{10}})$ bits of working space, and yields \eqref{eq:overflow-count}. Because $2 \log 2 > 4 / 3$, we have $(2 \log 2)(3 \pNC{c} + 22) - (3 \pNC{c} + 18) > \pNC{c} + 11 > 11$, so by \eqref{eq:aks-cost}, \eqref{eq:W1-W2}, and \eqref{eq:overflow-count}, testing every integer in every flagged $\pNC{W_2}$-block via AKS takes
\begin{equation*}
  O\bigl(\pNC{n} \bN{N_1^{\kC{3} \pNC{c} \kC{+ 18}}} \cdot \bN{N_1^{\kC{-(2 \log 2)(3} \pNC{c} \kC{+ 22)}}}\bigr) = o\biggl(\frac{\bN{N}}{\bN{N_1^2}}\biggr)
\end{equation*}
bit operations, completing the proof.
\end{proof}

\begin{remark}
\label{rem:interval-A}
The proof of Proposition~\ref{prop:compressed-A} extends directly to any $2 \pNC{B_2} \bN{W_3}$-aligned interval $\mathcal{I} = [X, X + L) \subset [0, \pNC{n})$ with $L \Ge \pNC{n} / \bN{N_1}$ and $r := \lceil X / L \rceil \Le \bN{N_1}$. Partition $[0, X + L)$ into blocks of length $L$. For $H_1$ and $H_2$, every index $i$ with $(i + 1) L \Le X$ pairs $a^2 \in [i L, (i + 1) L)$ (shifted by $i L$) with $4 b^2$ (for $H_1$) or $2 b^2$ (for $H_2$) in $[X - L - i L,\, X + L - i L)$ (shifted by $X - L - i L$), yielding a shifted convolution of length $m = 2 L$ with the identical shift $x_0 = X - L$, while the $O(1)$ boundary indices with $X - L < i L < X + L$ have $a^2 < X + L$ and $4 b^2$ (for $H_1$) or $2 b^2$ (for $H_2$) clipped to $[0, X + L - i L) \subset [0, 2 L)$, so each is evaluated as a separate shifted convolution of length $2 L$ with shift $i L$ and all sums strictly below $2 (X + L) \Le 2 \pNC{n}$. For $H_3$, every off-diagonal index $j \Le \lfloor 2 X / L \rfloor - 2$ satisfies $X + j L / 2 \Ge (j + 1) L > 4 b^2$, enforcing $a > 2 b$ automatically with the common $\pNC{B_2} \bN{W_3}$-aligned shift $x_0 = X - L / 2$. With $y := \max(0, \lfloor 2 X / L \rfloor - 1) L$ (which is divisible by $2 \pNC{B_2} \bN{W_3}$ and separates $4 b^2 < y$ from $4 b^2 \Ge y$), the remaining $O(1)$ near-diagonal indices have $a^2, 4 b^2 \in [y, 2 X + 2 L)$ of length in $[2 L, 4 L)$; clipping $a^2, 4 b^2 < 2 X + 2 L \Le 2 \pNC{n}$ inside $U_\sigma, V_\sigma$ keeps all off-diagonal sums below $2 \pNC{n}$ and handles them identically to Proposition~\ref{prop:compressed-A}.

Because the contributing pairs $(a, b)$ are disjoint across $i$ and across $j$, the combined sum over all such shifted convolutions still satisfies the multiplicity bound $\Le \tau(m_0)$ from Lemma~\ref{lem:multiplicity}. The Stage~1 tapes for all $O(r + 1)$ pairs together occupy $(r + 1) \cdot o(L / \bN{N_1^{10}}) = o(L / \bN{N_1^9})$ bits, so they can be retained while accumulating the Stage~2 polynomials $Z_{t, k}(X)$ of \eqref{eq:Z-stage2} channel by channel before executing Stage~3 and Stage~4 once per interval. This runs Stage~3 only $O(1)$ times per $\mathcal{I}$, giving worst-case cost
\begin{equation}
\label{eq:interval-A-cost}
  \begin{aligned}
    \text{time } &O\biggl((r + 1) L \frac{\rho(\bN{W_1})}{\bN{W_1}} \bN{N_2^4} \bN{N_3} + L \frac{\rho(\bN{W_1})}{\bN{W_1}} \bN{N_2^5} \bN{N_3} + \frac{L \bN{N_2^3}}{\bN{N_1^{\kC{\kappa}}}}\biggr) \text{ bit operations,} \\
    \text{space } &O\biggl(\frac{L \bN{N_2^2}}{\bN{N_1}}\biggr) \text{ bits,}
  \end{aligned}
\end{equation}
while preserving the overflow witness bound \eqref{eq:tau-markov} with $O(\pNC{B_2})$ raw flags per witness $m_0 \in [1, 2 \pNC{n})$.
\end{remark}

\section{Deterministic batch prime counting}
\label{sec:counting}

To certify decoded candidates deterministically, we compute $\pi(j \pNC{W_2} - 1)$ for all $1 \Le j \Le \pNC{n} / \pNC{W_2}$ in $O(\bN{N} / \bN{N_1^2})$ bit operations and $O(\bN{N} / \bN{N_1^2})$ bits of working space, adapting the log-approximant sieve of \citet{hirsch2025computing} to MTMs at decoupled spacing $\pNC{W_2}$.

Define the counting parameters
\begin{equation}
\label{eq:count-params}
  \pNC{\lambda} := \lceil \log_2(\pNC{n} + 1) \rceil = \Theta(\bN{N_1}), \qquad
  \pNC{T} := \biggl\lfloor \frac{\pNC{n}}{\pNC{\lambda^{\kC{\pNC{c} + 6}}}} \biggr\rfloor, \qquad
  \pNC{z_0} := \lfloor \sqrt{\pNC{n}} \rfloor, \qquad
  \pNC{\Pi_0} := \prod_{p \Le \pNC{z_0}} p.
\end{equation}
For every $x \in [1, \pNC{n}]$, define the sifted sum
\begin{equation}
\label{eq:C-def}
  \pNC{C}(x) := \sum_{d \mid \pNC{\Pi_0}} \mu(d) \biggl\lfloor \frac{x}{d} \biggr\rfloor.
\end{equation}
The Legendre identity \citep[Section~3.1]{montgomery2007multiplicative} then reads
\begin{equation}
\label{eq:legendre}
  \pi(x) = \pNC{C}(x) - 1 + \pi\bigl(\min(x, \pNC{z_0})\bigr).
\end{equation}
For $y \in [1, 2]$, define the truncated logarithm series
\begin{equation*}
  \pNC{\ell}(y) := 2 \sum_{i=0}^{\lceil 10 \pNC{\lambda} \rceil - 1} \frac{1}{2 i + 1} \biggl(\frac{y - 1}{y + 1}\biggr)^{2 i + 1}.
\end{equation*}
Writing each $x \in [1, 2 \pNC{n}]$ as $x = 2^a y$ with $a \in \Z_{\Ge 0}$ and $1 \Le y < 2$, define the logarithm approximant
\begin{equation}
\label{eq:log-approx}
  \pNC{f}(x) := \pNC{T} a + \biggl\lfloor \frac{\pNC{T} \pNC{\ell}(y)}{\pNC{\ell}(2)} \biggr\rfloor.
\end{equation}
For $y \in [1, 2]$, $(y - 1) / (y + 1) \in [0, 1/3]$ implies $|\log y - \pNC{\ell}(y)| < 3^{-20 \pNC{\lambda}} = o(\pNC{T^{-1}})$, and monotonicity of $\pNC{\ell}(y)$ with $0 \Le \pNC{\ell}(y) < \pNC{\ell}(2)$ on $[1, 2)$ makes $\pNC{f}$ non-decreasing across powers of $2$. Thus \eqref{eq:log-approx} satisfies $|\pNC{f}(x) - \pNC{T} \log_2 x| \Le 2$ for $1 \Le x \Le 2 \pNC{n}$, and evaluating $\pNC{f}(x)$ takes $O(\pNC{\lambda^{c}})$ bit operations and $O(\pNC{\lambda^{c}})$ bits of working space for $\pNC{c} \Ge 2$ in \eqref{eq:aks-cost}. Setting $\pNC{D} := \pNC{f}(\pNC{n}) = \Theta(\pNC{n} / \pNC{\lambda^{\kC{\pNC{c} + 5}}})$, define
\begin{equation}
\label{eq:HG-def}
  \pNC{H}(Z) := \sum_{k=1}^{\pNC{n}} Z^{\pNC{f}(k)}, \qquad
  \pNC{G}(Z) := \prod_{p \Le \pNC{z_0}} \bigl(1 - Z^{\pNC{f}(p)}\bigr).
\end{equation}

Set the disagreement radius
\begin{equation}
\label{eq:Delta0}
  \pNC{\Delta_0} := \biggl\lceil \frac{4 \pNC{n} (\pNC{\lambda} + 1)}{\pNC{T}} \biggr\rceil = O(\pNC{\lambda^{\kC{\pNC{c} + 7}}}).
\end{equation}
Since $\pNC{f}(p) \Ge \pNC{T}$ for every prime $p \Ge 2$ and $\pNC{D} \Le \pNC{T} \pNC{\lambda} - 1$, any divisor $d \mid \pNC{\Pi_0}$ with $\sum_{p \mid d} \pNC{f}(p) \Le \pNC{D}$ satisfies $\omega(d) \Le \pNC{\lambda} - 1$; likewise, any $d \mid \pNC{\Pi_0}$ with $d \Le \pNC{n} < 2^{\pNC{\lambda}}$ satisfies $2^{\omega(d)} \Le d < 2^{\pNC{\lambda}}$ and hence $\omega(d) \Le \pNC{\lambda} - 1$. Whenever a pair $(k, d)$ with $1 \Le k \Le \pNC{n}$ and $d \mid \pNC{\Pi_0}$ disagrees between the two conditions
\begin{equation*}
  k d \Le x \qquad \text{and} \qquad \pNC{f}(k) + \sum_{p \mid d} \pNC{f}(p) \Le \pNC{f}(x)
\end{equation*}
for some $x \in [1, \pNC{n}]$, setting $m := k d$ and applying $|\pNC{f}(u) - \pNC{T} \log_2 u| \Le 2$ to $k$, $x$, and each $p \mid d$ gives $m < 2 x \Le 2 \pNC{n}$ for large $\bN{N}$ (since $2 (\pNC{\lambda} + 1) / \pNC{T} = o(1)$) and, by \eqref{eq:Delta0},
\begin{equation*}
  \bigl|\pNC{T} \log_2(m / x)\bigr| \Le 2 \bigl(\omega(d) + 2\bigr) \Le 2 (\pNC{\lambda} + 1), \qquad
  |m - x| \Le 2 x \cdot \frac{2 (\log 2)(\pNC{\lambda} + 1)}{\pNC{T}} \Le \pNC{\Delta_0}.
\end{equation*}
Because $2 \pNC{\Delta_0} + 1 < \bN{N_1^{\kC{2} \pNC{c} \kC{+ 11}}} \Le \pNC{W_2}$ by \eqref{eq:W1-W2}, the neighborhoods of $j \pNC{W_2} - 1$ are disjoint and lie in
\begin{equation}
\label{eq:E-set}
  \pNC{\mathcal{E}} := \bigl\{j \pNC{W_2} + t : 1 \Le j \Le \pNC{n} / \pNC{W_2},\; -\pNC{\Delta_0} - 1 \Le t \Le \pNC{\Delta_0} - 1,\; 1 \Le j \pNC{W_2} + t \Le 2 \pNC{n}\bigr\}.
\end{equation}

The next theorem computes all block-boundary prime counts simultaneously within the required time and space bounds.

\begin{theorem}
\label{thm:counting}
A deterministic MTM can compute the exact prime counts $\pi(j \pNC{W_2} - 1)$ for all $1 \Le j \Le \pNC{n} / \pNC{W_2}$ in ascending order of $j$ in $O(\bN{N} / \bN{N_1^2})$ bit operations and $O(\bN{N} / \bN{N_1^2})$ bits of working space.
\end{theorem}

\begin{proof}[Proof of Theorem~\ref{thm:counting}]
We first compute the approximate sifted counts via polynomial arithmetic modulo two primes, and then evaluate the exact local corrections on $\pNC{\mathcal{E}}$ in \eqref{eq:E-set}. Because $\pNC{f}$ in \eqref{eq:log-approx} is non-decreasing, $[Z^v] \pNC{H}(Z) = k_{\max}(v) - k_{\max}(v - 1)$, where $k_{\max}(v) := \max\{k \in [1, \pNC{n}] : \pNC{f}(k) \Le v\}$ is found by binary search in $O(\pNC{\lambda})$ evaluations of $\pNC{f}$ per $0 \Le v \Le \pNC{D}$. By \eqref{eq:aks-cost} and \eqref{eq:count-params}, computing $\pNC{H}(Z)$ in \eqref{eq:HG-def} takes
\begin{equation*}
  O\bigl(\pNC{D} \pNC{\lambda^{\kC{\pNC{c} + 1}}}\bigr) = O\biggl(\frac{\pNC{n}}{\bN{N_1^4}}\biggr) = O\biggl(\frac{\bN{N}}{\bN{N_1^2}}\biggr)
\end{equation*}
bit operations and $O(\pNC{D} \pNC{\lambda})$ bits of working space. Testing consecutive integers via AKS \citep{agrawal2004primes}, \eqref{eq:aks-cost}, and Bertrand's postulate \citep[Theorem~418]{hardy2008introduction} finds two primes $\pNC{q_1} \in (\pNC{D} + 1, 2 \pNC{D} + 2)$ and $\pNC{q_2} \in (2 \pNC{D} + 2, 4 \pNC{D} + 4)$ in
\begin{equation*}
  O(\pNC{D} \bN{N_1^{\pNC{c}}}) = O\biggl(\frac{\pNC{n}}{\bN{N_1^5}}\biggr) = O\biggl(\frac{\bN{N}}{\bN{N_1^2}}\biggr)
\end{equation*}
bit operations. For each of $\pNC{q_1}$ and $\pNC{q_2}$, form
\begin{equation*}
  \log \pNC{G}(Z) = -\sum_{p \Le \pNC{z_0}} \sum_{r \Ge 1} \frac{Z^{r \pNC{f}(p)}}{r} \bmod Z^{\pNC{D} + 1}
\end{equation*}
from \eqref{eq:HG-def} by merge-sorting its $O(\sqrt{\pNC{n}} \pNC{\lambda})$ terms. Because $\pNC{q_1}, \pNC{q_2} > \pNC{D} + 1$, both the denominators $r \Le \pNC{\lambda}$ in $\log \pNC{G}(Z)$ and all formal-integration denominators $1, \dotsc, \pNC{D}$ during Newton iteration are invertible modulo $\pNC{q_1}$ and $\pNC{q_2}$. Recover $\pNC{G}(Z) = \exp(\log \pNC{G}(Z)) \bmod Z^{\pNC{D} + 1}$ by Newton iteration and compute $\pNC{H}(Z) \pNC{G}(Z) \bmod Z^{\pNC{D} + 1}$ via Kronecker substitution and the multiplication algorithm of \citet{harvey2021integer} in
\begin{equation*}
  O\bigl(\pNC{D} \pNC{\lambda^{2}} \log \pNC{\lambda}\bigr) = O\biggl(\frac{\pNC{n} \bN{N_2}}{\bN{N_1^{\pNC{c} \kC{+ 3}}}}\biggr) = O\biggl(\frac{\bN{N}}{\bN{N_1^2}}\biggr)
\end{equation*}
bit operations and $O(\pNC{D} \pNC{\lambda}) = O(\bN{N} / \bN{N_1^2})$ bits of working space. Define the prefix sums
\begin{equation}
\label{eq:C-tilde}
  \pNC{\widetilde{C}}(v) := \sum_{i=0}^{v} [Z^i]\bigl(\pNC{H}(Z) \pNC{G}(Z)\bigr), \qquad 0 \Le v \Le \pNC{D}.
\end{equation}
By the disagreement bound above at $x = \pNC{n}$, every pair $(k, d)$ contributing to $\pNC{\widetilde{C}}(v)$ satisfies $k d \Le 2 \pNC{n}$. Because $\pNC{q_1} \pNC{q_2} / 2 > (\pNC{D} + 1)^2 > \pNC{D^{2}}$ and $\pNC{D^{2}} = \Theta(\pNC{n^{2}} / \pNC{\lambda^{\kC{2 \pNC{c} + 10}}})$ by \eqref{eq:count-params} and the definition of $\pNC{D}$, for large $\bN{N}$ we obtain
\begin{equation*}
  \bigl|\pNC{\widetilde{C}}(v)\bigr|
  \Le \sum_{m \Le 2 \pNC{n}} \tau(m)
  \Le 2 \pNC{n} \bigl(\log(2 \pNC{n}) + 1\bigr)
  < \pNC{D^{2}}
  < \frac{\pNC{q_1} \pNC{q_2}}{2},
\end{equation*}
so the Chinese remainder theorem recovers every $\pNC{\widetilde{C}}(v)$ in \eqref{eq:C-tilde} exactly from its residues modulo $\pNC{q_1}$ and $\pNC{q_2}$.

To compute local corrections on $\pNC{\mathcal{E}}$ in \eqref{eq:E-set}, sieve all primes $p \Le \pNC{z_0}$ in $O(\sqrt{\pNC{n}} \bN{N_1^2} \bN{N_2})$ bit operations. For all $p \Le \pNC{z_0}$ and $-\pNC{\Delta_0} - 1 \Le t \Le \pNC{\Delta_0} - 1$, solve $\pNC{W_2} j \equiv -t \pmod p$ and emit $((j, t), p)$ for all solutions with $1 \Le j \Le \pNC{n} / \pNC{W_2}$, skipping $p \mid \pNC{W_2}$ when $p \nmid t$ and emitting all $1 \Le j \Le \pNC{n} / \pNC{W_2}$ when $p \mid \gcd(\pNC{W_2}, t)$. By \eqref{eq:W1-W2} and \eqref{eq:Delta0}, the number of emitted pairs is $O\bigl(\pNC{\Delta_0} (\sqrt{\pNC{n}} + (\pNC{n} / \pNC{W_2}) \bN{N_2})\bigr)$, so merge-sorting by $(j, t)$ takes
\begin{equation*}
  O\biggl(\pNC{\Delta_0} \sqrt{\pNC{n}} \bN{N_1^2} + \frac{\pNC{n} \bN{N_2}}{\bN{N_1^{\pNC{c} \kC{+ 2}}}}\biggr) = O\biggl(\frac{\bN{N}}{\bN{N_1^2}}\biggr)
\end{equation*}
bit operations and $o(\bN{N} / \bN{N_1^2})$ bits of working space.

Scanning all $(j, t)$ with $1 \Le j \Le \pNC{n} / \pNC{W_2}$ and $-\pNC{\Delta_0} - 1 \Le t \Le \pNC{\Delta_0} - 1$ in ascending lexicographic order in parallel with the sorted pair tape supplies the prime factors of $\gcd(m, \pNC{\Pi_0})$ for every $m = j \pNC{W_2} + t \in \pNC{\mathcal{E}}$. When $\gcd(m, \pNC{\Pi_0}) = 1$, no prime pair is present and the divisor $d = 1$ is still processed. For each $m \in \pNC{\mathcal{E}}$, evaluate $\pNC{f}(p)$ once per distinct prime factor $p \mid \gcd(m, \pNC{\Pi_0})$, which costs $O(\omega(m) \pNC{\lambda^{c}}) = O(\tau(m) \pNC{\lambda^{c}})$ bit operations by \eqref{eq:aks-cost}. Then maintain $d$, $\mu(d)$, and $\sum_{p \mid d} \pNC{f}(p)$ incrementally while enumerating all squarefree divisors $d \mid \gcd(m, \pNC{\Pi_0})$ with $k := m / d \Le \pNC{n}$. Each divisor requires only a single evaluation of $\pNC{f}(k)$ in $O(\pNC{\lambda^{c}})$ bit operations and contributes
\begin{equation*}
  \mu(d)\Bigl(\ind_{t \Le -1} - \ind_{\pNC{f}(k) + \sum_{p \mid d} \pNC{f}(p) \Le \pNC{f}(j \pNC{W_2} - 1)}\Bigr)
\end{equation*}
to the exact correction between $\pNC{C}(j \pNC{W_2} - 1)$ in \eqref{eq:C-def} and $\pNC{\widetilde{C}}(\pNC{f}(j \pNC{W_2} - 1))$ in \eqref{eq:C-tilde}.

To bound the total number of divisors enumerated across $\pNC{\mathcal{E}}$, set $g_t := \gcd(\pNC{W_2}, t)$ for each $t$ and note that $\tau(g_t) \Le 2^{\omega(\pNC{W_2})}$ and
\begin{equation*}
  \tau(j \pNC{W_2} + t) \Le \tau(g_t) \, \tau\biggl(j \frac{\pNC{W_2}}{g_t} + \frac{t}{g_t}\biggr).
\end{equation*}
Because $\gcd(\pNC{W_2} / g_t,\, t / g_t) = 1$, every divisor $d$ of $j (\pNC{W_2} / g_t) + t / g_t$ is coprime to $\pNC{W_2} / g_t$ and determines a unique congruence class for $j \bmod d$. Dirichlet's hyperbola method \citep[Section~2.1]{montgomery2007multiplicative}, \eqref{eq:W1-W2}, and \eqref{eq:Delta0} therefore yield
\begin{align*}
  \sum_{m \in \pNC{\mathcal{E}}} \tau(m)
  &\Le 2 \sum_{t = -\pNC{\Delta_0} - 1}^{\pNC{\Delta_0} - 1} \tau(g_t) \sum_{\substack{d \Le \sqrt{2 \pNC{n}} \\ \gcd(d, \pNC{W_2} / g_t) = 1}} \biggl(\frac{\pNC{n}}{\pNC{W_2} d} + 1\biggr) \\
  &\Le (4 \pNC{\Delta_0} + 2) \, 2^{\omega(\pNC{W_2})} \biggl(\frac{\pNC{n}}{\pNC{W_2}} \bigl(\log\sqrt{2 \pNC{n}} + 1\bigr) + \sqrt{2 \pNC{n}}\biggr) \\
  &= O\biggl(\pNC{\Delta_0} \bN{N_1^{\kC{o(1)}}} \sqrt{\pNC{n}} + \frac{\pNC{n}}{\bN{N_1^{\pNC{c} \kC{+ 3 - o(1)}}}}\biggr).
\end{align*}
Multiplying by $O(\pNC{\lambda^{c}})$ bit operations per divisor from \eqref{eq:aks-cost} gives $O(\bN{N} / \bN{N_1^2})$ bit operations.

Finally, because $j \mapsto \pNC{f}(j \pNC{W_2} - 1)$ from \eqref{eq:log-approx} is non-decreasing, a single monotone scan of the prefix-sum tape extracts every $\pNC{\widetilde{C}}(\pNC{f}(j \pNC{W_2} - 1))$ in \eqref{eq:C-tilde}, adds the local correction on $\pNC{\mathcal{E}}$, and applies \eqref{eq:legendre} to output all $\pi(j \pNC{W_2} - 1)$ in $O(\bN{N} / \bN{N_1^2})$ bit operations and $O(\bN{N} / \bN{N_1^2})$ bits of working space.
\end{proof}

\section{Decoding, elimination, and proofs of the main theorems}
\label{sec:proofs}

\subsection{Table-free syndrome decoding}
\label{subsec:decoding}

We decode nonzero $\pNC{B_1}$-bit syndromes from \eqref{eq:params} and \eqref{eq:Phi} without lookup tables by Berlekamp--Massey synthesis and deterministic trace-splitting factorization over $\bN{F} \cong \F_{2^{\bN{R_2}}}$.

\begin{lemma}
\label{lem:decode}
A deterministic MTM procedure $\pNC{\mathcal{D}}$ takes $z \in \F_2^{\pNC{B_1}}$ and returns an ascending list of at most $\pNC{R_3}$ positions in $\{0, \dotsc, \bN{W_1} - 1\}$ in $O(\bN{R_2^4} \pNC{R_3^2})$ bit operations and $O(\pNC{B_1})$ bits of working space, such that:
\begin{enumerate}
  \item[\textup{(a)}] if $z = \pNC{\Phi}(v)$ in \eqref{eq:Phi} for some $v \in \F_2^{\bN{W_1}}$ with Hamming weight $\wt(v) \Le \pNC{R_3}$, then $\pNC{\mathcal{D}}(z)$ returns the exact support of $v$;
  \item[\textup{(b)}] for every $z \in \F_2^{\pNC{B_1}}$, $\pNC{\mathcal{D}}(z)$ returns at most $\pNC{R_3}$ positions, and $\pNC{\mathcal{D}}(0)$ is empty.
\end{enumerate}
\end{lemma}

\begin{proof}[Proof of Lemma~\ref{lem:decode}]
If $z = 0$, return the empty list. Otherwise run Berlekamp--Massey \citep{berlekamp1968algebraic,massey1969shift} over $\bN{F}$ on the $2 \pNC{R_3}$ coordinates of $z = (z_0, \dotsc, z_{2 \pNC{R_3} - 1}) \in \bN{F^{\kC{2 \pNC{R_3}}}}$ in \eqref{eq:Phi} in $O(\pNC{R_3^2} \bN{R_2^2})$ bit operations to obtain a minimal recurrence $\Lambda(X)$ with $\Lambda(0) = 1$ and degree $r \Le 2 \pNC{R_3}$. Whenever $z = \pNC{\Phi}(v)$ has support $\{u_1, \dotsc, u_\ell\}$ with $1 \Le \ell \Le \pNC{R_3}$, the locator and evaluator polynomials
\begin{equation*}
  \Lambda_v(X) := \prod_{k=1}^{\ell} (1 - \bN{\xi_{\kC{u_k}}} X), \qquad
  \Omega(X) := \sum_{k=1}^{\ell} \prod_{j \neq k} (1 - \bN{\xi_{\kC{u_j}}} X)
\end{equation*}
satisfy the syndrome key equation
\begin{equation*}
  \sum_{j=0}^{2 \pNC{R_3} - 1} z_j X^j \equiv \frac{\Omega(X)}{\Lambda_v(X)} \pmod{X^{2 \pNC{R_3}}}.
\end{equation*}
Because the elements $\bN{\xi_{\kC{u}}}$ are nonzero and pairwise distinct, $\Omega(\bN{\xi_{\kC{u_k}}^{\kC{-1}}}) = \prod_{j \neq k} (1 - \bN{\xi_{\kC{u_j}}} \bN{\xi_{\kC{u_k}}^{\kC{-1}}}) \neq 0$ for every $k$, so $\gcd(\Omega, \Lambda_v) = 1$ in characteristic two, forcing $\Lambda = \Lambda_v$ and $r = \ell \Le \pNC{R_3}$.

Reject and return the empty list if $r = 0$, $r > \pNC{R_3}$, $\Lambda(0) \neq 1$, or $\gcd(\Lambda, \Lambda') \neq 1$. Because $\bN{F}$ is finite and hence perfect, $\gcd(\Lambda, \Lambda') = 1$ certifies that $\Lambda$ is squarefree. Form the reciprocal polynomial $\widetilde{\Lambda}(X) := X^r \Lambda(1 / X)$, and fix a basis $a_1, \dotsc, a_{\bN{R_2}}$ of $\bN{F} / \F_2$. To factor $\widetilde{\Lambda}$ over $\bN{F}$, iterate over $k = 1, \dotsc, \bN{R_2}$: for each current factor $f(X)$, define the trace polynomial
\begin{equation*}
  \Tr_k(X) := \sum_{i=0}^{\bN{R_2} - 1} (a_k X)^{2^i} \bmod f(X),
\end{equation*}
and split $f(X)$ via $\gcd(f, \Tr_k)$ and $\gcd(f, \Tr_k + 1)$. For any two distinct roots $\xi_1 \neq \xi_2 \in \bN{F}$, the absolute trace $\beta \mapsto \Tr_{\bN{F} / \F_2}(\beta (\xi_1 - \xi_2))$ is not identically zero on $\bN{F}$ and is therefore nonzero on some basis element $a_k$, separating $\xi_1$ and $\xi_2$ into different factors. Any nonlinear irreducible factor whose roots outside $\bN{F}$ do not map into $\F_2$ under $\Tr_k$ is dropped by this split, strictly lowering the total degree below $r$. Across the $\bN{R_2}$ basis elements, each factor $f$ of degree $d$ requires $\bN{R_2} - 1$ squarings modulo $f$ in $O(d^2 \bN{R_2^3})$ bit operations plus polynomial GCDs in $O(d^2 \bN{R_2^2})$ bit operations. Since $\sum d^2 \Le (\sum d)^2 \Le \pNC{R_3^2}$, this factorization takes $O(\bN{R_2^4} \pNC{R_3^2})$ bit operations and $O(\pNC{R_3} \bN{R_2}) = O(\pNC{B_1})$ bits of working space.

Finally, verify that $\widetilde{\Lambda}$ has no nonlinear irreducible factors and splits completely into $r$ linear roots $\xi \in \bN{F}$ whose integer encodings $w \in [0, 2^{\bN{R_2}})$ satisfy $1 \Le w \Le \bN{W_1}$, sort the positions $u := w - 1$ as $u_1 < \dotsb < u_r$, and verify $\sum_{k=1}^{r} \pNC{\phi}(u_k) = z$ using $\pNC{\phi}$ from \eqref{eq:Phi} in $O(\pNC{R_3^2} \bN{R_2^2})$ bit operations. Return the sorted list if all checks pass, and return the empty list otherwise.
\end{proof}

\subsection{Amortized gap-encoded square-multiple elimination}
\label{subsec:elim}

Represent an ascending integer stream $x_1 < \dotsb < x_m$ in $[X, X')$ in gap-encoded form $(x_1; \delta_2, \dotsc, \delta_m)$ by writing each gap $\delta_k := x_k - x_{k-1} \Ge 1$ in binary with leading zeros stripped. By Jensen's inequality for $t \mapsto \log_2(t + 1)$, its bit length is at most
\begin{equation}
\label{eq:jensen}
  O\bigl(\log(X' + 2)\bigr) + m \biggl(\log_2\biggl(\frac{X' - X}{m} + 1\biggr) + 3\biggr).
\end{equation}
All discovered primes $p < X$ (for any threshold $X \Le \pNC{n}$) are stored on a work tape $\bN{\mathcal{P}}$ in gap-encoded form, occupying $O(\bN{N} \bN{N_2} / \bN{N_1})$ bits by \eqref{eq:jensen}.

We first bound the bit cost of merging two disjoint gap-encoded streams without maintaining $\bN{N_1}$-bit absolute coordinates.

\begin{lemma}
\label{lem:merge}
Two disjoint nonempty gap-encoded ascending streams inside $[X, X')$ of combined bit length $L$ can be merged into one gap-encoded ascending stream on a deterministic MTM in $O(\log(X' + 2) + L)$ bit operations and $O(\log(X' + 2) + L)$ bits of working space.
\end{lemma}

\begin{proof}[Proof of Lemma~\ref{lem:merge}]
Write the two input streams as $(x_1; \dotsb)$ and $(y_1; \dotsb)$. Emit $\min(x_1, y_1)$, store a $1$-bit flag indicating which stream holds it, and store the positive difference $D_0 := |x_1 - y_1| \Ge 1$ least-significant-bit (LSB) first with dynamic leading-zero stripping and a most-significant-bit (MSB) sentinel, keeping the tape head at the LSB of $D_0$. Maintain the invariant that if the winning stream stands at $x$, then the other stream stands at $x + D_0$ with $D_0 \Ge 1$.

While both streams remain active, read the next gap $\delta$ of bit length $b_\delta$ from the winning stream and copy the lowest $b_\delta$ bits of $D_0$ onto a scratch tape in $O(b_\delta)$ steps. Subtract $\delta$ from $D_0$ in place, LSB first. If $\delta < D_0$, no borrow passes the MSB sentinel; emit $\delta$, strip newly created MSB zeros from $D_0$, and return the head to the LSB of $D_0$, preserving $D_0 - \delta \Ge 1$ by disjointness. If $\delta > D_0$, then the bit length $\operatorname{len}(D_0)$ satisfies $\operatorname{len}(D_0) \Le b_\delta$, so the borrow hits the MSB sentinel at position at most $b_\delta$ and the scratch tape holds the complete previous value $d < \delta$ of $D_0$; emit $d \Ge 1$, flip the winning-stream flag, and overwrite the $D_0$ tape with $\delta - d \Ge 1$ in $O(b_\delta)$ steps.

Once the winning stream ends, emit $D_0 \Ge 1$ and copy the remaining gaps from the other stream in $O(\log(X' + 2) + L)$ steps. Let $C_1 \Ge 1$ bound the head steps per visited bit during subtraction, borrow propagation, MSB-zero stripping, and head return, and define the potential
\begin{equation}
\label{eq:potential}
  \Psi(D_0) := C_1 \bigl(\#\{\text{0-bits in } D_0\} + \operatorname{len}(D_0)\bigr) \Ge 0,
\end{equation}
whose initial value at $D_0 = |x_1 - y_1|$ satisfies $\Psi(D_0) = O(\log(X' + 2))$. When $\delta < D_0$, updating the lowest $b_\delta$ bits uses at most $C_1 b_\delta$ steps and adds at most $b_\delta$ zero bits. A borrow chain visiting $t \Ge 1$ bits above $b_\delta$ flips $t - 1$ zero bits to $1$ and one $1$-bit to $0$, using at most $C_1 t$ steps and changing $\#\{\text{0-bits}\}$ by $2 - t$, so actual steps plus potential change from the borrow chain are at most $C_1 t + C_1(2 - t) = 2 C_1 = O(1)$. Stripping $u$ MSB zeros uses at most $C_1 u$ steps and reduces $\operatorname{len}(D_0)$ by $u$. When $\delta > D_0$, the iteration takes $O(b_\delta)$ steps and increases $\Psi(D_0)$ in \eqref{eq:potential} by at most $2 C_1 b_\delta$. Thus actual steps plus $\Delta \Psi(D_0)$ are $O(b_\delta + 1)$ per iteration, summing to $O(\log(X' + 2) + L)$ bit operations.
\end{proof}

Applying Lemma~\ref{lem:merge} across dyadic bands of odd multipliers eliminates all nontrivial odd square multiples from a compressed tape interval in sublinear time and working space.

\begin{proposition}
\label{prop:elim}
Set $\pNC{n_0} := \bN{W_3} \lceil \pNC{n^{\kC{3/5}}} / \bN{W_3} \rceil$, and fix an interval $[X, X') \subset [\pNC{n_0}, \pNC{n})$ with $\bN{W_3} \mid X, X'$ and $\Delta := X' - X$ satisfying $X / \bN{N_1} \Le \Delta \Le 8 X$. Let $A_0 \Ge 3$ be an integer, and suppose $\bN{\mathcal{P}}$ contains all primes $p < X' / A_0^2$; for $A_0 = 3$, this holds whenever $\bN{\mathcal{P}}$ contains all primes $p < X$. Given $\bN{\mathcal{P}}$ and the compressed $\bN{W_1}$-block tape for $[X, X')$, a deterministic MTM can XOR $\pNC{\phi}(a^2 p \bmod \bN{W_1})$ from \eqref{eq:Phi} into the $\bN{W_1}$-block encoding of every odd square multiple $a^2 p \in [X, X')$ with $a \Ge A_0$ odd and $p \Ge 3$ prime with worst-case cost
\begin{equation}
\label{eq:elim-cost}
  \text{time } O\biggl(\frac{X \bN{N_2}}{A_0 \bN{N_1}} + \frac{\Delta \bN{N_2^3}}{\bN{N_1}}\biggr) \text{ bit operations}, \qquad \text{space } O\biggl(\frac{\Delta \bN{N_2}}{\bN{N_1}} + \frac{\Delta \pNC{B_1}}{\bN{W_1}}\biggr) \text{ bits.}
\end{equation}
\end{proposition}

\begin{proof}[Proof of Proposition~\ref{prop:elim}]
Set $r_0 := \lfloor (\log_2 X) / 4 \rfloor$ and split odd integers $a \in [A_0, \sqrt{X'}]$ into the dyadic bands
\begin{equation}
\label{eq:bands}
  \begin{aligned}
    \mathcal{A}_r &:= \bigl\{a \text{ odd} : \max(A_0, 2^r + 1) \Le a \Le \min(2^{r+1}, X^{1/4})\bigr\}, \qquad 1 \Le r \Le r_0,\; 2^{r+1} \Ge A_0, \\
    \mathcal{A}_0 &:= \bigl\{a \text{ odd} : \max(A_0, \lfloor X^{1/4} \rfloor + 1) \Le a \Le \sqrt{X'}\bigr\}.
  \end{aligned}
\end{equation}
For each odd $a \Ge A_0$, define the square-multiple run
\begin{equation*}
  \mathcal{R}_a := \bigl\{a^2 p \in [X, X') : p \Ge 3 \text{ prime}\bigr\}.
\end{equation*}
By unique factorization, the runs $\mathcal{R}_a$ are pairwise disjoint. Initialize an empty gap-encoded accumulator $\mathcal{M}$ and iterate $r$ downward from $r_0$ to the smallest index $r_{\min} \Ge 1$ with $2^{r_{\min} + 1} \Ge A_0$, skipping any empty band $\mathcal{A}_r$; when $A_0 > X^{1/4}$, every band $\mathcal{A}_r$ with $1 \Le r \Le r_0$ is empty.

For each $a \in \mathcal{A}_r$ in \eqref{eq:bands}, we have $a^2 p \in [X, X')$ if and only if $p \in [\beta_a, \beta_a')$, where
\begin{equation*}
  \beta_a := \biggl\lceil \frac{X}{a^2} \biggr\rceil, \qquad
  \beta_a' := \biggl\lceil \frac{X'}{a^2} \biggr\rceil, \qquad
  |\mathcal{R}_a| = O\biggl(\frac{\Delta}{a^2 \bN{N_1}}\biggr)
\end{equation*}
by the Brun--Titchmarsh theorem \citep[Theorem~3.9]{montgomery2007multiplicative}, since $\Delta / a^2 \Ge X^{1/2} / \bN{N_1} \Ge \pNC{n^{\kC{3/10}}} / \bN{N_1}$. The prefix of $\bN{\mathcal{P}}$ up to $\beta_a' < 9 X / a^2 + 1$ has bit length $O(X \bN{N_2} / (a^2 \bN{N_1}) + \bN{N_1})$ by \eqref{eq:jensen}, so scanning $\bN{\mathcal{P}}$ with two LSB-first stripped countdown registers $\beta_a - p$ and $\beta_a' - p$ takes $O(X \bN{N_2} / (a^2 \bN{N_1}) + \bN{N_1^2})$ bit operations by the potential argument \eqref{eq:potential} of Lemma~\ref{lem:merge}. Writing $\delta_k$ for the consecutive prime gaps in $[\beta_a, \beta_a')$, computing the scaled gaps $a^2 \delta_k$ by schoolbook multiplication takes $O(r \bN{N_2} \Delta / (a^2 \bN{N_1}))$ bit operations by \eqref{eq:jensen}. Summing over $a \in \mathcal{A}_r$ yields
\begin{equation*}
  O\biggl(\frac{X \bN{N_2}}{2^r \bN{N_1}} + \frac{r \bN{N_2} \Delta}{2^r \bN{N_1}} + 2^r \bN{N_1^2}\biggr)
\end{equation*}
bit operations.

Next we merge the runs within band $\mathcal{A}_r$ and fold the resulting stream into $\mathcal{M}$. Merge the $|\mathcal{A}_r| \Le 2^r$ runs into one stream $\mathcal{G}_r$ across at most $r$ passes via Lemma~\ref{lem:merge}. At any intermediate pass with $k \Le 2^r$ nonempty runs of sizes summing to $m_r = O(\Delta / (2^r \bN{N_1}))$, applying \eqref{eq:jensen} and Jensen's inequality across the $k$ runs bounds the combined bit length by
\begin{equation*}
  O(2^r \bN{N_1}) + m_r \biggl(\log_2\biggl(\frac{k \Delta}{m_r} + 1\biggr) + 3\biggr)
  = O\biggl(2^r \bN{N_1} + \frac{\Delta (r + \bN{N_2})}{2^r \bN{N_1}}\biggr) = O\biggl(\frac{\Delta \bN{N_2}}{\bN{N_1}}\biggr) \text{ bits.}
\end{equation*}
By Lemma~\ref{lem:merge}, all $r$ passes take $O\bigl(r 2^r \bN{N_1} + r (r + \bN{N_2}) \Delta / (2^r \bN{N_1})\bigr)$ bit operations. Because $r$ decreases from $r_0$ to $r_{\min}$, the accumulator holds
\begin{equation*}
  |\mathcal{M}| = \sum_{j = r + 1}^{r_0} m_j = O\biggl(\frac{\Delta}{2^r \bN{N_1}}\biggr)
\end{equation*}
items, so merging $\mathcal{G}_r$ and $\mathcal{M}$ takes $O\bigl(\bN{N_1} + (r + \bN{N_2}) \Delta / (2^r \bN{N_1})\bigr)$ bit operations. Summing over $r_{\min} \Le r \Le r_0$ with $2^{r_{\min}} \asymp A_0$ gives $O(X \bN{N_2} / (A_0 \bN{N_1}) + \Delta \bN{N_2} / \bN{N_1})$ bit operations and $O(\Delta \bN{N_2} / \bN{N_1})$ bits of working space.

For the tail band $\mathcal{A}_0$ in \eqref{eq:bands}, every prime $p \Ge 3$ with $a^2 p < X'$ for some $a \in \mathcal{A}_0$ satisfies
\begin{equation*}
  p < \frac{X'}{\max(A_0^2, X^{1/2})} \Le \frac{X'}{A_0^2}, \qquad
  \#\bigl\{(a, p) : a \in \mathcal{A}_0,\, p \Ge 3 \text{ prime},\, a^2 p < X'\bigr\} \Le \sum_{p < 9 X^{1/2}} \sqrt{\frac{X'}{p}} = O(X^{3/4}),
\end{equation*}
so every such prime already lies on $\bN{\mathcal{P}}$. Scan the odd primes $p \Ge 3$ in that prefix of $\bN{\mathcal{P}}$ once, testing both $p A_0^2 < X'$ and $p^2 X < (X')^2$ purely in integers; for each such $p$, compute the starting odd $a \in \mathcal{A}_0$ via $\lceil \sqrt{X / p} \rceil$ in $O(\bN{N_1^2})$ bit operations and iterate over odd $a \in \mathcal{A}_0$ with $X \Le a^2 p < X'$. Generating, merge-sorting, and merging these multiples with $\mathcal{M}$, bypassing Lemma~\ref{lem:merge} whenever a stream is empty, take $O(\Delta \bN{N_2} / \bN{N_1})$ bit operations and $O(\Delta \bN{N_2} / \bN{N_1})$ bits of working space.

This produces a gap-encoded ascending list $(x_1; \delta_2, \dotsc, \delta_m)$ of all $m = O(\Delta / \bN{N_1})$ odd square multiples in $[X, X')$ with $a \Ge A_0$. Scanning this list once along the compressed tape divides each $b_k$-bit gap $\delta_k$ by $\bN{W_1}$ in $O((b_k + \bN{N_2}) \bN{N_2})$ bit operations to obtain quotient $q_k$ and remainder $r_k \in [0, \bN{W_1})$, updating $u_k := (u_{k-1} + r_k) \bmod \bN{W_1}$ with carry $c_k \in \{0, 1\}$. Advancing the tape head by $q_k + c_k$ blocks of $\pNC{B_1}$ bits using an LSB-first stripped decrement counter takes $O(\Delta \pNC{B_1} / \bN{W_1} + \Delta \bN{N_2} / \bN{N_1})$ bit operations across the scan. Computing and XORing $\pNC{\phi}(u_k)$ on the fly takes $O(\bN{N_2^3})$ bit operations per item, giving $O(\Delta \bN{N_2^3} / \bN{N_1})$ bit operations in total and proving \eqref{eq:elim-cost}.
\end{proof}

\subsection{Proofs of Theorems~\ref{thm:linear} and~\ref{thm:gap}}
\label{subsec:main-proofs}

We now assemble the components from Sections~\ref{sec:prelim}--\ref{sec:counting}, \ref{subsec:decoding}, and~\ref{subsec:elim} to prove Theorem~\ref{thm:gap} first, and then invoke it on a short prefix to prove Theorem~\ref{thm:linear}.

\begin{proof}[Proof of Theorem~\ref{thm:gap}]
Construct the moduli and parameters of Lemma~\ref{lem:moduli} and \eqref{eq:params}, together with the finite fields $\bN{F} \cong \F_{2^{\bN{R_2}}}$ and $\pNC{K} \cong \F_{\pNC{p_0^4}}$ and the primitive root $\pNC{q} \in \pNC{K^{\kC{\times}}}$ via Lemma~\ref{lem:K-mul}, in $\pNC{n^{\kC{1/3 + o(1)}}}$ bit operations and $\pNC{n^{\kC{1/3 + o(1)}}}$ bits of working space. Compute all boundary counts $\pi(j \pNC{W_2} - 1)$ for $1 \Le j \Le \pNC{n} / \pNC{W_2}$ via Theorem~\ref{thm:counting} in $O(\bN{N} / \bN{N_1^2})$ bit operations and $O(\bN{N} / \bN{N_1^2})$ bits of working space. Generate and merge-sort, with multiplicities preserved, the $O(\sqrt{\pNC{n}} \bN{N_2})$ higher-power triples $(m, p, \nu)$ with $m \Ge 1$ odd, $p \Ge 3$ prime, $\nu \Ge 2$, and $m^2 p^\nu < \pNC{n}$ once in $O(\sqrt{\pNC{n}} \bN{N_1^2} \bN{N_2})$ bit operations and $O(\sqrt{\pNC{n}} \bN{N_1} \bN{N_2})$ bits of working space.

Process the $\bN{R_1} = \lceil \bN{N_2} \rceil$ disjoint segments $\pNC{\mathcal{S}_{\kC{s}}}$ in \eqref{eq:segments} in ascending order of $s$. For each segment $\pNC{\mathcal{S}_{\kC{s}}}$, invoke Proposition~\ref{prop:compressed-A} with the slice of pre-sorted higher-power triples falling in $\pNC{\mathcal{S}_{\kC{s}}}$ to build the compressed $\bN{W_1}$-block tape $\pNC{\mathcal{T}_{\kC{s}}}$ of length $(\pNC{L_1} / \bN{W_1}) \pNC{B_1} = O(\bN{N} \bN{N_2} / \bN{N_1})$ bits and the sorted overflow list $\pNC{\mathcal{F}_{\kC{s}}}$, discarding $\pNC{\mathcal{T}_{\kC{s}}}$ and $\pNC{\mathcal{F}_{\kC{s}}}$ before advancing to $\pNC{\mathcal{S}_{\kC{s+1}}}$. By Proposition~\ref{prop:compressed-A}(c), total convolution bit time across all $\bN{R_1}$ segments satisfies \eqref{eq:compressed-A-time} in $O(\bN{N} \bN{N_2} / \bN{N_1})$ bits of working space.

On $\pNC{\mathcal{S}_{\kC{0}}}$, enumerate all primes below $\pNC{n_0}$ from Proposition~\ref{prop:elim} via a merge-based segmented sieve in $\bN{N^{\kC{3/5 + o(1)}}}$ bit operations and $\bN{N^{\kC{3/10 + o(1)}}}$ bits of working space, and record them on $\bN{\mathcal{P}}$. Partition $[\pNC{n_0}, \pNC{L_1})$ into geometric epochs $\pNC{\mathcal{I}_{\kC{t}}} := [\pNC{X_{\kC{t}}}, \pNC{X_{\kC{t+1}}})$ starting at $\pNC{X_{\kC{0}}} := \pNC{n_0}$, setting $\pNC{X_{\kC{t+1}}} := \pNC{L_1}$ whenever $\pNC{L_1} \Le 5 \pNC{X_{\kC{t}}}$ and $\pNC{X_{\kC{t+1}}} := 4 \pNC{X_{\kC{t}}}$ otherwise. Every epoch $\pNC{\mathcal{I}_{\kC{t}}}$ has $\bN{W_3}$-aligned endpoints and satisfies
\begin{equation}
\label{eq:epoch-bounds}
  \frac{\pNC{X_{\kC{t}}}}{\bN{N_1}} \Le \pNC{X_{\kC{t+1}}} - \pNC{X_{\kC{t}}} \Le 4 \pNC{X_{\kC{t}}} < 8 \pNC{X_{\kC{t}}}, \qquad \pNC{X_{\kC{t+1}}} \Le 5 \pNC{X_{\kC{t}}} < 9 \pNC{X_{\kC{t}}}.
\end{equation}
Process the epochs $\pNC{\mathcal{I}_{\kC{t}}}$ sequentially, updating $\bN{\mathcal{P}}$ after each epoch before advancing to the next. Because $a \Ge 3$ implies $a^2 \Ge 9$, \eqref{eq:epoch-bounds} guarantees that every nontrivial odd square multiple $a^2 p \in \pNC{\mathcal{I}_{\kC{t}}}$ satisfies $p < \pNC{X_{\kC{t+1}}} / 9 < \pNC{X_{\kC{t}}}$, so all required primes already lie on $\bN{\mathcal{P}}$ and Proposition~\ref{prop:elim} with $A_0 = 3$ applies to every $\pNC{\mathcal{I}_{\kC{t}}}$ with cost \eqref{eq:elim-cost}.

For every $s \Ge 1$, any nontrivial odd square multiple $a^2 p \in \pNC{\mathcal{S}_{\kC{s}}}$ similarly satisfies $p < (s + 1) \pNC{L_1} / 9 < s \pNC{L_1}$, so all required primes are already on $\bN{\mathcal{P}}$. Proposition~\ref{prop:elim} with $A_0 = 3$ therefore applies directly to $\pNC{\mathcal{S}_{\kC{s}}}$ with $X = s \pNC{L_1}$ and $\Delta = \pNC{L_1} \Ge X / \bN{N_1}$ in $O(s \pNC{L_1} \bN{N_2} / \bN{N_1} + \pNC{L_1} \bN{N_2^3} / \bN{N_1})$ bit operations and $O(\bN{N} \bN{N_2} / \bN{N_1})$ bits of working space by \eqref{eq:elim-cost}. Summing elimination over $\pNC{\mathcal{S}_{\kC{0}}}, \dotsc, \pNC{\mathcal{S}_{\kC{\bN{R_1} - 1}}}$ takes $O(\bN{N} \bN{N_2^3} / \bN{N_1})$ bit operations.

After elimination on each epoch of $\pNC{\mathcal{S}_{\kC{0}}}$ or each segment $\pNC{\mathcal{S}_{\kC{s}}}$, note that $\pNC{W_2} \mid \bN{W_3} \mid \pNC{n_0}$ and $\pNC{n_0} \Ge \sqrt{\pNC{n}}$, so $[\pNC{n_0}, \pNC{n})$ decomposes cleanly into $\pNC{W_2}$-blocks $\pNC{\mathcal{B}_{\kC{j}}} = [j \pNC{W_2}, (j + 1) \pNC{W_2}) \subset [\sqrt{\pNC{n}}, \pNC{n})$. Scan these blocks in ascending order of $j$ in parallel with $\pNC{\mathcal{F}_{\kC{s}}}$ and the boundary-count tape. If $j \in \pNC{\mathcal{F}_{\kC{s}}}$, find all primes in $\pNC{\mathcal{B}_{\kC{j}}}$ directly via AKS. Otherwise decode every nonzero $\bN{W_1}$-subblock $i \in \{0, \dotsc, \pNC{W_2} / \bN{W_1} - 1\}$ using $\pNC{\mathcal{D}}$ from Lemma~\ref{lem:decode} to collect the candidate list $\mathcal{C}_j$. On every $j \notin \pNC{\mathcal{F}_{\kC{s}}}$, Propositions~\ref{prop:compressed-A}(a) and~\ref{prop:elim} guarantee that $\pNC{\mathcal{T}_{\kC{s}}}$ holds the exact binary syndromes \eqref{eq:Phi} of the prime indicator on $\pNC{\mathcal{B}_{\kC{j}}}$.

By Lemma~\ref{lem:decode}, each $\bN{W_1}$-subblock with true prime count $\pi_i$ returns $\pi_i$ exact primes when $\pi_i \Le \pNC{R_3}$ and at most $\pNC{R_3} < \pi_i$ positions when $\pi_i > \pNC{R_3}$. Therefore
\begin{equation}
\label{eq:cert-ineq}
  |\mathcal{C}_j| \Le \sum_{i=0}^{\pNC{W_2} / \bN{W_1} - 1} \pi_i = \pi\bigl((j + 1) \pNC{W_2} - 1\bigr) - \pi(j \pNC{W_2} - 1),
\end{equation}
with equality if and only if every subblock has $\pi_i \Le \pNC{R_3}$ and is decoded exactly. Whenever $|\mathcal{C}_j|$ falls short in \eqref{eq:cert-ineq}, discard $\mathcal{C}_j$ and rebuild the exact primes in $\pNC{\mathcal{B}_{\kC{j}}}$ via AKS. All decoding calls take $O((\bN{N} / \bN{N_1}) \bN{R_2^4} \pNC{R_3^2}) = O(\bN{N} \bN{N_2^6} / \bN{N_1})$ bit operations. By Lemma~\ref{lem:crowded-aks}, Proposition~\ref{prop:compressed-A}(b), and \eqref{eq:overflow-count}, all AKS repairs on crowded and overflow blocks take $o(\bN{N} / \bN{N_1^2})$ bit operations. The discovered primes are appended to $\bN{\mathcal{P}}$ (as detailed next), occupying $O(\bN{N} \bN{N_2} / \bN{N_1})$ bits.

It remains to emit the certified primes in gap-encoded form within the target bit time. Peak working space across all phases is $O(\bN{N} \bN{N_2} / \bN{N_1})$ bits. First emit the primes below $\pNC{n_0}$ in gap-encoded form directly from the segmented sieve. Letting $\pNC{p'}$ be the largest prime below $\pNC{n_0}$, initialize an unbounded LSB-first stripped counter $\ell$ of elapsed $\bN{W_1}$-blocks, the previous offset $u_0$, and an LSB-first stripped countdown register $\pNC{D_1}$ by
\begin{equation*}
  \ell := \frac{\pNC{n_0}}{\bN{W_1}} - \biggl\lfloor \frac{\pNC{p'}}{\bN{W_1}} \biggr\rfloor, \qquad u_0 := \pNC{p'} \bmod \bN{W_1}, \qquad \pNC{D_1} := \bN{N} - \pNC{p'}.
\end{equation*}
Across every $\pNC{W_2}$-block $\pNC{\mathcal{B}_{\kC{j}}}$ in $[\pNC{n_0}, \pNC{n})$, whether decoded via $\pNC{\mathcal{D}}$ or rebuilt via AKS, scan the $\bN{W_1}$-subblocks $i = 0, \dotsc, \pNC{W_2} / \bN{W_1} - 1$ in ascending order. During AKS repair of a block $\pNC{\mathcal{B}_{\kC{j}}}$, iterate directly over subblock offsets $(i, u)$ so no extra division by $\bN{W_1}$ is needed.

At each prime with offset $u \in [0, \bN{W_1})$, compute the stripped gap
\begin{equation}
\label{eq:gap-delta}
  \delta := \ell \bN{W_1} + u - u_0
\end{equation}
of bit length $b_\delta$ in $O\bigl(\bN{R_2} (\log(\ell + 2) + 1)\bigr)$ bit operations and subtract $\delta$ in \eqref{eq:gap-delta} from $\pNC{D_1}$ in amortized $O(b_\delta + 1)$ bit operations by the potential argument \eqref{eq:potential} of Lemma~\ref{lem:merge}. If $\delta > \pNC{D_1}$, which occurs when the borrow passes the MSB sentinel, halt immediately without emitting $\delta$. Otherwise emit $\delta$ to both $\bN{\mathcal{P}}$ and the output tape, halt immediately if the updated register $\pNC{D_1}$ equals $0$, and otherwise reset $\ell \leftarrow 0$ and $u_0 \leftarrow u$. Upon finishing each $\bN{W_1}$-subblock, increment $\ell$ in amortized $O(1)$ bit operations; if the scan reaches the end of $[0, \pNC{n})$ without halting earlier, terminate.

By \eqref{eq:jensen}, gap emission takes $O(\bN{N} \bN{N_2^2} / \bN{N_1})$ bit operations. All non-convolution phases therefore take $O(\bN{N} \bN{N_2^6} / \bN{N_1})$ bit operations, so the total bit time matches the time bound in \eqref{eq:gap-time}, proving Theorem~\ref{thm:gap}.
\end{proof}

\begin{proof}[Proof of Theorem~\ref{thm:linear}]
To achieve the sharper working space \eqref{eq:opt-space}, set the segment count
\begin{equation}
\label{eq:K-max}
  \bN{K_0} := \biggl\lfloor \frac{\bN{W_1}}{\rho(\bN{W_1}) \bN{R_1^6}} \biggr\rfloor
  = \exp\biggl(\bigl(\log 2 - o(1)\bigr) \frac{\bN{N_2}}{\bN{N_3}}\biggr),
\end{equation}
which is computable from $\bN{W_1}$ and $\rho(\bN{W_1})$ in $\operatorname{poly}(\bN{N_2})$ bit operations by Lemma~\ref{lem:moduli}. With $\bN{W_3}$ from \eqref{eq:W-est} and $\pNC{B_2}$ from \eqref{eq:params}, set
\begin{equation}
\label{eq:L0-def}
  \pNC{L_0} := 2 \pNC{B_2} \bN{W_3} \biggl\lceil \frac{\bN{N} + 1}{2 \bN{K_0} \pNC{B_2} \bN{W_3}} \biggr\rceil,
\end{equation}
so that $2 \pNC{B_2} \bN{W_3} \mid \bN{K_0} \pNC{L_0} = (1 + o(1)) \bN{N}$, partitioning $[0, \bN{K_0} \pNC{L_0})$ into $\bN{K_0}$ segments $[s \pNC{L_0}, (s + 1) \pNC{L_0})$ ($0 \Le s < \bN{K_0}$). Replacing $\pNC{n} = \bN{R_1} \pNC{L_1}$ by $\bN{K_0} \pNC{L_0}$ (which satisfies $2 \pNC{B_2} \bN{W_3} \mid \bN{K_0} \pNC{L_0}$ and $2 \pNC{L_0} > \pNC{n_0} > \sqrt{\bN{K_0} \pNC{L_0}}$) preserves Lemma~\ref{lem:crowded-aks}, Remark~\ref{rem:interval-A}, Theorem~\ref{thm:counting}, and Proposition~\ref{prop:elim}.

First run the Theorem~\ref{thm:gap} algorithm up to $2 \pNC{L_0}$ from \eqref{eq:L0-def} to construct a gap-encoded base prime tape holding all primes $p \Le 2 \pNC{L_0}$ in $O(\bN{N} / \bN{K_0})$ bit operations and $O(\bN{N} \bN{N_2} / (\bN{K_0} \bN{N_1}))$ bits of working space. Precompute the boundary counts $\pi(j \pNC{W_2} - 1)$ ($1 \Le j \Le \bN{K_0} \pNC{L_0} / \pNC{W_2}$) via Theorem~\ref{thm:counting} on $[0, \bN{K_0} \pNC{L_0})$ (using $O(\bN{N} / \bN{N_1^2})$ bit operations and bits of working space) and generate the sorted higher-power triples $(m, p, \nu)$ ($\nu \Ge 2$, $m^2 p^\nu < \bN{K_0} \pNC{L_0}$) once; both tapes occupy $o(\bN{N} / \bN{N_1^2})$ bits.

We define a recursive deterministic procedure $\pNC{\mathsf{Rec}}(X, L, M)$ for any $2 \pNC{B_2} \bN{W_3}$-aligned interval $\mathcal{I} = [X, X + L) \subset [2 \pNC{L_0}, \bN{K_0} \pNC{L_0})$ indexed by an odd integer $M < \sqrt{\bN{K_0}}$ satisfying the invariant
\begin{equation}
\label{eq:rec-inv}
  \frac{X}{L} < \bN{K_0}, \qquad \frac{\pNC{L_0}}{M^2} \Le L \Le \frac{2 \pNC{L_0}}{M^2}, \qquad X + L \Le \frac{2 \bN{K_0} \pNC{L_0}}{M^2}.
\end{equation}
First invoke Remark~\ref{rem:interval-A} (with upper bound $\bN{K_0} \pNC{L_0}$) to build the compressed syndrome tape and overflow list for $\mathcal{I}$ with cost \eqref{eq:interval-A-cost}. Set
\begin{equation*}
  \bN{A_{\kC{M}}} := \max\biggl(3,\; \biggl\lceil \frac{\sqrt{\bN{K_0}}}{M} \biggr\rceil\biggr).
\end{equation*}
By \eqref{eq:rec-inv}, every odd multiplier $a \Ge \bN{A_{\kC{M}}}$ with $a^2 p < X + L$ satisfies
\begin{equation*}
  p < \frac{X + L}{\bN{A_{\kC{M}}^2}} \Le \frac{2 \bN{K_0} \pNC{L_0}}{M^2 \bN{A_{\kC{M}}^2}} \Le 2 \pNC{L_0},
\end{equation*}
so all required primes already lie on the base prime tape; eliminate all odd multipliers $a \Ge \bN{A_{\kC{M}}}$ in one call to Proposition~\ref{prop:elim} with $A_0 = \bN{A_{\kC{M}}} \Ge 3$.

For each odd $a \in [3, \bN{A_{\kC{M}}})$ sequentially, cover $[X / a^2, (X + L) / a^2)$ by the minimal $2 \pNC{B_2} \bN{W_3}$-aligned interval $\mathcal{I}_a = [X_a, X_a + L_a)$. For every integer $m \Ge 1$, the multiple $2 m \pNC{L_0}$ is divisible by $2 \pNC{B_2} \bN{W_3}$ by \eqref{eq:L0-def}. Consequently, rounding endpoints downward and upward to multiples of $2 \pNC{B_2} \bN{W_3}$ preserves $X \Ge 2 m \pNC{L_0}$ whenever $s \Ge 2 m M^2$, and preserves $X + L \Le 2 m \pNC{L_0}$ whenever $s + 1 \Le 2 m M^2$, inductively along every root-to-leaf path from $[s \pNC{L_0}, (s + 1) \pNC{L_0})$. Taking $m = 1$ at multiplier $M a$ ensures that $\mathcal{I}_a$ never straddles $2 \pNC{L_0}$. If $X_a + L_a \Le 2 \pNC{L_0}$, read the primes in $[X / a^2, (X + L) / a^2)$ from the base prime tape; otherwise $X_a \Ge 2 \pNC{L_0}$, and invoke $\pNC{\mathsf{Rec}}(X_a, L_a, M a)$ recursively, clipping its gap-encoded output to $[X / a^2, (X + L) / a^2)$ and scaling gaps by $a^2$.

Because $2 \pNC{B_2} \bN{W_3} / (\pNC{L_0} / \bN{K_0}) = \bN{N^{\kC{-1 + o(1)}}} < \bN{N_1^{-10}} / 2$ for large $\bN{N}$, each rounding step inflates both $L_a$ and $X_a + L_a$ by a factor at most $1 + \bN{N_1^{-10}}$ while preserving $X_a / L_a \Le X / L < \bN{K_0}$. Since $(1 + \bN{N_1^{-10}})^{\lceil \log_9 \bN{K_0} \rceil} < 2$, the invariant \eqref{eq:rec-inv} holds at every depth up to $\lceil \log_9 \bN{K_0} \rceil$.

As each nonempty scaled run for odd $a \in [3, \bN{A_{\kC{M}}})$ is produced (skipping any empty run), push it onto a rank-ordered stack of at most $\lceil \log_2 \bN{A_{\kC{M}}} \rceil = O(\bN{N_2} / \bN{N_3})$ streams, merging equal-rank streams online via Lemma~\ref{lem:merge}. Since their combined size is $O(L / \bN{N_1})$ and $\log(\bN{A_{\kC{M}}} \bN{N_1}) = O(\bN{N_2})$, \eqref{eq:jensen} bounds this online merge by $O(L \bN{N_2^2} / \bN{N_1})$ bit operations and $O(L \bN{N_2} / \bN{N_1})$ bits of working space. Scan the merged stream once along the syndrome tape of $\mathcal{I}$, then decode and certify every $\pNC{W_2}$-block in $\mathcal{I}$ via Lemma~\ref{lem:decode}, \eqref{eq:cert-ineq}, and AKS to emit the gap-encoded primes of $\mathcal{I}$.

\begin{figure}[!htb]
\centering
\includegraphics[width=\linewidth]{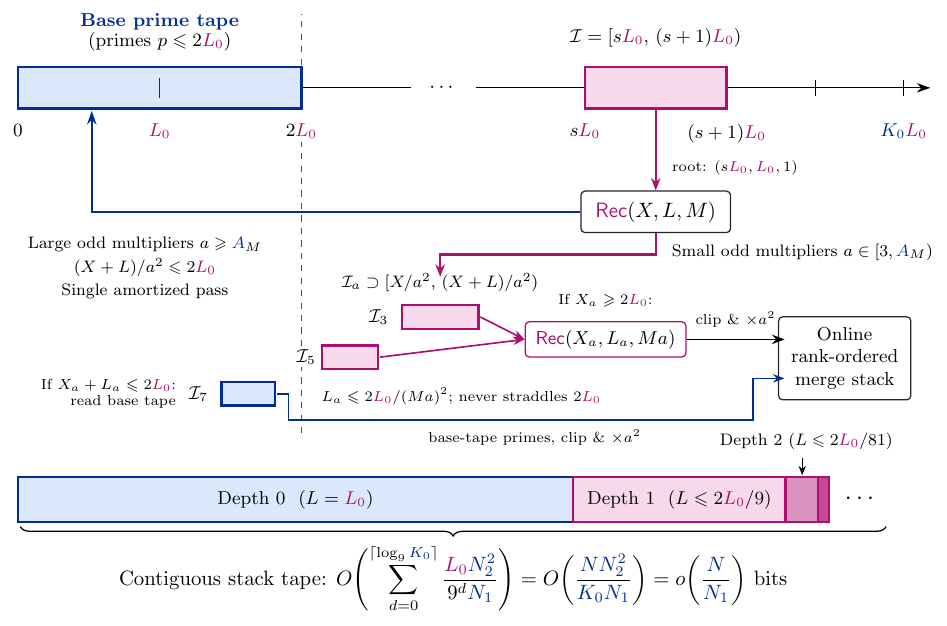}
\caption{Self-recursive odd-square elimination $\pNC{\mathsf{Rec}}(X, L, M)$ in the proof of Theorem~\ref{thm:linear}. Top: partition of $[0, \bN{K_0} \pNC{L_0})$ into the base prime tape $[0, 2 \pNC{L_0})$ and segments $\mathcal{I} = [s \pNC{L_0}, (s + 1) \pNC{L_0})$ ($2 \Le s < \bN{K_0}$). Middle: split between large odd multipliers $a \Ge \bN{A_{\kC{M}}}$ processed in a single amortized pass over $[0, 2 \pNC{L_0})$ via Proposition~\ref{prop:elim} and small odd multipliers $a \in [3, \bN{A_{\kC{M}}})$ mapped to non-straddling aligned intervals $\mathcal{I}_a \supset [X / a^2, (X + L) / a^2)$, which are either read from the base prime tape ($X_a + L_a \Le 2 \pNC{L_0}$) or evaluated recursively ($X_a \Ge 2 \pNC{L_0}$), then clipped, scaled by $a^2$, and merged via Lemma~\ref{lem:merge}. Bottom: contiguous stack-tape layout across recursion depths $d = 0, 1, \dotsc, \lceil \log_9 \bN{K_0} \rceil$.}
\label{fig:recursive-elim}
\end{figure}

To bound the total work across all recursive calls, we first estimate the sum of inverse-square scales over the recursion tree. By elementary telescoping, the squared reciprocals of odd integers $a \Ge 3$ satisfy
\begin{equation}
\label{eq:odd-sq-sum}
  \sum_{k = 1}^{\infty} \frac{1}{(2 k + 1)^2}
  \Le \frac{1}{9} + \sum_{k = 2}^{\infty} \frac{1}{(2 k - 1)(2 k + 1)}
  = \frac{1}{9} + \frac{1}{6} = \frac{5}{18} < \frac{1}{3}.
\end{equation}
Let $\bN{\mathcal{U}_{K_0}}$ be the set of tuples $(a_1, \dotsc, a_d)$ of odd integers $a_i \Ge 3$ with $d \Ge 0$ and $a_1 \dotsm a_d < \sqrt{\bN{K_0}}$. Each recursive call from $[s \pNC{L_0}, (s + 1) \pNC{L_0})$ with $2 \Le s < \bN{K_0}$ corresponds to a distinct tuple in $\bN{\mathcal{U}_{K_0}}$. By \eqref{eq:odd-sq-sum},
\begin{equation}
\label{eq:rec-sum}
  \sum_{(a_1, \dotsc, a_d) \in \bN{\mathcal{U}_{K_0}}} \frac{1}{(a_1 \dotsm a_d)^2}
  \Le \sum_{d = 0}^{\infty} \biggl(\frac{5}{18}\biggr)^d = \frac{18}{13},
  \qquad
  |\bN{\mathcal{U}_{K_0}}| < \bN{K_0} \sum_{(a_1, \dotsc, a_d) \in \bN{\mathcal{U}_{K_0}}} \frac{1}{(a_1 \dotsm a_d)^2} < 2 \bN{K_0}.
\end{equation}
Emit the primes in $[0, 2 \pNC{L_0})$ directly from the base prime tape, then run $\pNC{\mathsf{Rec}}(s \pNC{L_0}, \pNC{L_0}, 1)$ for $s = 2, \dotsc, \bN{K_0} - 1$ sequentially (Figure~\ref{fig:recursive-elim}), storing active recursion frames contiguously from left to right on a single stack tape so the machine works only at the active top frame with no extra tape overhead. Since depth $d$ satisfies $M \Ge 3^d$ and thus $L \Le 2 \pNC{L_0} / 9^d$ by \eqref{eq:rec-inv}, frame $d$ uses $O(\pNC{L_0} \bN{N_2^2} / (9^d \bN{N_1}))$ bits by \eqref{eq:interval-A-cost}. Total working space across all active depths plus the base prime tape is therefore
\begin{equation*}
  O\Biggl(\sum_{d = 0}^{\lceil \log_9 \bN{K_0} \rceil} \frac{\pNC{L_0} \bN{N_2^2}}{9^d \bN{N_1}} + \frac{\bN{N} \bN{N_2}}{\bN{K_0} \bN{N_1}}\Biggr)
  = O\biggl(\frac{\bN{N} \bN{N_2^2}}{\bN{K_0} \bN{N_1}}\biggr) \text{ bits,}
\end{equation*}
matching the space bound in \eqref{eq:opt-space} by \eqref{eq:K-max}. Summing \eqref{eq:interval-A-cost} over $2 \Le s < \bN{K_0}$ and all tuples in $\bN{\mathcal{U}_{K_0}}$ via \eqref{eq:rec-sum} yields total convolution bit time
\begin{equation*}
  O\biggl(\bN{K_0} \bN{N} \frac{\rho(\bN{W_1})}{\bN{W_1}} \bN{N_2^4} \bN{N_3} + \bN{N} \frac{\rho(\bN{W_1})}{\bN{W_1}} \bN{N_2^5} \bN{N_3} + \frac{\bN{N} \bN{N_2^3}}{\bN{N_1^{\kC{\kappa}}}}\biggr)
  = O\biggl(\frac{\bN{N} \bN{N_3}}{\bN{N_2^2}} + \frac{\bN{N} \bN{N_2^3}}{\bN{N_1^{\kC{\kappa}}}}\biggr) = o(\bN{N})
\end{equation*}
by \eqref{eq:K-max}.
For the remaining phases, by \eqref{eq:L0-def}, \eqref{eq:rec-inv}, and $\bN{A_{\kC{M}}} \Ge \sqrt{\bN{K_0}} / M$ we have
\begin{equation*}
  \frac{X}{\bN{A_{\kC{M}}}} \Le \frac{2 \bN{K_0} \pNC{L_0}}{M^2 \bN{A_{\kC{M}}}} \Le \frac{2 \sqrt{\bN{K_0}} \pNC{L_0}}{M} < \frac{2 \bN{K_0} \pNC{L_0}}{M^2},
\end{equation*}
so summing \eqref{eq:elim-cost} of Proposition~\ref{prop:elim} over $2 \Le s < \bN{K_0}$ and $\bN{\mathcal{U}_{K_0}}$ via \eqref{eq:rec-sum} contributes $O(\bN{K_0} \bN{N} \bN{N_2} / \bN{N_1} + \bN{N} \bN{N_2^3} / \bN{N_1}) = o(\bN{N})$ bit operations. Whenever an odd multiplier $a \in [3, \bN{A_{\kC{M}}})$ enters the loop, we have $a < \lceil \sqrt{\bN{K_0}} / M \rceil$, hence $a < \sqrt{\bN{K_0}} / M$ and $(a_1, \dotsc, a_d, a) \in \bN{\mathcal{U}_{K_0}}$; by \eqref{eq:rec-sum}, all scans of the base prime tape across all segments number fewer than $2 \bN{K_0^{2}}$ and cost $O(\bN{K_0} \bN{N} \bN{N_2} / \bN{N_1}) = o(\bN{N})$ bit operations. Summing the $O(L \bN{N_2^6} / \bN{N_1})$ per-call cost of decoding, online merging, and tape scans via \eqref{eq:rec-sum} adds $O(\bN{N} \bN{N_2^6} / \bN{N_1}) = o(\bN{N})$ bit operations. Meanwhile, since $2 \bN{K_0^{2}} = \bN{N_1^{\kC{o(1)}}} < \bN{N_1}$ for large $\bN{N}$, the fewer than $2 \bN{K_0^{2}}$ calls from \eqref{eq:rec-sum} add $o(\bN{N} / \bN{N_1})$ bit operations from boundary-tape scans, higher-power triples, and AKS repairs.

Finally, consume the resulting gap stream \eqref{eq:gap-delta} under the same halting rule while maintaining a running binary prime initialized at $2$, updating it by each emitted gap and copying its $O(\bN{N_1})$ bits to the output tape. Across all $\pi(\bN{N})$ primes $p \Le \bN{N}$, this takes $\Theta(\bN{N})$ bit operations, matching the output-size lower bound \eqref{eq:output-lb} and proving Theorem~\ref{thm:linear}.
\end{proof}

\section{Formal verification in Lean~4}
\label{sec:lean}

The repository \url{https://github.com/xuda-ye-math/Prime-MTM} contains two Lean~4 libraries, both built under Lean~\texttt{v4.34.1} with Mathlib. The folder \texttt{Lean-Math} proves the mathematical lemmas of Sections~\ref{sec:results}--\ref{sec:proofs} and defines no machine. The folder \texttt{Lean-FinTM2} constructs the machines of Theorems~\ref{thm:linear} and~\ref{thm:gap} in Mathlib's model \texttt{Turing.FinTM2} and proves both theorems for these machines. Neither library contains \texttt{sorry} or a custom axiom: the last file of each build checks that every declaration depends only on the standard Lean axioms \texttt{propext}, \texttt{Classical.choice}, and \texttt{Quot.sound}. Each folder holds the log of a full build.

\subsection{The machine model \texttt{FinTM2}}

Mathlib does not define a multitape Turing machine. Its models are the single-tape \texttt{TM0} and \texttt{TM1} and the multi-stack \texttt{TM2}, and it states time-bounded computability, \texttt{TM2ComputableInTime}, for \texttt{Turing.FinTM2}, a \texttt{TM2} machine with finitely many stacks, labels, and internal states. The formalization therefore uses \texttt{FinTM2}. Such a machine has an input stack, an output stack, and a finite program whose statements push, pop, and read the top symbols of the stacks. It starts with the input on the input stack and halts with the output on the output stack. One step executes one statement, and the time is the number of steps.

Mathlib measures time only, so \texttt{Lean-FinTM2} adds two definitions. The working space of a configuration is the total number of symbols on the stacks other than the input and output stacks, and a working-space bound holds at every step of the run. The input and output discipline \texttt{TM2IODiscipline} requires that the input and output stacks are distinct, that no statement pushes onto the input stack, and that no statement pops or reads the output stack. Without this discipline a machine could keep working data on these two stacks, which the working space does not count. Since the machine is fixed, each step transfers $O(1)$ bits and each stack symbol holds $O(1)$ bits, so steps and symbols are counted as bit operations and bits, as in Definition~\ref{def:mtm}.

A \texttt{FinTM2} with this discipline translates into an MTM of Definition~\ref{def:mtm} with the same time and working space up to constant factors. Each stack becomes a tape whose head stays at the top of the stack. One statement performs a bounded number of stack operations, each stack operation takes a bounded number of tape steps, and the cells visited on a work tape number at most one more than the largest height of its stack. The input stack is only popped or read, so its tape is read-only, and the output stack is only pushed, so its tape is write-only. The top of the output stack is the first symbol of the output, so the machine writes the output from its last symbol to its first, which Definition~\ref{def:mtm} permits. Conversely, two stacks that hold the tape contents on the two sides of the head simulate a two-way infinite tape \citep[Theorem~8.13]{hopcroft2001introduction}, with a bounded number of stack operations per tape step. Hence multi-stack machines and MTMs simulate each other at constant cost in time. The translation between the two models is classical and is not formalized.

\subsection{Formal statements of Theorems~\ref{thm:linear} and~\ref{thm:gap}}

The statements use the following definitions. Mathlib's \texttt{encodingNatBool} encodes a natural number in binary, least significant bit first. The function \texttt{encodeNatList} encodes a list of natural numbers by writing each number in this binary encoding followed by a separator symbol. The functions \texttt{primesUpTo} and \texttt{primeGapsUpTo} map $N$ to the ascending list of all primes $p \Le N$ and to the list $(2, p_2 - p_1, p_3 - p_2, \dotsc)$ of Theorem~\ref{thm:gap}. The structure \texttt{TM2ComputableInTimeSpace} takes an input encoding, an output encoding, and a function. A term \texttt{M} of this structure consists of a \texttt{FinTM2} machine \texttt{M.tm} that computes the function in these encodings, together with two functions \texttt{M.time} and \texttt{M.space} of the input length that bound the number of steps and the working space on every input of that length.

Theorem~\ref{thm:linear} is the following proposition of the file \texttt{PrimeFinTM2/Model/MainStatements.lean}.
\begin{alltt}\footnotesize
\leankw{def} \leandef{LinearTimePrimeEnumeration} : \leankw{Prop} :=
  \(\exists\) M : TM2ComputableInTimeSpace encodingNatBool.encode encodeNatList primesUpTo,
    TM2IODiscipline M.tm \(\land\)
    (\leankw{fun} N : \(\mathbb{N}\) => (M.time (encodingNatBool.encode N).length : \(\mathbb{R}\))) =\(\Theta\)[atTop]
      (\leankw{fun} N : \(\mathbb{N}\) => (N : \(\mathbb{R}\))) \(\land\)
    (\(\forall\) \(\varepsilon\) : \(\mathbb{R}\), \leannum{0} < \(\varepsilon\) \(\to\)
      (\leankw{fun} N : \(\mathbb{N}\) => (M.space (encodingNatBool.encode N).length : \(\mathbb{R}\))) =O[atTop]
        (\leankw{fun} N : \(\mathbb{N}\) =>
          ((N : \(\mathbb{R}\)) / Real.log N) *
            Real.exp (-((Real.log \leannum{2} - \(\varepsilon\)) *
              Real.log (Real.log N) / Real.log (Real.log (Real.log N))))))
\end{alltt}
\noindent
Theorem~\ref{thm:gap} is the following proposition of the same file.
\begin{alltt}\footnotesize
\leankw{def} \leandef{SublinearTimeGapEnumeration} : \leankw{Prop} :=
  \(\exists\) M : TM2ComputableInTimeSpace encodingNatBool.encode encodeNatList primeGapsUpTo,
    TM2IODiscipline M.tm \(\land\)
    (\(\forall\) N : \(\mathbb{N}\), \(\forall\) i \(\Le\) (M.outputsFun N).steps, \(\forall\) c : M.tm.Cfg,
      (flip Bind.bind M.tm.step)^[i]
        (some (initList M.tm (List.map M.inputAlphabet.invFun (encodingNatBool.encode N)))) = some c \(\to\)
      (\leankw{letI} := M.tm.kFin; \(\sum\) k : M.tm.K, (c.stk k).length) \(\Le\)
        M.space (encodingNatBool.encode N).length) \(\land\)
    (\(\forall\) \(\varepsilon\) : \(\mathbb{R}\), \leannum{0} < \(\varepsilon\) \(\to\)
      (\leankw{fun} N : \(\mathbb{N}\) => (M.time (encodingNatBool.encode N).length : \(\mathbb{R}\))) =O[atTop]
        (\leankw{fun} N : \(\mathbb{N}\) =>
          (N : \(\mathbb{R}\)) *
            Real.exp (-((Real.log \leannum{2} - \(\varepsilon\)) *
              Real.log (Real.log N) / Real.log (Real.log (Real.log N)))))) \(\land\)
    (\leankw{fun} N : \(\mathbb{N}\) => (M.space (encodingNatBool.encode N).length : \(\mathbb{R}\))) =O[atTop]
      (\leankw{fun} N : \(\mathbb{N}\) => (N : \(\mathbb{R}\)) * Real.log (Real.log N) / Real.log N)
\end{alltt}

The formal statements differ from Theorems~\ref{thm:linear} and~\ref{thm:gap} as follows. They bound the cost for every $\varepsilon > 0$ with $\log 2 - \varepsilon$ in place of $\log 2 - o(1)$; the two forms are equivalent because $\log\log N / \log\log\log N \to \infty$. In \texttt{SublinearTimeGapEnumeration}, the conjunct on the configurations \texttt{c} states that \texttt{M.space} bounds the total size of all stacks at every step, the input and output stacks included, which is stronger than a bound on the working space. The file \texttt{PrimeFinTM2/MainTheorems.lean} proves both propositions, and its theorem \texttt{primeEnumerationTimeLowerBound} proves that every \texttt{FinTM2} that computes \texttt{primesUpTo} in these encodings takes $\Omega(N)$ bit operations, the lower bound that follows from \eqref{eq:output-lb}.

\subsection{The two libraries}

The library \texttt{PrimeMTM} of \texttt{Lean-Math} has $2{,}942$ lines of Lean. Its $9$ modules prove the identities and inequalities behind the algorithm: the squarefree moduli and the divisor second moment of Section~\ref{sec:prelim}; the geometric-progression transforms, the digit-sum carry detection, and the block-convolution identities of Section~\ref{sec:conv}; the Legendre identity of Section~\ref{sec:counting}; and the syndrome injectivity, the amortized elimination bounds, and the asymptotic cost assembly of Section~\ref{sec:proofs}.

The library \texttt{PrimeFinTM2} of \texttt{Lean-FinTM2} has $277{,}681$ lines of Lean in $119$ files, organized in $14$ modules with an acyclic import graph. The module \texttt{Model} contains the definitions of the working space and of the input and output discipline, the encodings, and the two propositions displayed above. It imports Mathlib only, so this module alone determines what the theorems state. The other modules build the machines: structured stack programs with composition rules for time and working space, the tape subroutines of Section~\ref{subsec:external}, the AKS primality test, finite-field arithmetic, batch prime counting, syndrome decoding, square-multiple elimination, compressed convolution, and the two enumeration machines. The number-theoretic inputs are proved in Lean as well: Chebyshev bounds for the lengths of the prime list and of the gap stream, the quadratic-form identity of Theorem~\ref{thm:harvey}, Selberg's sieve with the crowding bound of Lemma~\ref{lem:crowding}, and the correctness of the AKS primality test \citep{agrawal2004primes}.

Apart from Mathlib and \texttt{Lean-Math}, integer multiplication is the one component that \texttt{Lean-FinTM2} imports. The library of \citet{platypii2026lean} proves in Lean that a fixed \texttt{FinTM2} multiplies two natural numbers in time $O\bigl(n (\log n)^{1 - \kappa}\bigr)$ with $\kappa = 4223103985 / 2^{46}$, where $n$ is the length of the encoded input; this is the \texttt{FinTM2} analogue of Theorem~\ref{thm:openai}. Both enumeration theorems are first proved for an arbitrary \texttt{FinTM2} multiplier with a saving exponent $\kappa > 0$, in accordance with Remark~\ref{rem:kappa}, and are then applied to this multiplier.

The Lean proof departs from the algorithm of Sections~\ref{sec:prelim}--\ref{sec:proofs} in three subroutines. The polynomial products of Section~\ref{sec:conv} use a complex discrete Fourier transform in fixed-point arithmetic with exact rounding, in place of the arithmetic of the quartic extension field in Lemmas~\ref{lem:K-mul} and~\ref{lem:geom}. Syndrome decoding uses the extended Euclidean algorithm on the syndrome key equation and an exhaustive search for the roots of the locator polynomial, in place of the Berlekamp--Massey synthesis and the trace-splitting factorization of Lemma~\ref{lem:decode}. The irreducible polynomial over $\F_2$ of Section~\ref{subsec:moduli} is found by an exhaustive search with an irreducibility test, in place of the algorithm of \citet{shoup1990new}.

The recorded full build of \texttt{Lean-FinTM2}, on an AMD Ryzen~9 9950X3D with $64$~GB of DDR5 memory at $6000$~MT/s, took $3{,}446$ seconds with a peak memory of $14{,}287$~MiB, and its last file checked the axioms of $53{,}989$ declarations.

\section*{Declaration of AI use}

The authors used Gemini 4 Neon to assist in discovering the proof and to write the original Lean~4 code, and Claude Fable 5.2 to reorganize this code into the libraries \texttt{Lean-Math} and \texttt{Lean-FinTM2}. The authors have reviewed the mathematical arguments and hold full responsibility for the results of this paper.

\bibliographystyle{plainnat}
\bibliography{refs}

@article{agrawal2004primes,
  author  = {Agrawal, Manindra and Kayal, Neeraj and Saxena, Nitin},
  title   = {{PRIMES} is in {P}},
  journal = {Annals of Mathematics},
  volume  = {160},
  number  = {2},
  pages   = {781--793},
  year    = {2004}
}

@article{atkin2004prime,
  author  = {Atkin, A. O. L. and Bernstein, Daniel J.},
  title   = {Prime sieves using binary quadratic forms},
  journal = {Mathematics of Computation},
  volume  = {73},
  number  = {246},
  pages   = {1023--1030},
  year    = {2004}
}

@article{bays1977segmented,
  author  = {Bays, Carter and Hudson, Richard H.},
  title   = {The segmented sieve of {Eratosthenes} and primes in arithmetic progressions to {$10^{12}$}},
  journal = {BIT},
  volume  = {17},
  number  = {2},
  pages   = {121--127},
  year    = {1977}
}

@book{berlekamp1968algebraic,
  author    = {Berlekamp, Elwyn R.},
  title     = {Algebraic Coding Theory},
  publisher = {McGraw-Hill},
  address   = {New York},
  year      = {1968}
}

@article{bostan2005polynomial,
  author  = {Bostan, Alin and Schost, {\'E}ric},
  title   = {Polynomial evaluation and interpolation on special sets of points},
  journal = {Journal of Complexity},
  volume  = {21},
  number  = {4},
  pages   = {420--446},
  year    = {2005}
}

@misc{chen2026enumerating,
  author       = {Chen, Xiangle},
  title        = {Enumerating the first {$k$} primes in deterministic {$O(k)$} time},
  howpublished = {Preprint, arXiv:2612.05929},
  month        = dec,
  year         = {2026},
  url          = {https://arxiv.org/abs/2612.05929}
}

@misc{colkitt2026integer,
  author       = {Colkitt, Douglas},
  title        = {A sharper exponent for integer multiplication},
  howpublished = {GitHub repository},
  month        = nov,
  year         = {2026},
  url          = {https://github.com/CrocSwap/integer-mult-bounds}
}

@inproceedings{farachcolton2015complexity,
  author    = {Farach-Colton, Mart{\'\i}n and Tsai, Meng-Tsung},
  title     = {On the complexity of computing prime tables},
  booktitle = {Proceedings of the 26th International Symposium on Algorithms and Computation (ISAAC 2015)},
  series    = {Lecture Notes in Computer Science},
  volume    = {9472},
  pages     = {677--688},
  publisher = {Springer},
  year      = {2015}
}

@incollection{floyd1972permuting,
  author    = {Floyd, Robert W.},
  title     = {Permuting information in idealized two-level storage},
  booktitle = {Complexity of Computer Computations},
  editor    = {Miller, Raymond E. and Thatcher, James W. and Bohlinger, Jean D.},
  publisher = {Plenum Press},
  address   = {New York},
  pages     = {105--109},
  year      = {1972}
}

@book{hardy2008introduction,
  author    = {Hardy, G. H. and Wright, E. M.},
  title     = {An Introduction to the Theory of Numbers},
  edition   = {6th},
  publisher = {Oxford University Press},
  address   = {Oxford},
  year      = {2008}
}

@article{harvey2021integer,
  author  = {Harvey, David and van der Hoeven, Joris},
  title   = {Integer multiplication in time {$O(n \log n)$}},
  journal = {Annals of Mathematics},
  volume  = {193},
  number  = {2},
  pages   = {563--617},
  year    = {2021}
}

@inproceedings{harvey2025transposition,
  author    = {Harvey, David and van der Hoeven, Joris},
  title     = {Integer multiplication is at least as hard as matrix transposition},
  booktitle = {Proceedings of the 66th Annual IEEE Symposium on Foundations of Computer Science (FOCS 2025)},
  pages     = {1366--1381},
  publisher = {IEEE},
  year      = {2025}
}

@misc{harvey2026primes,
  author       = {Harvey, David},
  title        = {Faster enumeration of primes},
  howpublished = {Preprint, arXiv:2606.22851},
  month        = jun,
  year         = {2026},
  url          = {https://arxiv.org/abs/2606.22851}
}

@article{helfgott2020improved,
  author  = {Helfgott, Harald Andr{\'e}s},
  title   = {An improved sieve of {Eratosthenes}},
  journal = {Mathematics of Computation},
  volume  = {89},
  number  = {321},
  pages   = {333--350},
  year    = {2020}
}

@article{hirsch2025computing,
  author  = {Hirsch, Dean and Kessler, Ido and Mendlovic, Uri},
  title   = {Computing {$\pi(N)$}: an elementary approach in {$\widetilde{O}(\sqrt{N})$} time},
  journal = {Mathematics of Computation},
  volume  = {94},
  number  = {356},
  pages   = {3043--3081},
  year    = {2025}
}

@book{hopcroft2001introduction,
  author    = {Hopcroft, John E. and Motwani, Rajeev and Ullman, Jeffrey D.},
  title     = {Introduction to Automata Theory, Languages, and Computation},
  edition   = {2nd},
  publisher = {Addison-Wesley},
  address   = {Boston},
  year      = {2001}
}

@article{massey1969shift,
  author  = {Massey, James L.},
  title   = {Shift-register synthesis and {BCH} decoding},
  journal = {IEEE Transactions on Information Theory},
  volume  = {15},
  number  = {1},
  pages   = {122--127},
  year    = {1969}
}

@article{montgomery1987speeding,
  author  = {Montgomery, Peter L.},
  title   = {Speeding the {Pollard} and elliptic curve methods of factorization},
  journal = {Mathematics of Computation},
  volume  = {48},
  number  = {177},
  pages   = {243--264},
  year    = {1987}
}

@book{montgomery2007multiplicative,
  author    = {Montgomery, Hugh L. and Vaughan, Robert C.},
  title     = {Multiplicative Number Theory {I}: Classical Theory},
  publisher = {Cambridge University Press},
  address   = {Cambridge},
  year      = {2007}
}

@misc{openai2026intmul,
  author       = {{OpenAI}},
  title        = {Integer multiplication below {$n \log n$}},
  howpublished = {Preprint, GitHub repository},
  month        = sep,
  year         = {2026},
  url          = {https://github.com/openai/math/tree/main/preprints/Integer-multiplication-below-n-log-n-September-23-2026}
}

@misc{openai2026tapes,
  author       = {{OpenAI}},
  title        = {The logarithmic exponent of integer multiplication on tapes},
  howpublished = {Preprint, GitHub repository},
  month        = nov,
  year         = {2026},
  url          = {https://github.com/openai/math/tree/main/preprints/The-logarithmic-exponent-of-integer-multiplication-on-tapes-November-24-2026}
}

@misc{platypii2026lean,
  author       = {Daniel, Kenny},
  title        = {Integer multiplication in {Lean}},
  howpublished = {GitHub repository},
  month        = nov,
  year         = {2026},
  note         = {GitHub user platypii, commit 94b7e77e6710fe394b1a603a8f940f2f08928f45},
  url          = {https://github.com/platypii/integer-mult-bounds-lean}
}

@article{pritchard1981sublinear,
  author  = {Pritchard, Paul},
  title   = {A sublinear additive sieve for finding prime numbers},
  journal = {Communications of the ACM},
  volume  = {24},
  number  = {1},
  pages   = {18--23},
  year    = {1981}
}

@article{pritchard1983fast,
  author  = {Pritchard, Paul},
  title   = {Fast compact prime number sieves (among others)},
  journal = {Journal of Algorithms},
  volume  = {4},
  number  = {4},
  pages   = {332--344},
  year    = {1983}
}

@book{schonhage1994fast,
  author    = {Sch{\"o}nhage, Arnold and Grotefeld, Andreas F. W. and Vetter, Ekkehart},
  title     = {Fast Algorithms: A Multitape Turing Machine Implementation},
  publisher = {BI-Wissenschaftsverlag},
  address   = {Mannheim},
  year      = {1994}
}

@article{selberg1947elementary,
  author  = {Selberg, Atle},
  title   = {On an elementary method in the theory of primes},
  journal = {Det Kongelige Norske Videnskabers Selskabs Forhandlinger},
  volume  = {19},
  number  = {18},
  pages   = {64--67},
  year    = {1947}
}

@article{sergeev2016complexity,
  author  = {Sergeev, Igor S.},
  title   = {On the complexity of computing prime tables on a {Turing} machine},
  journal = {Prikladnaya Diskretnaya Matematika},
  volume  = {31},
  number  = {1},
  pages   = {86--91},
  year    = {2016},
  note    = {In Russian; English preprint arXiv:1604.01154}
}

@article{shoup1990new,
  author  = {Shoup, Victor},
  title   = {New algorithms for finding irreducible polynomials over finite fields},
  journal = {Mathematics of Computation},
  volume  = {54},
  number  = {189},
  pages   = {435--447},
  year    = {1990}
}

@article{shparlinski1996finding,
  author  = {Shparlinski, Igor E.},
  title   = {On finding primitive roots in finite fields},
  journal = {Theoretical Computer Science},
  volume  = {157},
  number  = {2},
  pages   = {273--275},
  year    = {1996}
}

\end{document}